\documentclass[%
reprint,
a4paper,
nobibnotes,
superscriptaddress,
amsmath,amssymb,
aps,
prb,
floatfix,
]{revtex4-2}

\usepackage[utf8]{inputenc}
\usepackage[T1]{fontenc}

\usepackage{amsmath}
\usepackage{siunitx}
\DeclareSIUnit\angstrom{\text {Å}}
\usepackage{bm}
\usepackage[dvipsnames]{xcolor}
\usepackage{graphicx}
\usepackage{afterpage}
\usepackage{setspace}
\usepackage{booktabs}
\usepackage{hyperref}
\usepackage{xspace}
\usepackage[normalem]{ulem}
\usepackage{upgreek}
\usepackage{xr}
\usepackage[version=4]{mhchem}
\usepackage{braket}
\usepackage{placeins}

\newcommand{\Ham}{\mathbf{H}}
\newcommand{\DM}{\mathbf{P}}
\newcommand{\R}{\mathbf{R}}

\begin{document}

\title{Quantum-Aware Fifth-Generation High-Dimensional Neural Network Potentials}

\author{Alexander L. M. Knoll}
\affiliation{Lehrstuhl f\"ur Theoretische Chemie II, Ruhr-Universit\"at Bochum, 44780 Bochum, Germany}
\affiliation{Research Center Chemical Sciences and Sustainability, Research Alliance Ruhr, 44780 Bochum, Germany}

\author{Maite Böhm}
\affiliation{Lehrstuhl f\"ur Theoretische Chemie II, Ruhr-Universit\"at Bochum, 44780 Bochum, Germany}
\affiliation{Research Center Chemical Sciences and Sustainability, Research Alliance Ruhr, 44780 Bochum, Germany}

\author{Jörg Behler}
\email{joerg.behler@rub.de}
\affiliation{Lehrstuhl f\"ur Theoretische Chemie II, Ruhr-Universit\"at Bochum, 44780 Bochum, Germany}
\affiliation{Research Center Chemical Sciences and Sustainability, Research Alliance Ruhr, 44780 Bochum, Germany}

\begin{abstract}
Machine learning potentials (MLPs) promise to transfer the accuracy of quantum mechanics to large-scale atomistic simulations. To reach this goal, they need to capture the underlying physics of the system. Consequently, several MLP generations have been proposed to extend their scope
to increasingly complex systems by incorporating additional physical principles. Still, the available methods are not applicable if the potential energy surface depends on the details of the electronic structure, which is not considered in current MLPs. Here, we overcome this limitation by introducing a quantum-aware fifth-generation high-dimensional neural network potential (5G-HDNNP) based on descriptors which carry explicit information about the electronic structure, making them physically interpretable. The performance of the method, which is implemented as a modular Python library facilitating a combination with many types of MLPs, is illustrated for a series of challenging benchmark systems. 5G-HDNNPs can be used as a computational potentiostat extending simulations to the grand-canonical ensemble.

\end{abstract}

\maketitle

\setlength{\parindent}{0pt}

\section{Introduction}

Computer simulations can provide valuable atomistic insights into a variety of chemical processes, including catalytic reactions,\cite{P3085} biomolecular simulations,\cite{P7418} the development of new drug compounds,\cite{P7419} and the discovery of novel high-performance materials.\cite{P7420}
Their predictive power is based on the fundamental laws of quantum mechanics, and electronic structure calculations have been successfully applied to many types of systems. Still, the applicability of widely used methods like density functional theory (DFT)~\cite{P3910} is limited by their computational cost, and for a long time more approximate and thus necessarily less accurate methods have been the only way to perform atomistic simulations of large systems.

However, a paradigm shift has occurred in recent years: machine learning interatomic potentials (MLPs)\cite{behler_perspective_2016,deringer_machine_2019,unke_machine_2021, friederich_machine-learned_2021} now enable \textit{ab initio}-quality simulations across significantly larger time and length scales by reducing computational expenses to a level approaching analytic force fields.

In their 30-year history, MLPs have continuously evolved, broadening their applicability by extending both the chemical space that can be covered and the physical interactions that can be accurately described. An overwhelming number of methods has been proposed to date, and the underlying concepts may be rationalized by a classification into different MLP generations,\cite{behler_four_2021} where each new generation incorporates additional physical principles to lift some remaining limitations.

Early \textbf{first-generation (1G) MLPs}\cite{blank_neural_1995}
were designed for fixed-size systems or system fragments and are typically restricted to the description of the energy as a function of a few explicit degrees of freedom only.

In order to access larger systems containing thousands of atoms, \textbf{second-generation (2G) MLPs} employ the concept of \textit{locality}: starting with the introduction of high-dimensional neural network potentials (2G-HDNNP)~\cite{behler_generalized_2007} they express the total energy as a sum of environment-dependent atomic energies. This decomposition into local contributions is the reason for the linear computational scaling of the method with system size. In fact, most MLPs presented to date fall into this category,\cite{behler_generalized_2007,bartok_gaussian_2010,thompson_spectral_2015,shapeev_moment_2016,smith_ani-1_2017,drautz_atomic_2019,musaelian_learning_2023}
including message passing architectures,\cite{schutt_schnet_2017,zubatyuk_accurate_2019,schutt_equivariant_2021,batatia_mace_2022, batzner_e3-equivariant_2022,bochkarev_graph_2024} which have an enlarged, yet still finite receptive field.
In the case of 2G-HDNNPs, each atomic energy is determined by a feed-forward neural network with input features consisting of atom-centered symmetry functions (ACSFs)~\cite{behler_atom-centered_2011} that capture the atomic environments within a cutoff radius.

While 2G models are remarkably adept at describing the many-body interactions within their receptive field, some interactions like electrostatics and dispersion may extend over larger distances and can only be accounted for in an effective averaged way.
\textbf{Third-generation (3G) MLPs} introduce such \textit{long-range interactions} explicitly~\cite{P2041,artrith_high-dimensional_2011,mills_intramolecular_2011,bereau_transferable_2015, unke_physnet_2019,kabylda_molecular_2025,cheng_latent_2025}: the atoms carry additional properties determined by their local environments, such as charges, multipoles or latent quantities. These properties are then used to determine the long-range interactions between atoms across the entire system, often using physical laws. 
However, the underlying local atomic properties are not affected by distant structural features, such that phenomena like non-local charge transfer cannot be described.

To overcome this limitation, at least some of the atomic features and their resulting properties like charges or energies must be global and depend on the entire system. This \textit{non-locality} is the defining property of \textbf{fourth-generation (4G) MLPs}. Models like CENT~\cite{ghasemi_interatomic_2015} and 4G-HDNNPs~\cite{ko_fourth-generation_2021} achieve this by equilibrating all atoms to a shared chemical potential in a charge equilibration (QEq) formalism~\cite{rappe_charge_1991} using learned electronegativities and hardnesses. The resulting charges enter a long-range electrostatic energy and, in 4G-HDNNPs, additionally the atomic energy networks making them global. A series of similar QEq-based formalisms has been proposed~\cite{staacke_kernel_2022,vondrak_q-pac_2023,pellegrini_panna_2023,vondrak_pushing_2025,rinaldi_charge-constrained_2025}. Other methods equilibrate charges through learned energy expressions or self-consistent updates,\cite{xie_incorporating_2020,zubatyuk_teaching_2021,gao_self-consistent_2022,batatia_mace-polar-1_2026} or a Hamiltonian-like matrix whose matrix functions can provide non-local atomic features.\cite{batatia_equivariant_2024} Alternative approaches are to transmit information from all atoms into the atomic features through global messages, for instance as long-range potentials of latent or equivariant charges,\cite{grisafi_incorporating_2019,kosmala_ewald-based_2023,wang_neural_2024,rumiantsev_learning_2026} or to apply attention-based mechanisms to model non-local charge and spin redistribution~\cite{unke_spookynet_2021,frank_machine_2026} and feed the resulting descriptors back into the model.

So far, all these methods obtain global information derived from coupled atom-centered quantities. This allows modern MLPs to avoid the explicit solution of the complex equations of quantum mechanics, which is the basis for their success. However, in electronic structure calculations, the energy depends on the electronic states, their occupations, the resulting Fermi level and the presence or absence of band gaps. The level of detail of this information is much higher than the resolution of current representations based on atomic quantities only.
As a consequence, even recent 4G MLPs are not able to represent potential energy surfaces (PES) that depend on the explicit details of the electronic structure.

\begin{figure}[!tb]
    \centering
    \includegraphics{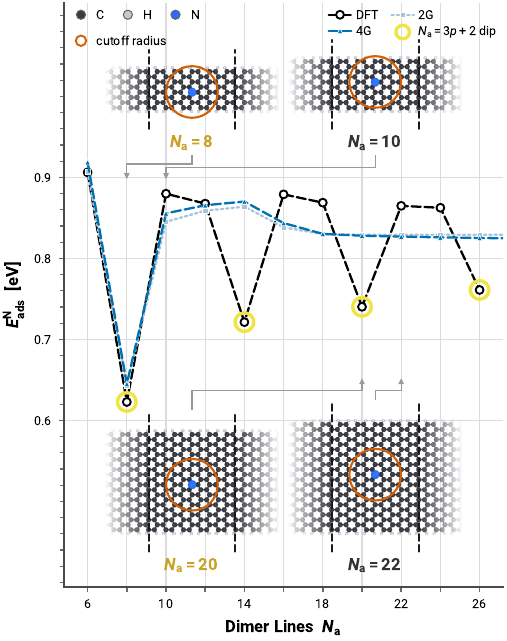}
    \caption{\textbf{Nitrogen atom adsorption on graphene nanoribbons.} The nitrogen top-site adsorption energy is plotted as a function of the ribbon width specified by the number of dimer lines $N_\mathrm{a}$. The DFT energy curve (black) shows characteristic minima at $N_\mathrm{a}=8, 14, 20, 26=3p+2$ (yellow rings) resulting from a narrowing of the band gap. The insets show representative ribbon structures with periodic boundary conditions. Local MLPs like 2G-HDNNPs can only reproduce the first minimum (light blue, dotted), since here a typical cutoff radius (orange circle) covers the full ribbon width. Even global MLPs like 4G-HDNNPs (dark blue, dashed) cannot capture the adsorption energy in larger ribbons, since the underlying atomic charge features do not resolve the electronic structure.
    }
    \label{fig:intro}
\end{figure}

An illustrative example is the adsorption energy of a nitrogen atom in the center of armchair graphene nanoribbons.\cite{son_energy_2006} Quantum confinement leads to a characteristic opening and closing of the band gap, resulting in a non-linear adsorption energy pattern when the width of the ribbon increases (\textbf{Fig.~\ref{fig:intro}}). While the local geometries and the charge density in the system are essentially unchanged across all system sizes, the decisive and characteristic changes in the molecular orbitals and the band gap are neither accessible to local MLPs like 2G-HDNNPs nor to non-local MLPs like 4G-HDNNPs, which see the charge density only through its atom-projected moments. Therefore, they are unable to resolve the adsorption energy pattern as the width of the ribbon increases and instead smoothly converge to the nitrogen adsorption energy on pristine graphene.

Matrix function networks~\cite{batatia_equivariant_2024} took a promising first step to achieve a finer resolution of complex systems by learning equivariant matrix functions from a resolvent expansion of a Hamiltonian-like matrix, with the goal to capture global geometric information without taking the electrons into account.

A first MLP making use of electronic structure information and therefore going beyond the capabilities of 4G methods is OrbNet~\cite{qiao_orbnet_2020,kang_orbitall_2026}, which feeds the matrices of a semi-empirical calculation into a graph network. So far, this method has been applied with a main focus on isolated molecular systems and current implementations mostly rely on self-consistent and cubically scaling semi-empirical methods. In a similar spirit, in SPA$^{\mathrm{H}}$M features taken directly from the eigenspectrum of an approximate Hamiltonian have been used to represent molecular properties.\cite{fabrizio_spahm_2022}

In this work, we advance the HDNNP family of MLPs to a \textbf{fifth generation (5G-HDNNP)}, which is defined by making use of \textit{discrete electronic states} to learn the PES of systems governed by non-local electronic structure effects. In this method, the atomic representations based on geometric and, optionally, coarse-grained information about the charge density are augmented by explicit information about the occupied and unoccupied electronic states of the whole system and derived properties like the global Fermi level. Many different electronic structure methods can in principle be used, and in the present case we have chosen a highly efficient, minimal-basis, non-self-consistent tight binding (TB) calculation, whose eigenspectrum and density matrix are turned into atomic and pairwise features. Although this level of theory for feature construction is still far below the level of reference electronic structure methods like DFT typically used to learn the PES, this information is, as we will show, fully sufficient to make the predictions of 5G-HDNNP quantitatively accurate with respect to DFT, at a cost that allows atomistic simulations of very large systems.

The 5G-HDNNP method is implemented in a client-server formalism as a Python package \textsc{tbjax} coupled to the HDNNP code \textsc{RuNNer}~\cite{knoll_runner_2026}. This modular design makes our approach fully general beyond the present HDNNP reference implementation such that 5G features are readily available also to other MLP methods. 5G-HDNNPs further meet the requirements of large-scale simulation: through a resolvent-based evaluation of the density matrix~\cite{ozaki_continued_2007} the method scales linearly with system size, runs natively on multiple GPUs, supports periodic boundary conditions (PBC), and is fully differentiable through automatic differentiation. We illustrate these capabilities of the method for a series of challenging benchmark systems of increasing complexity.

Finally, we show that the resolution of the electronic spectrum reached in 5G-HDNNPs does not only allow the construction of accurate PESs based on physically interpretable descriptors but also makes electrochemical systems accessible. For this extension we exploit that an applied electrode potential alters the electron distribution and thereby reshapes the energetics of a system at essentially unchanged atomic positions. Therefore, the atomic representations obtained in 5G-HDNNP are not restricted to the canonical ensemble (fixed electron number) but give access to the grand-canonical ensemble (fixed chemical potential) under an applied, region-dependent bias potential. Consequently, the potential-aware descriptors of 5G-HDNNPs pave the way toward a computational potentiostat with the efficiency of modern MLPs.

\section{Results}

\subsection{Electronic Structure Descriptors}

The central concept of 5G-HDNNP is the efficient generation of electronic structure embeddings using a tight-binding Hamiltonian $\Ham$. In this work, the Hamiltonian is assembled in an orthogonal, minimal basis from Slater-Koster (SK)~\cite{slater_simplified_1954} two-center integrals with exponential radial decay and a smooth cosine cutoff. SK parameters are taken from standard tabulations~\cite{papaconstantopoulos_handbook_2015,harrison_electronic_1989}
by default. Gradients for end-to-end refinement of these parameters are available through automatic differentiation, but are not used in this work. Subsequently, we solve for the corresponding eigenspectrum and construct the finite-temperature density matrix $\DM$. This step establishes the global interaction between all atoms in the system by sharing a common chemical potential. It also exposes the crucial difference to the previous generation: while 4G-HDNNP equilibrates all atoms to a shared chemical potential whose value follows from the learned electronegativities and hardnesses of a classical energy expression, in 5G-HDNNP it corresponds to the Fermi level that fills the electronic eigenstates of an explicit quantum mechanical Hamiltonian, such that band gaps, level degeneracies and orbital occupations decide how the electrons are distributed.

We can now extract different types of features, each sensitive to a distinct aspect of the global electronic structure. The density matrix gives access to the Mayer bond order (MBO)~\cite{mayer_charge_1983} $B_{ij}$, characterizing interatomic bond topologies. Moreover, the band center $\Lambda_i$ of the local density of states (LDOS) measures the energy-weighted contribution of each atom to the local spectrum, and is intricately related to the atom-resolved band energy $\mathcal{E}_i$, which is sensitive to band filling and hence the total charge. On top of this, the frontier LDOS $\rho_i(E)$ samples the LDOS on a grid of probe energies with Lorentzian broadening around the frontier orbitals and characterizes metallicity and level alignment. A related quantity, the occupation window $N_i(E)$, counts the electrons an atom would hold if all states up to a probe energy were filled, weighted by a smooth Fermi function. All energy-resolved features can be evaluated on an absolute energy scale or referenced to a level determined from the same calculation, which improves transferability across structures with different level alignments. Formal definitions of all these quantities are given in Sec.~\ref{sec:methods:featurization}.\\

The descriptors enter the 5G-HDNNP through two routes. The pairwise MBO $B_{ij}$ is projected to the geometry-dependent atomic feature vectors in the form of a prefactor inside the pair and triplet summations of the radial and angular atom-centered symmetry functions.\cite{behler_atom-centered_2011} In order to prevent degeneracies (a single plus a triple bond must be distinguished from two double bonds), the raw values are passed through a tunable non-linear activation (Supplementary Sec.~\ref{sec:activations}). All other quantities ($n_i$, $\Delta n_i$, $\Lambda_i$, $\mathcal{E}_i$, $\rho_i(E)$, $N_i(E)$, and the chemical potential $\mu$ itself) are per-atom and can therefore be directly appended to the atomic descriptor vectors. 

The different types of descriptors can be combined in an arbitrary fashion. As the descriptors leave the HDNNP architecture untouched, the method is modular and generally applicable: applied on top of the electrostatics and charge-equilibration machinery of 3G and 4G models it yields 5G+q and 5G+QEq, respectively, and in each case only the definitions of the applied feature vectors change accordingly. The full program flow for 5G-HDNNP predictions is discussed in Sec.~\ref{sec:methods:featurization:program}.

In the grand-canonical case, the applied potential is considered in $\Ham$ as per-region on-site shifts $v_{\mathrm{ext}}$ and the density matrix is constructed at a fixed electron chemical potential $\mu$ instead of a fixed electron count. As a result, the electron reservoir and the bias are part of the TB calculation itself and propagate into the electronic-structure descriptors. These channels make the atomic descriptors explicitly potential-aware, allowing it to represent the grand potential $\Omega({R}; \Delta V)$ rather than a bias-unaware total energy.

Automatic differentiation of the generated features through the TB model yields forces, stress, and, optionally, training gradients with respect to all model parameters. Where necessary, we guard the automatic differentiation against the eigenvalue degeneracies that are often encountered in symmetric structures such as atomic chains and ribbons (see Supplementary Sec.~\ref{sec:degeneracies}).

For production calculations, we implement a highly efficient solver based on resolvents that scales linearly with system size. The linear-scaling evaluation of all descriptors and the implications for a global representation are discussed in Sec.~\ref{sec:methods:solvers}.

In the following sections we present a series of benchmark cases representing different types of systems, which cover increasingly challenging application scenarios.

\subsection{Au Adsorption on the Al-Doped MgO(001) Surface}

\begin{figure*}[!htb]
    \centering
    \includegraphics[width=\textwidth]{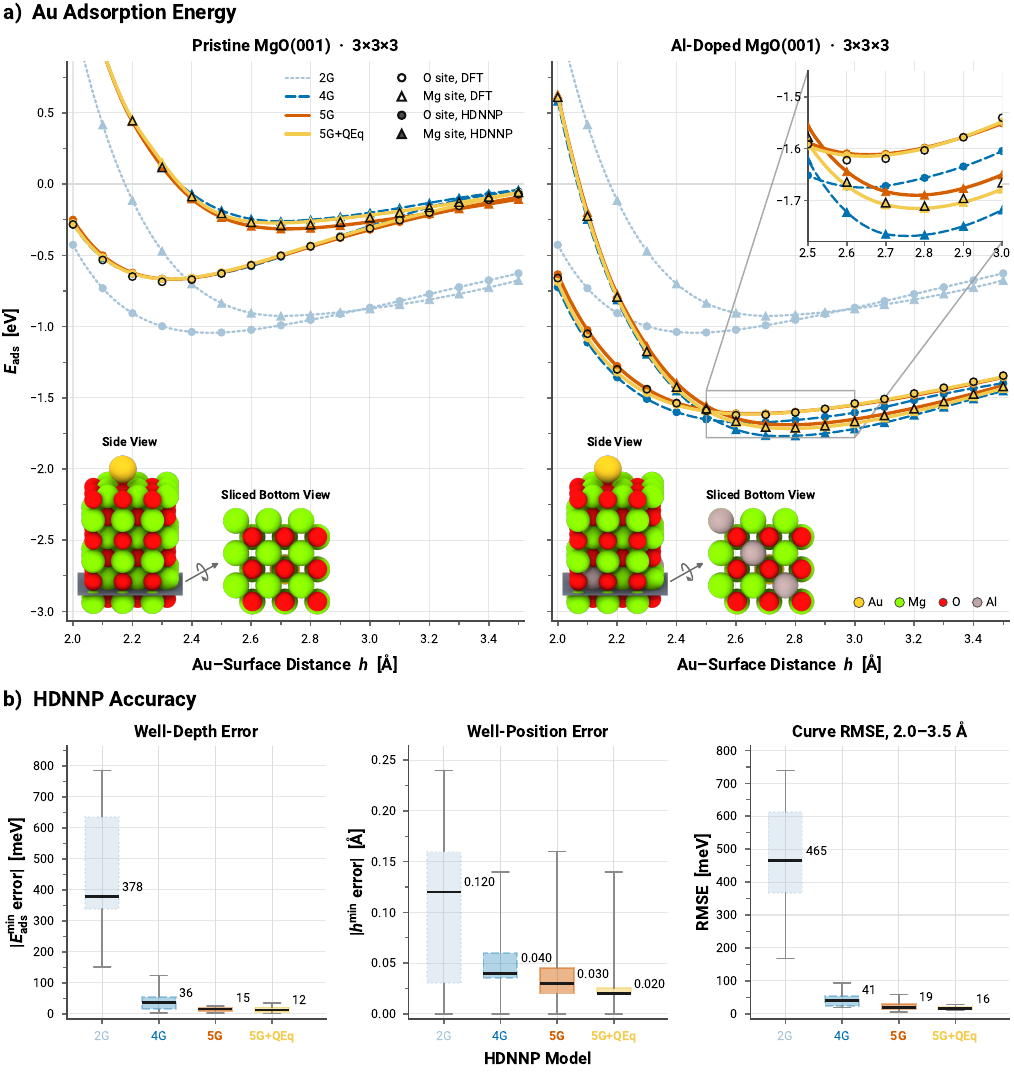}
    \caption{\textbf{Au atom adsorption on pristine and Al-doped MgO(001).} 
    \textbf{a)} Adsorption energy $E_{\mathrm{ads}}$ of an Au atom as a function of the distance above an O
    (circles) and a Mg (triangles) site of a pristine (left) and an Al-doped (right) $3\times3\times3$ slab. The DFT energies are shown in black with open markers,
    HDNNP predictions are represented by filled markers for 2G (light blue, dotted), 4G (dark blue, dashed), 5G (orange, solid), and 5G+QEq (yellow, solid). The inset on the right resolves the energy minimum region for the doped slab. All adsorption energies are given with respect to each model's clean slab and free atom energies. The local 2G-HDNNP can neither distinguish the doped from pristine surfaces nor different slab thicknesses thus yielding one averaged curve for each site,
    whereas the global 4G, 5G, and 5G+QEq methods accurately reproduce the near-degeneracy of the two adsorption sites in the doped slab and the higher stability of the O site at the pristine material.
    \textbf{b)} HDNNP accuracy with respect to DFT regarding well-depth, well-position, and curve RMSE (interquartile range), averaged over twelve curves per model (three slab thicknesses, each in the pristine or doped state, and evaluated at the O and Mg adsorption sites). The error decreases from 4G via 5G to 5G+QEq. The corresponding energy curves for all three slab thicknesses are shown in Supplementary \textbf{Fig.~\ref{fig:aumgo_curves}}.}
    \label{fig:aumgo_1}
\end{figure*}

The energetic differences in the adsorption of gold on pristine and doped magnesium oxide have become an important benchmark for non-local charge transfer at surfaces. It has been shown that 4G-HDNNPs are able to correctly distinguish both cases even if dopant atoms are located in deep layers outside the receptive field of the atomic environments~\cite{ko_fourth-generation_2021}. Therefore, as a first benchmark we investigate the performance of 5G-HDNNPs for this type of system using a recently published DFT dataset for a single gold atom adsorbed on pristine and aluminum-doped MgO(001) surfaces with slabs of increasing thicknesses ($3\times3\times3$, $3\times3\times4$, and $3\times3\times5$).\cite{knoll_runner_2026} The computational details for this system are given in Supplementary Sec.~\ref{sec:methods:comp:aumgo}.

At the pristine surface, a gold atom preferably adsorbs on top of an oxygen site while the Mg site is less favored (\textbf{Fig.~\ref{fig:aumgo_1}a}). Upon doping the slab with aluminium atoms far from the surface, the two adsorption sites become almost degenerate, with a slight preference for the magnesium site in the case of the smallest $3\times3\times3$ slab. This effect is caused by non-local charge transfer from the Al atoms to the gold atom. As the dopants are deeply buried, a short-ranged 2G-HDNNP model cannot distinguish the pristine and doped cases and produces averaged curves for all three slab thicknesses and the two doping states for each surface site (\textbf{Fig.~\ref{fig:aumgo_1}a} shows the 3$\times$3$\times$3 slab, see \textbf{Fig.~\ref{fig:aumgo_curves}} for data of all slab thicknesses). On the other hand, using globally equilibrated charges, 4G-HDNNPs take the charge transfer in the system into account and are thus able to correctly describe the adsorption curves with and without doping at both surface sites as well as the effect of slab thickness.

The 5G-HDNNP outperforms the accuracy of the 4G-HDNNP through its electronic band energy, bond order, and frontier LDOS descriptors even without explicit electrostatics and atomic charge labels. It consistently provides a higher accuracy compared to the 4G-HDNNP in representing well depth, well position, and overall energy curve profile (\textbf{Fig.~\ref{fig:aumgo_1}b}). Combining the 5G-HDNNP and charge equilibration (``5G+QEq'') further reduces the errors to about half of the 4G-HDNNP values. This improvement can be rationalized by a limitation of 4G-HDNNPs, which is the locality of the atomic electronegativities $\chi$ and hardnesses $J$. While the charges at the surface slightly change with slab thickness, the exclusive dependence of the $\chi$ and $J$ values in 4G-HDNNPs on the positions of the atoms in the local environment prevents their adjustment to these electronic changes. By augmenting the input features with non-local electronic structure information, 5G+QEq gains the flexibility to more accurately describe the subtle influence of the slab size. The training convergence and the test-set correlation of every model are shown in Supplementary Figs.~\ref{fig:aumgo_rmse} and~\ref{fig:aumgo_parity}.

\subsection{Charged Metal Clusters}

\begin{figure}[!htb]
    \centering
    \includegraphics{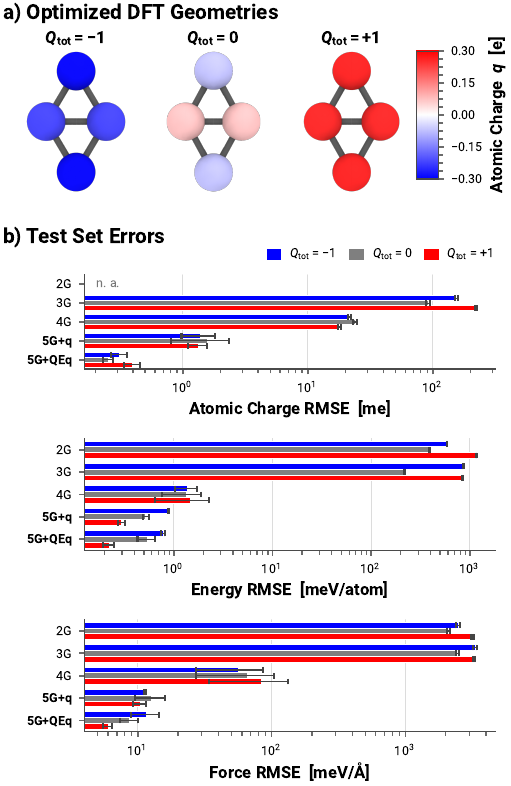}
    \caption{\textbf{Neutral and charged \ce{Cu4} clusters.} \textbf{a)}~DFT-optimized geometries of the anion, the neutral cluster, and the cation. While the geometries are nearly identical, the atomic charges change non-linearly with system charge $Q_{\mathrm{tot}}$.
    \textbf{b)}~Test set errors of atomic charges (top), energies (middle), and forces (bottom). 2G and 3G cannot distinguish the charge states resulting in large errors. While the 4G-HDNNP yields reduced errors, both 5G variants further improve every quantity substantially. A detailed analysis of the 3G- and 4G-HDNNP charge predictions, the underlying mechanism and ablation studies of the TB features are presented in Supplementary Figs.~\ref{fig:cu4_charges}, \ref{fig:cu4_ablation}, and~\ref{fig:cu4_sep}. Parity plots and training curves are shown in Supplementary Figs.~\ref{fig:cu4_parity} and \ref{fig:cu4_training}.}
    \label{fig:cu4_1}
\end{figure}

\begin{figure}[!htb]
    \centering
    \includegraphics{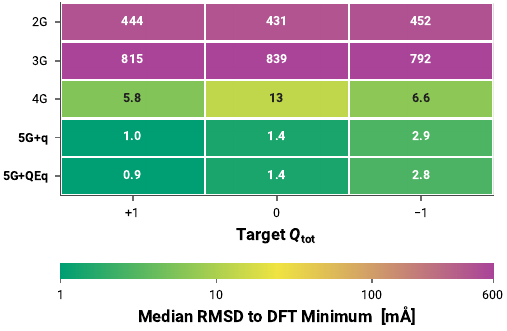}
    \caption{\textbf{Geometry Optimizations of \ce{Cu4} clusters in different total charge states.}  Each structure in the validation set of 13,540 \ce{Cu4} clusters (generated through \textit{ab initio} MD covering the three total charge states) was relaxed in each of the three total charges $Q_{\mathrm{tot}}$ with all five HDNNPs, resulting in 203,100 geometry optimizations. Shown is the median of the root mean square displacement (RMSD) relative to the respective DFT minimum geometry for each total charge state across all optimizations. The 2G- and 3G-HDNNP often move the geometry the wrong way, leading to large errors. The 4G-HDNNP recovers the DFT geometries in general well. 5G+q and 5G+QEq perform best, consistently yielding deviations below \SI{3}{\milli\angstrom}. A more detailed breakdown of the optimizations grouped by initial and target charge state is provided in Supplementary Figs.~\ref{fig:cu4_geoopt} and~\ref{fig:cu4_crossrelax}.}    
    \label{fig:cu4_2}
\end{figure}

Having confirmed that 5G-HDNNPs are able to describe a typical 4G-HDNNP benchmark case on non-locality with competitive accuracy, we now turn to more difficult systems.
In general, representing the PES of small metal clusters is straightforward even for simple local MLPs as long as the reference data is restricted to a single charge state. If data for multiple charge states is combined, in principle 4G-HDNNPs need to be applied. However, there are cases in which the limited flexibility of 4G-HDNNPs is evident. An example is the copper tetramer, \ce{Cu4}, in different total charge states (+1,0,-1), where QEq fails without electronic augmentation.

The challenge for this system is that the ground-state geometry for the three states is close to identical, while the atomic charges change non-linearly with system charge (\textbf{Fig.~\ref{fig:cu4_1}a}). This non-linearity cannot be captured by the essentially linear relationship between electronegativities and charges in QEq, because the environment-dependent electronegativities are very similar for all charge states. Computational details for this system are given in Supplementary Sec.~\ref{sec:methods:comp:cu4}.

We have investigated the accuracy of different HDNNP models including 2G- and 3G-HDNNPs (\textbf{Fig.~\ref{fig:cu4_1}b}), which are based on geometric information only and thus cannot be expected to resolve the different charge states when trained to the combined datasets. Consequently, 2G and 3G-HDNNPs yield averaged properties with large errors.

On the other hand, since QEq includes a global charge constraint, the 4G-HDNNP is able to recover the correct total charge of the system in all cases. However, the structural similarity of the minimum geometries in combination with the local environment-dependence of the $\chi$ and $J$ entering the QEq step limits the accuracy of the 4G-HDNNP charge training. Still, the energies and forces can be learned to good accuracy because the model can compensate for the inaccurate charge labels through flexibility in the atomic-energy part.

The 5G+q HDNNP provides an almost perfect representation of the three total charge states. The employed band energy descriptor carries most of the signal since it explicitly tracks the filling of energy levels (for ablation analysis, see Supplementary \textbf{Fig.~\ref{fig:cu4_ablation}}), which leads to a strong improvement in the energies and forces (parity plots in Supplementary \textbf{Fig.~\ref{fig:cu4_parity}}). As for the Au/MgO system, we find that the combined flexibility of 5G+QEq performs best in terms of training error. This improved accuracy has a measurable impact. For geometry optimizations of a large validation set covering all three total charge states only the two 5G variants exhibit small root mean square displacements (RMSD) with respect to the DFT minimum geometries (\textbf{Fig.~\ref{fig:cu4_2}} and Supplementary \textbf{Fig.~\ref{fig:cu4_geoopt}}).

\subsection{Cumulene and Polyyne Molecules}

\begin{figure*}[!htb]
    \centering
    \includegraphics[width=\textwidth]{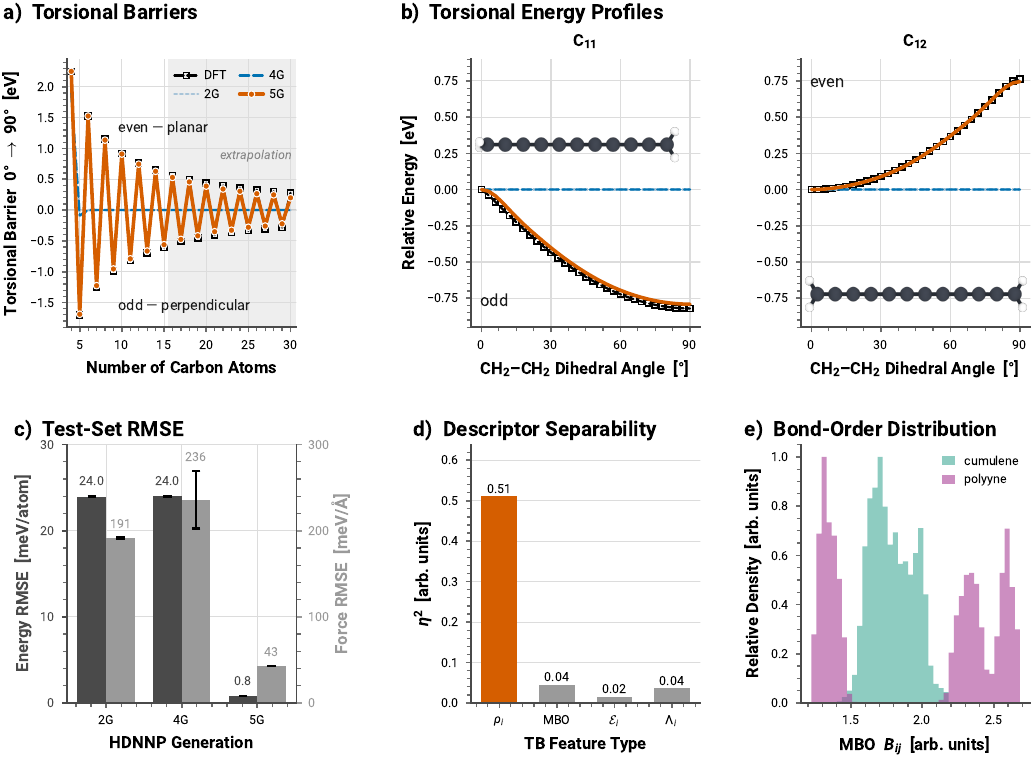}
    \caption{\textbf{Torsional energy barriers of cumulene molecules.}
    \textbf{a)}~Barrier for a rotation from $0^\circ$ to $90^\circ$ between the two terminal-CH$_2$ groups as a function of the number of carbon atoms from $n=4$ to 30. Molecules with $n\leq15$ were included in the training, while molecules with $n\ge 16$ are in the extrapolation regime (gray shade). The DFT reference (black) decays slowly with growing chain length and oscillates between a positive barrier for even $n$ (planar geometry of $0^\circ$ is favored) and a negative barrier for odd $n$ (perpendicular geometry of $90^\circ$ is favored). The 2G-HDNNP (light blue, dotted) and the 4G-HDNNP (dark blue, dashed) yield essentially no barrier beyond $n\approx5$, while the 5G-HDNNP (orange, solid) matches the DFT values over the entire range, with slight underestimation for the longest chains in the extrapolation regime.
    \textbf{b)}~Example energy profiles for the odd-case C$_{11}$ (left) and the even-case C$_{12}$ molecules (right) with insets showing the minimum energy geometries. The profiles for all molecules $n=4$--$30$ are given in Supplementary \textbf{Fig.~\ref{fig:chains_torsion}}.
    \textbf{c)}~Test set energy and force RMSEs. Whiskers mark the committee spread. 
    \textbf{d)}~Proportion of variance $\eta^2$ explained in each TB descriptor family by the cumulene/polyyne bonding-pattern classification on a subset of the training dataset (see Supplementary Sec.~\ref{sec:methods:comp:cumulene}) and \textbf{e)}~distribution of the raw Mayer bond order values, showing
    the single/double/triple-bond populations to be resolved by the MBO prefactor. Parity plots and the training curves of all models are shown in Supplementary Figs.~\ref{fig:chains_parity} and~\ref{fig:chains_training}.}
    \label{fig:chains_1}
\end{figure*}

\begin{figure*}[!htb]
    \centering
    \includegraphics[width=\textwidth]{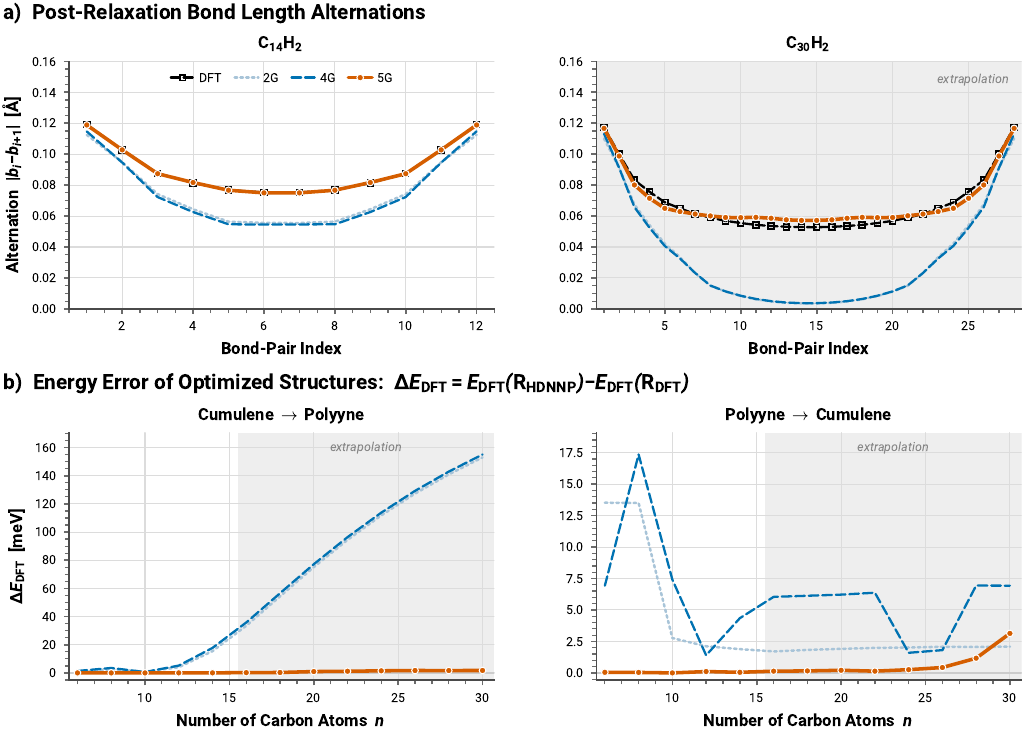}
    \caption{\textbf{Interconversion of cumulene and polyyne molecules.}
    \textbf{a)}~Absolute differences $|b_i-b_{i+1}|$ between neighboring CC bond lengths along the carbon backbones after optimizing cumulene starting geometries with one of the two H atoms removed at each end (resulting in polyyne terminations). 
    For \ce{C14H2} (inside the training range, left) the 2G- and 4G-HDNNP are still able to produce an (underestimated) alternation of bond lengths, since the information about the terminations is transported to the chain center through the atomic forces, which have twice the receptive field of the atomic energies in local MLPs. In the case of \ce{C30H2} (extrapolation regime, shaded, right), both the 2G and the 4G-HDNNP erroneously maintain the equal lengths of the original double bonds. Only the 5G-HDNNP yields the correct alternating single--triple bond pattern in the center for all molecules.
    \textbf{b)}~Differences between the DFT single point energies of the HDNNP-relaxed structures and the DFT-optimized geometries as a function of the number of carbon atoms for both relaxation directions, cumulene~$\rightarrow$~polyyne (H removal, left) and polyyne~$\rightarrow$~cumulene (H addition, right); the shaded regions mark molecule sizes beyond the training set. The 5G-HDNNP predicts accurate minimum geometries for all molecules resulting in small energy errors, with a moderate inclination to retain minor bond alternation in the longest cumulenes. The 2G- and 4G-HDNNP behave very similarly, with a linear growth of error due to the missing bond alternation in polyynes (left). On the right, the overall preference of the trained 2G and 4G HDNNPs for equidistant bonds results in smaller errors for the polyyne~$\rightarrow$~cumulene transition. The corresponding per-atom energy errors are shown in Supplementary \textbf{Fig.~\ref{fig:chains_interconv}}.}
    \label{fig:chains_2}
\end{figure*}

A challenging molecular benchmark system, first presented by Unke \textit{et al.}~\cite{unke_machine_2021}, is the torsional barrier of the dihedral angle between the terminal methylene groups in cumulene molecules of composition C$_n$H$_4$. The equilibrium angle is dictated by the formation of mutually orthogonal $\pi$ orbitals along the carbon backbone, which result in minimum energy dihedral angles of 0$^{\circ}$ for even $n$ and 90$^{\circ}$ for odd $n$. Breaking these $\pi$ bonds by rotating the methylene groups is associated with a high energy barrier, even for molecules far longer than typical short-range cutoff radii or message passing receptive fields. This results in very long-ranged electronic effects that cannot be captured by the electrostatic terms of 3G- or 4G-HDNNPs.

Here, we further increase the complexity of this system by a complementary setup: in contrast to the cumulated double bonds in C$_n$H$_4$, which all have approximately the same length, the same carbon atom chains terminated instead by single hydrogen atoms at each end (polyynes, C$_n$H$_2$) form alternating single and triple bonds with very different lengths. Again, this effect is mediated by the global electronic structure of the system that is governed only by the terminations. In local MLPs, atoms in the center of long molecules receive no information about the termination, CH or CH$_2$, and consequently cannot structurally adapt to the respective molecular system. 

For a most challenging benchmark scenario, we train on a combined dataset of C$_n$H$_4$ and C$_n$H$_2$ molecules with $n=4$~to~15 and evaluate the performance of 2G-, 4G-, and 5G-HDNNP on two separate tasks: reproducing the dihedral angle rotation barrier in cumulenes and predicting the correct bonding pattern along the carbon chain and ground-state energy when relaxing out-of-equilibrium molecules obtained from switching their terminations. We probe two relaxation directions: starting in the cumulene geometry and replacing the CH$_2$ by CH groups (cumulene~$\rightarrow$~polyyne) and starting in the alternating polyyne geometry and replacing the CH termini by CH$_2$ (polyyne~$\rightarrow$~cumulene). Computational details for this system are given in Supplementary Sec.~\ref{sec:methods:comp:cumulene}.

As expected, local MLPs like 2G-HDNNPs can only capture the torsion-dependent potential in their receptive field, i.e., the shortest molecule in the present case (\textbf{Fig.~\ref{fig:chains_1}a}). For longer molecules, like C$_{11}$H$_4$ and C$_{12}$H$_4$ (\textbf{Fig.~\ref{fig:chains_1}b}), the relative energy of both conformers is the same. Moreover, also 4G-HDNNPs, which transmit non-local information through scalar channels, cannot capture this effect since rotation does not lead to substantial changes in the charge descriptors along the carbon chain. This is because the dihedral angle rotation does not alter any pairwise distances in the molecule, except for the hydrogen-hydrogen distances between the two terminal groups with a very small impact on the respective off-diagonal elements in the Coulomb matrix of QEq, resulting in too weak signals to account for the energy change. Contrarily, the 5G-HDNNP resolves the actual electronic structure of the entire system, thus predicting the torsional barrier for all molecular sizes with high accuracy. We note that also MLPs like MFN~\cite{batatia_equivariant_2024} and LOREM~\cite{rumiantsev_learning_2026} have demonstrated their ability to capture this effect, but require an extension of the global information exchange by more complex equivariant features.

The same trend in HDNNP model performance is observed in geometry optimizations. The 5G-HDNNP predicts the correct alternating bond pattern in the center of long molecules after switching cumulenes to polyynes, whereas 2G- and 4G-HDNNPs significantly underestimate bond alternation, e.g. for C$_{14}$H$_2$ (\textbf{Fig.~\ref{fig:chains_2}a, left}). Even when extrapolating beyond the training dataset to the transition from \ce{C30H4} to \ce{C30H2} (\textbf{Fig.~\ref{fig:chains_2}a, right}), the 5G-HDNNP predicts the correct alternation profile, while 2G- and 4G-HDNNP wrongly predict cumulated double bonds in the central region of the molecule. 

Moreover, the geometries optimized by 5G-HDNNP are energetically close to the DFT ground state across the entire range of chain lengths for both optimization directions (\textbf{Fig.~\ref{fig:chains_2}b}). When targeting the polyyne geometry, 2G and 4G models exhibit errors that grow roughly linearly with system size in the extrapolation regime. Conversely, optimizations from polyyne to cumulene geometries yields lower deviations from DFT, with 2G-HDNNP predicting minimum geometries remarkably close to the DFT optimum even in the extrapolation regime. However, we posit that the model produces the correct output for the wrong reason: lacking signal from the chain termini, the trained 2G-HDNNP in this case arbitrarily favors the homogeneous cumulene bond lengths over the alternating pattern and simply predicts this structure across all chain lengths and for both types of molecules.

The improved accuracy of 5G-HDNNPs is also reflected in the test set errors on total energies and atomic force components which improve by a factor of 30 for energies and 4.5 to 5.5 for forces (\textbf{Fig.~\ref{fig:chains_1}c}). This improvement is carried by a combination of the frontier LDOS and MBO descriptors (\textbf{Fig.~\ref{fig:chains_1}d/e}): breaking the conjugated $\pi$-network shifts the frontier orbitals of the molecule, which is captured by probing the area around the Fermi level with $\rho_i$. Additionally, changes in the bonding pattern are distinguished naturally by MBO features. The separability measure $\eta^2$ underlying this analysis is defined in Supplementary Sec.~\ref{sec:methods:comp:cumulene}.

\subsection{Confinement in Graphene Nanoribbons}

\begin{figure}[!htb]
    \centering
    \includegraphics{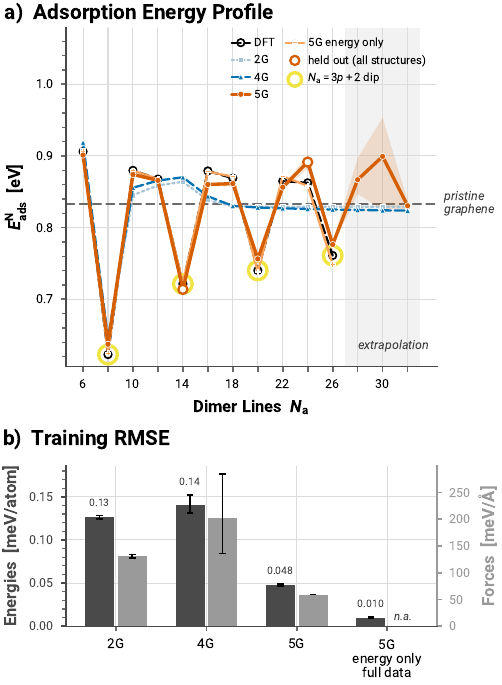}
    \caption{\textbf{Nitrogen atom adsorption on armchair graphene nanoribbons.} 
    \textbf{a)}~Adsorption energy versus ribbon width. The DFT profile shows the characteristic $N_\mathrm{a}=8,14,20,26=3p+2$ counting-rule dips of reduced adsorption energy at quametallic ribbons (highlighted in yellow). 2G-HDNNP and 4G-HDNNP reproduce such a minimum only for the narrowest ribbons and approach the graphene limit for larger ribbons. Two separate 5G-HDNNPs were trained with slightly different training protocols, and both follow the DFT profile with high accuracy. A production model (``5G'', dark orange, full circles) was trained on total energies and atomic forces, with a held-out test set that included all ribbons with $N_\mathrm{a}=14$ and $24$ (large open orange circles). The correctly predicted minimum at $N_\mathrm{a}=14$ is therefore a genuine prediction. This model also extrapolates with low fidelity (large committee disagreement, shaded orange region) to unseen, larger ribbons. A second 5G-HDNNP (``5G energy only'', light orange, plus sign) was trained on the full set of available data and additional structures with large thermal fluctuations to test the fitting capacity and robustness of the model. This model reproduces the DFT curves with almost perfect agreement.
    \textbf{b)}~Training set energy and force RMSE obtained with the different HDNNP generations. The selection of the frontier-LDOS channels, energy parity plots and training curves are shown in Supplementary Figs.~\ref{fig:ribbons_snr}, \ref{fig:ribbons_parity} and~\ref{fig:ribbons_training}.}
    \label{fig:nanoribbons_1}
\end{figure}

Some of the benchmark systems discussed in this work, like the dihedral angle rotation in cumulene, can also be described by communicating more sophisticated geometric information through equivariant tensors. For example, LOREM~\cite{rumiantsev_learning_2026} and MFN~\cite{batatia_equivariant_2024} demonstrate that this is a viable strategy for some types of non-local effects. However, confinement effects such as the adsorption on graphene nanoribbons discussed in the introduction carry basically no geometric signal while deeply affecting the electronic structure of the system.~\cite{son_energy_2006} To investigate the accuracy of 5G-HDNNPs for this system, here, we study the adsorption of a single nitrogen atom on graphene nanoribbons of increasing width. For simplicity, we examine only vertical adsorption energetics. Computational details for this system are given in Supplementary Sec.~\ref{sec:methods:comp:nanoribbons}.

The DFT adsorption energy profile is dominated by characteristic minima at regular intervals, corresponding to the well-documented $3p+2$ counting rules (\textbf{Fig.~\ref{fig:nanoribbons_1}a}).~\cite{son_energy_2006} This effect, reflecting changes in the band gap of the material, is completely missed by all models without explicit electronic structure information: 2G- and 4G-HDNNP retrieve some signal for small ribbon widths, where information is still within the atomic cutoff radii, but, as expected, both yield constant energies for the larger ribbons.

Employing electronic structure features, most notably the frontier LDOS probes, 5G-HDNNP reproduces the periodic minima with great accuracy and tight committee agreement up to the largest ribbons in the training set. Two widths whose ribbons were fully held-out from the training dataset ($N_\mathrm{a}=14$ and 24), one of them a $3p+2$ minimum geometry, are described with excellent accuracy, with only a slight overestimation of the adsorption energy for the larger of the two. This model even stably extrapolates, albeit with larger committee disagreement, to unseen ribbons. Compared to the previous HDNNP generations, 5G-HDNNP reduces the training errors of energies and forces by a factor of two or three (\textbf{Fig.~\ref{fig:nanoribbons_1}b}). However, we note that for all HDNNP generations the energy training errors are below 0.16 meV/atom and thus extremely low. Since errors that small are typically considered as an indication for high-quality MLPs, we conclude that in the present case even these extremely low errors do not ensure that the physical properties of the system are correctly captured. Instead, the investigation of specific properties like the adsorption energy as a function of ribbon size is required to reveal failures hidden behind the seemingly low errors. As a further evidence, we examine the importance of the electronic signal for this specific task by training a 2G-HDNNP with a cutoff radius that encompasses all ribbons in the training set completely. While this local potential is capable of learning the dips at ribbon widths represented in the training data, it completely misses the held-out dip at $N_\mathrm{a}=14$ (\textbf{Fig.~\ref{fig:ribbons_2g_capacity}}).

Finally, to explore the accuracy limit that can be obtained by 5G-HDNNPs, we trained a second 5G model on energies only using all available structures, including the previously held-out ribbons and additional structures with large thermal fluctuations. In spite of the introduced noise, this model still captures all adsorption energies with very high accuracy.

\subsection{Grand-Canonical Ensemble}

\begin{figure*}[!htb]
    \centering
    \includegraphics[width=\textwidth]{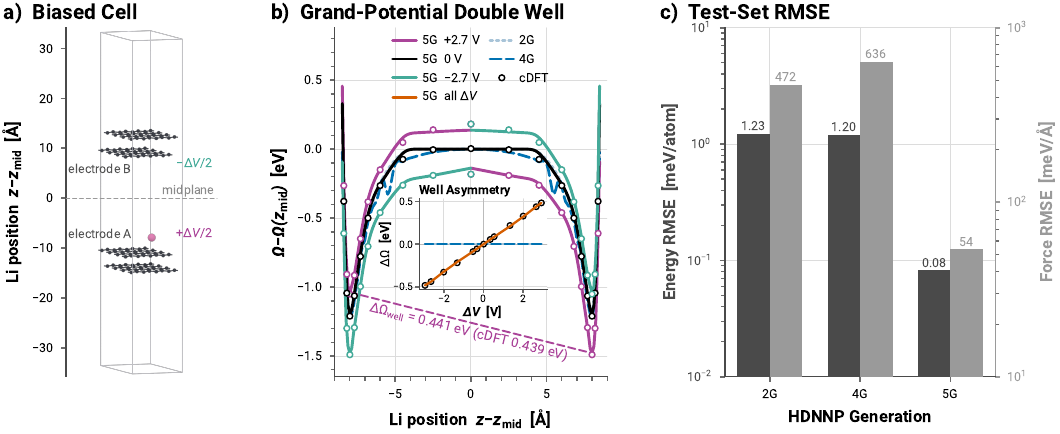}
    \caption{\textbf{Li atom between two bilayer graphene electrodes.}
    \textbf{a)}~Side view of the 129-atom cell: the bias $\pm\Delta V/2$ is
    applied antisymmetrically to the two electrodes as an external on-site
    potential, and the TB features are evaluated at fixed chemical potential.
    \textbf{b)}~Grand potential $\Omega$ as a function of the Li atom position referenced to the midplane. 5G-HDNNP (solid lines) can resolve the bias and
    reproduces the tilting of the double well in accordance with the applied potentials $+2.7$~V (purple), $0$~V (black), and $-2.7$~V (green), whereas 2G (light blue, dotted, overlapped by 5G at 0~V) and 4G (dark blue, dashed) yield a single bias-independent
    curve. Open circles are the constrained DFT references for each potential. \textit{Inset:} well
    asymmetry $\Delta\Omega_\mathrm{well}$ over the full grid consisting of 13 different bias values,
   accurately reproduced by 5G (orange, solid) against cDFT. The bias-independent 2G- and 4G baselines remain constant.
    \textbf{c)}~Committee test set RMSE for energies (left axis) and forces (right
    axis). The capacitive response of the cell, the Li charge along the transfer coordinate, parity plots and training curves are shown in Supplementary Figs.~\ref{fig:li_gc}, \ref{fig:li_charge}, \ref{fig:li_parity} and~\ref{fig:li_training}.}
    \label{fig:ligraphene_1}
\end{figure*}

Beyond capturing physical characteristics that are invisible to purely geometric descriptors, embedding an explicit electronic structure into the model supplies a key quantity inaccessible to conventional MLPs: the chemical potential $\mu$. By fixing $\mu$ instead of the total electron count, we can take 5G-HDNNPs from the canonical to the grand-canonical ensemble. To demonstrate this, we construct a very simple model electrochemical cell consisting of a single Li atom between two bilayer graphene electrodes held at a potential difference $\Delta V$ (\textbf{Fig.~\ref{fig:ligraphene_1}a}). The bias enters the TB layer as an antisymmetric atom-specific potential, such that the entire band structure and all derived descriptors become potential-aware. Correspondingly, reference labels are the grand potential $\Omega = E - \sum_R \mu_R \Delta N_R$, where $R$ runs over the two constrained electrode regions, obtained from constrained DFT (cDFT) calculations~\cite{kaduk_constrained_2011} at different biases (Supplementary Sec.~\ref{sec:cdft}). Computational details for this system are given in Supplementary Sec.~\ref{sec:methods:comp:gc}.

At zero potential, the energy profile of the lithium ion traversing the vacuum between the two electrodes is a perfectly symmetric double well with a depth of $-1.2$~eV (\textbf{Fig.~\ref{fig:ligraphene_1}b}). Upon applying a bias of $\pm2.7$~V, the double well develops a characteristic asymmetric tilt of $\pm0.44$~eV. The canonical 2G-HDNNP model tracks the zero potential profile with decent accuracy but has no intrinsic capability to take the varying bias potential into account. Therefore, it produces identical curves for all bias values. The same holds for 4G-HDNNP: because the bias is applied at fixed geometry and at fixed total charge, the charge equilibration scheme, which depends only on these properties, returns identical atomic charges and hence the identical energy for every bias, while the bias-induced atomic charge variations cannot be captured. The associated noise enters the predictions as spread between the committee members, leading to oscillatory behavior in the interpolated regime between training data points.

In contrast, the 5G-HDNNP resolves the different setups through its potential-aware descriptors and reproduces the cDFT tilt to within 2~meV. This is equally reflected in the test errors, which improve by more than an order of magnitude on the energies and roughly tenfold on the forces (\textbf{Fig.~\ref{fig:ligraphene_1}c}; parity plots in Supplementary \textbf{Fig.~\ref{fig:li_parity}}). The Li charge predicted along the transfer coordinate by a separately trained 5G+q charge stage follows the constrained DFT reference at every bias (Supplementary \textbf{Fig.~\ref{fig:li_charge}}). 
Scanning the bias $\Delta V$ along a grid of 13 values in the range $\pm2.9$~V, we find that the 5G-HDNNP tracks the asymmetry of the cDFT energy well to a median deviation of 1.7\%, with a maximum deviation of 4.1\%, while 2G and 4G, as expected, show a flat signal (\textbf{Fig.~\ref{fig:ligraphene_1}b, inset}).

\section{Discussion}

In this work, we have developed a fifth-generation high-dimensional neural network potential (5G-HDNNP) that leverages explicit physical information about the discrete electronic states of a system and their occupations up to a globally shared Fermi level, which makes it possible to capture non-local electronic structure effects in the canonical and grand-canonical ensemble. Using an efficient tight-binding (TB) calculation in an orthogonal, minimal basis, we extract characteristic features from the density matrix and eigenspectrum of the system, such as the Mayer bond order or the frontier local density of states. This supplies direct physically interpretable information that was inaccessible to previous MLP generations. Orbital overlap, the appearance or loss of degeneracies, and the opening and closing of a band gap can only be understood at the level of discrete electronic states, and resolving these steps becomes possible in the fifth generation.

Across five systems of increasing electronic complexity, 5G-HDNNP resolves effects that follow directly from shifts in the discrete electronic spectrum. It reproduces non-local charge transfer effects in the prototypical 4G-HDNNP model system, Au adsorbed on an Al-doped MgO surface slab, separates the total charge states of small \ce{Cu4} clusters whose local geometries are essentially identical, follows the oscillating parity of the torsion barrier in odd and even cumulenes and predicts bonding patterns in mixed cumulene-polyyne optimizations far beyond the training range, and predicts the $3p+2$ confinement dips in graphene nanoribbons of increasing width. Since the electronic structure descriptors integrate smoothly with the machinery of the earlier generations, 5G-HDNNP subsumes the capabilities of its predecessors, in the same way as earlier generations generalized previous ones.

The explicit Fermi level provides access to the grand-canonical ensemble in a natural way. Holding it fixed simulates the exchange of electrons with an infinite reservoir, and imposing regional potentials on the explicit Hamiltonian models a potential gradient across the simulation cell. Because the Fermi level is aligned globally, this response has infinite range and is resolved exactly. We have demonstrated this using the potential energy surface of a lithium atom/bilayer graphene model electrode under an applied bias potential employing reference data produced with constrained DFT. This enables an all-atom treatment of two-electrode potentiostats in molecular dynamics simulations. We expect the resolution of the electronic structure to be particularly valuable at electrodes, where the filling and emptying of bands under an applied potential governs the interfacial chemistry.

These capabilities come at an increased computational cost that still remain compatible with large-scale simulation. The TB featurization library is implemented in the stand-alone Python package \texttt{tbjax}, based on JAX, supports periodic boundary conditions (PBC), full automatic differentiation, and multi-GPU evaluation. It provides clean interfaces to couple to any MLP code, which makes discretized electronic structure information available beyond the current prototypical case of HDNNPs. We implement resolvent-based solvers that scale linearly with system size while preserving the global electronic structure. Systems of $2\times10^5$ atoms fit into the memory of a single H100 GPU, extending to about one million atoms for a full node with eight H100 GPUs. The full timing for the 5G-HDNNP evaluation with the frontier-LDOS descriptor including the TB step is about 120 $\mu$s/atom/step for a bulk water box enabling about 1 ns MD with 0.5 fs timestep for a system consisting of 10,000 atoms in roughly four weeks. This is about 1.5 times slower than a 4G-HDNNP running on 96 CPU cores~\cite{knoll_runner_2026}.

We regard the inclusion of electronic state information as the next step in the evolution of MLPs. While the approximations chosen here are known to work well in many instances and strike a favorable balance between resolution and speed, for some systems a richer description will be required. Coupling the electronic structure calculation directly to the machine learning model is what makes such approximations affordable, since the non-linear network corrects the deficiencies of the TB description in the feature space.
With the electronic states themselves now part of the atomic representation, the phenomena that are decided by the electrons rather than by the nuclei, from charge transfer and quantum confinement to electrochemistry under potential control, come within reach of atomistic simulations at the scale of real materials.

\section{Methods}

\subsection{The Tight-Binding Layer}
\label{sec:methods:tb}

\subsubsection{Hamiltonian}
\label{sec:methods:tb:hamiltonian}

The Hamiltonian $\Ham$ is constructed in an orthogonal minimal
$sp^3$ basis consisting of one $s$ and three $p$ orbitals per atom, giving an
$M\times M$ matrix with $M=4N$ for $N$ atoms, with the overlap matrix being the identity matrix. On-site energies are element-dependent,
\begin{equation}
  H_{\mu\mu} =
  \begin{cases}
    \varepsilon^i_s, & \; \mu \in \{s\}, \\
    \varepsilon^i_p, & \; \mu \in \{p_{x}, p_{y}, p_{z}\},
  \end{cases}
\end{equation}
with the three $p$ levels degenerate (no crystal-field splitting).
Interatomic $4\times4$ blocks are built from Slater-Koster (SK)
two-center integrals~\cite{slater_simplified_1954} with exponential radial dependence,
\begin{equation}
  V_c(r_{ij}) = a_c^{ij}e^{-\beta_c^{ij} r_{ij}},
  \; c\in \{ss\sigma, sp\sigma, pp\sigma, pp\pi\}.
  \label{eq:sk_radial}
\end{equation}
Parameters are stored per element and combined for unlike pairs as
geometric mean in case of the prefactor $a_c$ and as arithmetic mean for the decay factor $\beta_c$,
\begin{align}
    a_c^{ij} &= \operatorname{sign}\!\bigl(a_c^{i}\bigr)
        \sqrt{\bigl|a_c^{i}a_c^{j}\bigr|},\\
  \beta_c^{ij} &= \tfrac12\bigl(\beta_c^{i}+\beta_c^{j}\bigr),
  \label{eq:combining}
\end{align}
so that the heteronuclear hopping is the geometric mean of the two
homonuclear hoppings, $V_c^{ij}(r)=\sqrt{V_c^{ii}(r)V_c^{jj}(r)}$.

With the direction cosines $(n_x,n_y,n_z)=\mathbf{r}_{ij}/r_{ij}$ the SK block is
\begin{align}
  H_{s,s}     &= V_{ss\sigma}\;, \\
  H_{s,p_\alpha}   &= n_\alpha\,V_{sp\sigma}\;, \\
  H_{p_\alpha,p_\beta} &= n_\alpha n_\beta V_{pp\sigma} + (\delta_{\alpha\beta}- n_\alpha n_\beta) V_{pp\pi}\;,
\end{align}
where $\alpha, \beta \in \{x, y, z\}$ and $H_{p_\alpha,s}=-H_{s,p_\alpha}$ by parity. Each block is multiplied by a cosine cutoff to ensure smoothness,
\begin{equation}
  \tilde{\Ham}_{ij} = \Ham_{ij}\,f_\mathrm{c}(r_{ij}),   
\end{equation}
where
\begin{equation}
    f_\mathrm{c}(r_{ij}) = 
    \begin{cases}
        \frac{1}{2}\left[\cos\!\left(\frac{\pi\,r_{ij}}{r_\mathrm{cut}}\right)+1\right], & r_{ij} \le r_\mathrm{cut} \\[1ex]
        0, & r_{ij} > r_\mathrm{cut}
    \end{cases}
    \label{eq:cutoff}
\end{equation}
All quantities are evaluated in atomic units.

\subsubsection{Slater-Koster parameterization}
\label{sec:methods:tb:sk}

Element parameters are obtained by a two-point exponential fit to
tabulated SK integrals~\cite{papaconstantopoulos_handbook_2015} at the first- and
second-neighbor distances of the elemental reference crystal,
\begin{equation}
  a_c = \operatorname{sign}_c\,|V_c(r_1)|\,e^{\beta_c r_1},
  \;
  \beta_c = \frac{\ln\left|V_c(r_1)/V_c(r_2)\right|}{r_2-r_1}\quad.
\end{equation}
$\operatorname{sign}_c$ follows the convention $a_{ss\sigma},a_{pp\pi}<0$; $a_{sp\sigma},a_{pp\sigma}>0$. For elements without tabulated data we use Harrison's universal law~\cite{harrison_electronic_1989},
\begin{equation}
    V_c(d)=\eta_c/d^2\;,
\end{equation}
as a fallback ($\eta_{ss\sigma}=-1.40$, $\eta_{sp\sigma}=1.84$,
$\eta_{pp\sigma}=3.24$, $\eta_{pp\pi}=-0.81$ in Ha\,Bohr$^2$), represented by the exponential of Eq.~\eqref{eq:sk_radial} that reproduces its value and logarithmic derivative at an element-specific reference distance $d_0$, i.e., $a_c=(\eta_c/d_0^2)\,e^{2}$ and $\beta_c=2/d_0$.

For simplicity, the parameters are held fixed during HDNNP training by default, even though gradients are generally available, in principle allowing their training.

\subsubsection{Density matrix and electron counting}
\label{sec:methods:tb:density_matrix}

The finite-temperature single-particle density matrix is given by
\begin{equation}
  \DM = 2 f(\Ham-\mu)\;,
  \label{eq:dm}
\end{equation}
with the Fermi-Dirac distribution $f(x) = \bigl[1+e^{x/k_\mathrm{B}T}\bigr]^{-1}$ and spin degeneracy included. In canonical mode the chemical potential is determined from
\begin{equation}
  \operatorname{Tr}\DM = N_\mathrm{el}
  = \sum_{i=1}^{N} n_\mathrm{val}(Z_i) - Q,
  \label{eq:nel}
\end{equation}
by bisection in the dense solver, or by safeguarded Newton iterations in the iterative solvers. For $n_\mathrm{val}$, only the outermost $s$ and $p$ electrons are
counted ($d$ and $f$ are treated as core), and anomalous configurations follow the experimental occupation (e.g. Au: one $sp$ electron). Equation~\eqref{eq:nel}
makes the total charge $Q$ an explicit input of the method.
The grand-canonical approach is described in Sec.~\ref{sec:methods:gc}.

\subsection{Featurization of the Electronic Structure}
\label{sec:methods:featurization}

We extract the following scalar features from the density matrix $\mathbf{P}$ of the system:
\begin{align}
  \text{Mayer bond order:}\quad
  & B_{ij} = \sum_{\kappa\in i}\sum_{\nu\in j} P_{\kappa\nu}^2,
  \label{eq:mbo}\\
  \text{LDOS band center:}\quad
  & \Lambda_i = \frac{\operatorname{Tr}_i[\Ham\DM]}{\operatorname{Tr}_i[\DM]},
  \label{eq:bandcenter}\\
  \text{local band energy:}\quad
  & \mathcal{E}_i = \operatorname{Tr}_i[\Ham\DM],
  \label{eq:bandenergy}\\
  \text{population:}\quad
  & n_i = \operatorname{Tr}_i[\DM],
  \label{eq:pop}\\
  \text{excess population:}\quad
  & \Delta n_i = n_i - n_\mathrm{val}(Z_i),
  \label{eq:dn}
\end{align}
with $\operatorname{Tr}_i[\cdot]=\sum_{\kappa\in i}[\cdot]_{\kappa\kappa}$ denoting the partial trace over the four orbitals of atom $i$. Moreover, the chemical potential $\mu$ itself can be used as a feature.

Additionally, we evaluate two energy-resolved feature families on grids of probe energies $\{E_m\}$. The frontier LDOS,
\begin{equation}
    \rho_i(E_m) = -\frac{1}{\pi}\,\mathrm{Im}\,
    \operatorname{Tr}_i\!\left[(E_m+i\eta-\Ham)^{-1}\right]\,,
    \label{eq:ldos}
\end{equation}
follows from the retarded Green's function with Lorentzian broadening $\eta$ (half width at half maximum) on one or multiple fixed grids of energies around the Fermi level of the reference system.

Since a sharp state sweeping past a probe energy makes the per-level sensitivity of Eq.~\eqref{eq:ldos} arbitrarily large at small $\eta$, we complement it with the bounded occupation windows
\begin{equation}
    N_i(E_m) = \operatorname{Tr}_i\!\left[2 f_{T_\mathrm{w}}(\Ham - E_m)\right] \in [0, 8],
    \label{eq:occ}
\end{equation}
which count the per-atom number of electrons below a smoothly clipped probe energy, broadened by the window smearing $T_\mathrm{w}$.

The probe grids are specified either on an absolute energy scale or as offsets from a per-structure electronic reference level $\varepsilon_\mathrm{ref}$ obtained from the same calculation. 

\subsubsection{Invariances}
\label{sec:methods:featurization:invariances}

The behavior of the Hamiltonian under a uniform shift $\Ham\to\Ham+c\mathbf{1}$ influences the stability of the descriptors with respect to extrapolation beyond the training data. The bond order $B_{ij}$ and population $n_i$, $\Delta n_i$ are invariant, whereas $\Lambda_i$ shifts by $c$, $\mathcal{E}_i$ by $c\,n_i$ and $\rho_i(E;\Ham+c\mathbf{1})=\rho_i(E-c;\Ham)$. Since the reference level $\varepsilon_\mathrm{ref}$ shifts by exactly $c$, the Fermi-referenced variants of all energy-resolved features are invariant as well. 

\subsubsection{Server--Client Implementation Paradigm of 5G-HDNNPs}
\label{sec:methods:featurization:program}

\begin{figure*}[!htb]
    \centering
    \includegraphics{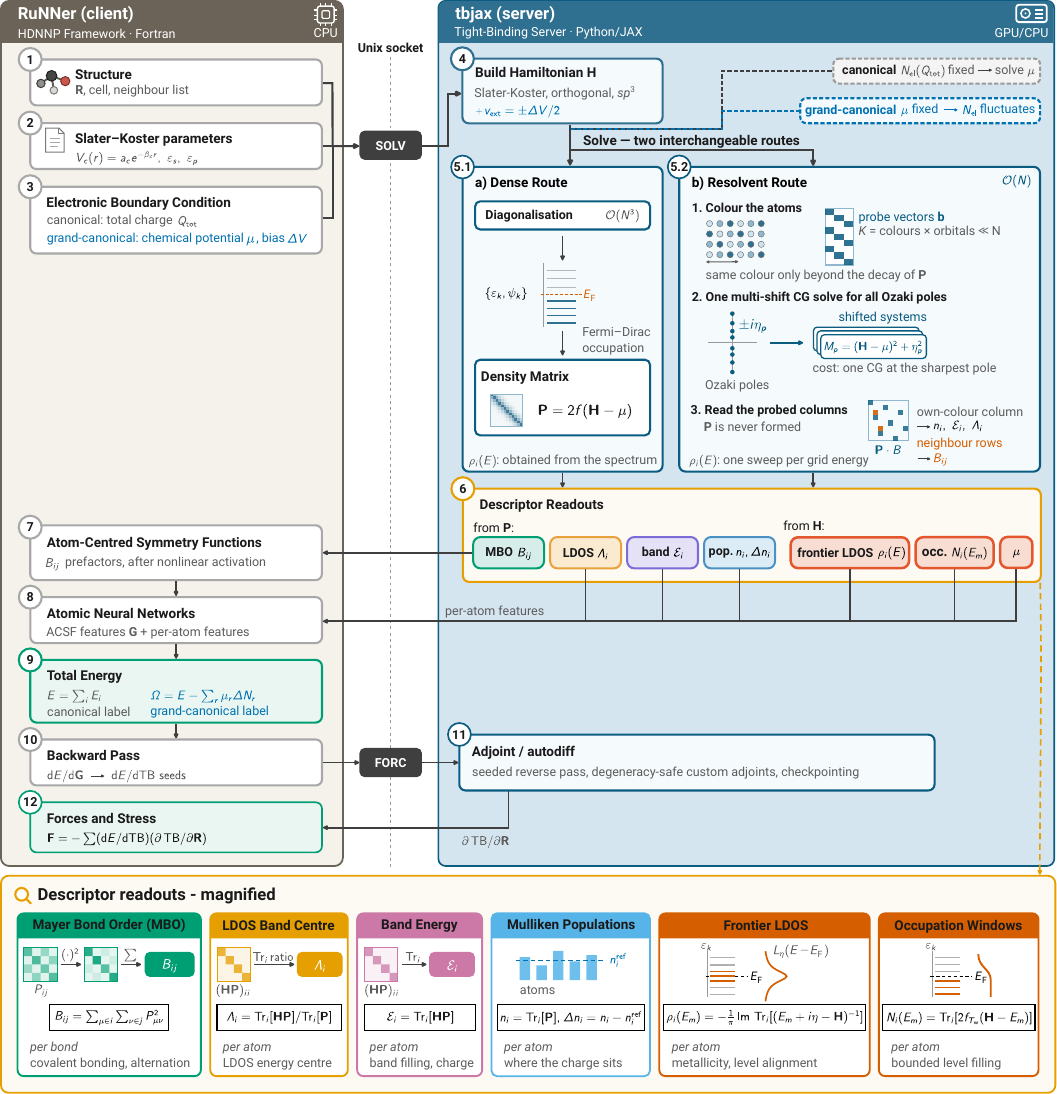}
    \caption{\textbf{Implementation of the 5G-HDNNP Architecture.} \textbf{a)} The client parses the structure, lattice, and neighbor list (\textbf{1}), the Slater-Koster parameters $a_c,\beta_c,\varepsilon_s,\varepsilon_p$ (\textbf{2}), and the ensemble boundary condition (\textbf{3}): total charge $Q$ (canonical), or chemical potential $\mu$ and bias $\Delta V$ (grand-canonical, blue throughout).
    \textbf{SOLV} transfers these to the server through a Unix socket (gray dotted line), which builds the Hamiltonian $\mathbf H$ (\textbf{4}) and solves for the density matrix $\mathbf P$ by one of two interchangeable routes.
    The dense route (\textbf{5.1}) diagonalises $\mathbf H$ and occupies its eigenpairs ${\varepsilon_k,\psi_k}$ by Fermi–Dirac statistics. It is exact and yields the full spectrum, but its cubic cost restricts it to small systems and to training. The linear-scaling resolvent route (\textbf{5.2}) colors the atoms so that same-color atoms lie beyond the decay of $\mathbf P$, giving one probe vector per (color, orbital) pair ($K \ll N$). Expanding the Fermi function in Ozaki poles writes $\mathbf P$ as a sum of diagonally shifted resolvents, so one multi-shift conjugate-gradient (CG) recursion per probe resolves every pole at the cost of the sharpest (see Sec.~\ref{sec:methods:solvers}). The probed columns are read out without $\mathbf P$ ever being formed.
    Descriptors (\textbf{6}) enter the client as activated prefactors on the atom-centered symmetry functions (MBO) or appended to the per-atom feature vector (\textbf{7}). The atomic neural networks (\textbf{8}) give the total energy (\textbf{9}). The subsequent backward pass (\textbf{10}) seeds a single reverse pass through the server's adjoint machinery (\textbf{11}) through the \textbf{FORC} request, returning force and stress contributions (\textbf{12}).
    \textbf{b)} magnified depictions with equations of the seven readouts: the Mayer bond order $B_{ij}$, the LDOS band center $\Lambda_i$, band energy $\mathcal{E}_i$, Mulliken populations $n_i$ and their deviation from neutrality $\Delta n_i$, the frontier LDOS $\rho_i(E)$, sampled on a grid around the Fermi level from one further Lorentzian-broadened resolvent solve per grid point, and the occupation window $N_i(E)$.
    }
    \label{fig:design}
\end{figure*}

5G-HDNNP splits into a \textsc{RuNNer} client on the CPU and a \textsc{tbjax} server on GPU or CPU, coupled through a Unix socket (\textbf{Fig.~\ref{fig:design}}). After the TB features have been constructed on the server side as described in Sec.~\ref{sec:methods:featurization} they enter \textsc{RuNNer} through two possible routes.

\emph{Prefactor route.} The per-bond quantity $B_{ij}$ enters the individual terms of the atom-centered symmetry functions (ACSFs)~\cite{behler_atom-centered_2011} as a prefactor. For radial ACSFs, here shown for the example of type 2 following the index notation in~\citep{behler_atom-centered_2011},
\begin{equation}
  \tilde{G}_i^{(2)} = \sum_{j\neq i} \Phi_{ij}\,
     e^{-\eta (r_{ij}-r_\mathrm{shift})^2} f_\mathrm{c}(r_{ij})\,,
  \label{eq:acsf2b}
\end{equation}
where $\Phi_{ij}=\sigma(B_{ij})$ denotes the activated bond order after passing it through a non-linear activation function. This activation function is needed because weighting the radial terms by the raw bond order value is ambiguous: $B_{ij}=1$,
$B_{ik}=3$ would contribute the same descriptor sum as $B_{ij}=B_{ik}=2$,
although a single--triple pair and two double bonds must be distinguishable. A nonlinear, asymmetric activation removes this degeneracy, the implemented forms of $\sigma$ are given in the SI\;Sec.\;\ref{sec:activations}.

Angular ACSFs like type 3 express the per-triplet bond order as the product of the activated pairwise values $\Phi_{ijk}=\sigma(B_{ij})\,\sigma(B_{ik})$, such that
\begin{align}
  \tilde{G}_i^\mathrm{(3)} = 2^{1-\zeta} &\sum_{j,k\neq i} \Phi_{ijk}\,
     (1+\lambda\cos\theta_{ijk})^{\zeta}\label{eq:acsf3}\\
    &e^{-\eta (r_{ij}^2+r_{ik}^2+r_{jk}^2)} f_\mathrm{c}(r_{ij}) f_\mathrm{c}(r_{ik}) f_\mathrm{c}(r_{jk}).\notag
\end{align}
By incorporating these prefactors, the local environment-dependence of the ACSFs is augmented by non-local information.

\emph{Direct-feature route.} All other extracted quantities are centered on their mean and scaled by their range per element over the training set, and as atomic quantities can be directly appended to the descriptor vector of the respective atom $i$.

\subsubsection{Derivatives}
\label{sec:methods:featurization:derivatives}

The MLP client backpropagates its output to the received features and
sends the resulting seeds $\partial E_\mathrm{ML}/\partial q$ for every descriptor $q$ to the TB server. As long as these seeds are constants with respect to the nuclear positions, the TB force contribution is the gradient of a scalar,
\begin{align}
  F_{k\alpha} = -\frac{\partial}{\partial R_{k\alpha}}
  \Bigl[&\sum_i\sum_{j>i} \frac{\partial E_\mathrm{ML}}{\partial B_{ij}} B_{ij}\\\notag
      &+ \sum_i \bigl(\frac{\partial E_\mathrm{ML}}{\partial \Lambda_{i}}  \Lambda_i
      +\frac{\partial E_\mathrm{ML}}{\partial \mathcal{E}_{i}}  \mathcal{E}_i
      + \frac{\partial E_\mathrm{ML}}{\partial n_i}  n_i\bigr)\\\notag
      &+ \sum_{i, m} \frac{\partial E_\mathrm{ML}}{\partial {\rho}_{im}} \,\rho_i(E_m)\Bigr]\;,
\end{align}
where contributions from multiple descriptor routes sum into one seed which allows it to be evaluated in a single reverse pass. Analogous terms arise for $\Delta n_i$, the occupation windows $N_i(E_m)$, and $\mu$. In the Fermi-referenced mode, the position dependence of the reference level $\varepsilon_\mathrm{ref}$ contributes an additional, exactly evaluated chain term in the same reverse pass. The stress follows analogously.

\subsection{Linear-Scaling without Loss of Globality}
\label{sec:methods:solvers}

\begin{figure*}[!htb]
    \centering
    \includegraphics[width=\textwidth]{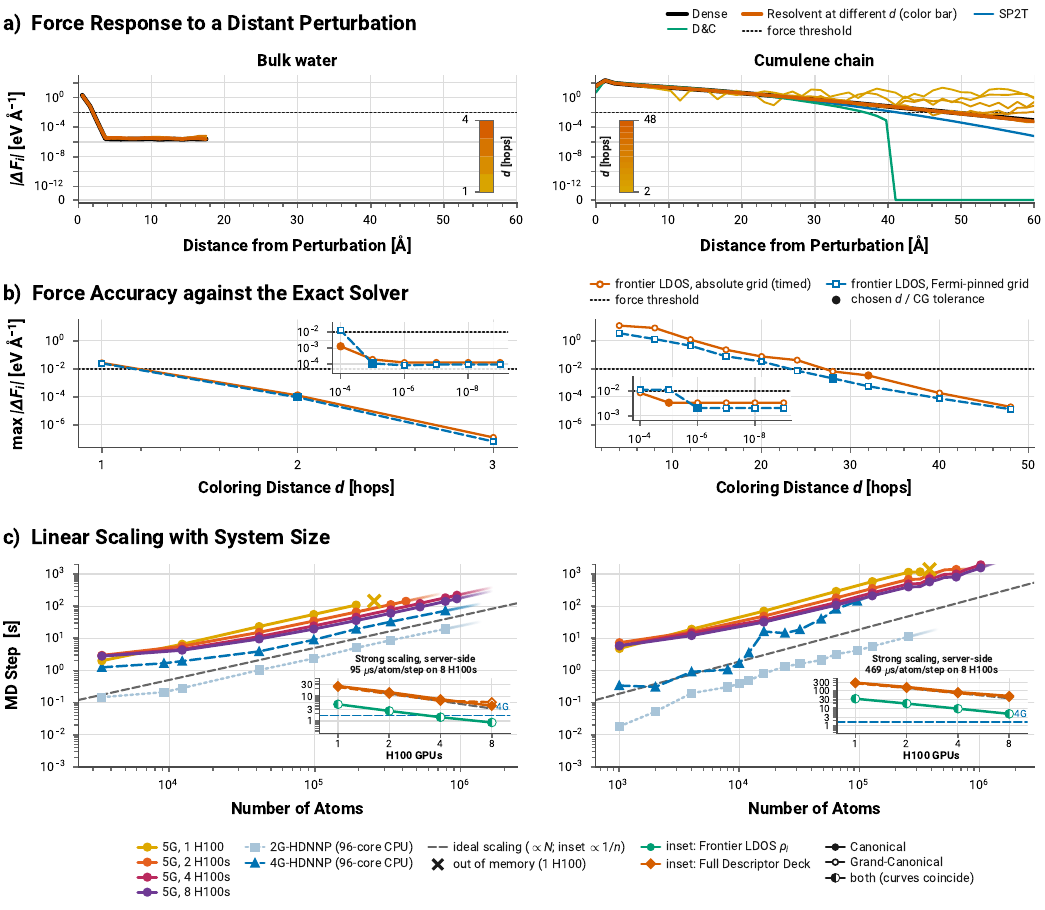}
    \caption{\textbf{Globality, accuracy, and cost of the resolvent solver} for periodic bulk water (left) and cumulene molecules (right).
    \textbf{a)} Change $|\Delta F_i|$ of the tight-binding force on atom $i$ against its distance from a local perturbation. One oxygen atom displaced by 0.02~$a_0$ in water (768 atoms), or one CH$_2$ end group replaced by CH in cumulene (254 atoms). The exact response from dense diagonalization (black) is compared with Divide and Conquer (D\&C, green) and SP2T purification (blue) on 8-hop supports, and with the resolvent at rising coloring distance $d$ (color bar), the minimum separation of atoms sharing a probe vector. The largest $d$ is drawn in bold orange. The response drops below the force threshold of 10~meV/\AA{} (dotted) within 3~\AA{} in water, but only at 50~\AA{} in cumulene. D\&C does not feel the perturbation beyond the cluster edge and SP2T decays too fast, whereas the resolvent always matches the exact response up to the resolution dictated by $d$.
    \textbf{b)} Maximum force error of the frontier-LDOS deck versus $d$ to test convergence for production simulations. The frontier LDOS is shown because it exhibits the slowest convergence with $d$, further plots are shown in Supplementary \textbf{Figs.~\ref{fig:benchmark_accuracy_water}} and \textbf{\ref{fig:benchmark_accuracy_chain}}. The error is compared for the absolute (orange) and Fermi-pinned (blue) energy grids, on one rattled structure per system (768 atoms for water, 520 atoms for cumulene). Filled markers denote the chosen settings for the benchmark simulations.  \textbf{Insets:} error versus conjugate-gradient tolerance at the chosen $d$.
    \textbf{c)} Median cost of one $NVT$ molecular dynamics step of the frontier-LDOS deck on 1, 2, 4, and 8 H100 GPUs, compared to 2G- and 4G-HDNNP on a 96-core CPU node and ideal $\propto N$ scaling (dashed). The cumulene 4G-HDNNP (PPPM solver) rises fivefold between 12\,000 and 16\,000 atoms and as $N^{1.4}$ beyond, because its charge equilibration needs increasingly more iterations, and fails to converge at 128\,000 atoms. Crosses mark the memory limit of one GPU; the other curves fade out because no limit was reached at the tested system sizes. \textbf{Insets:} strong scaling of the tight-binding evaluation at 9\,216 water and 10\,004 cumulene atoms, with the probe columns distributed over the GPUs, for the frontier-LDOS (green) and the full descriptor deck (orange) in both ensembles. The 4G-HDNNP rule is a whole step, whereas the curves exclude the \textsc{RuNNer} client's CPU share (0.27~s for water, 0.21~s for cumulene). Details are given in Supplementary Sec.~\ref{sec:methods:comp:performance} and Fig.~\ref{fig:benchmark_strong}.}
    \label{fig:performance}
\end{figure*}

For small systems (number of atoms $N\lesssim 1000$) and during training, the full $N\times N$ density matrix is built through dense diagonalization. While this is the exact solution with fully global resolution, it scales $\mathcal{O}(N^3)$ with system size. In tight-binding, we may exploit the near-sightedness~\cite{kohn_density_1996, prodan_nearsightedness_2005} of the Slater-Koster Hamiltonian: the density matrix decays exponentially with distance, making it possible to achieve linear scaling~\cite{goedecker_linear_1999}. Different methods have been proposed, differing in their truncation method. Divide-and-Conquer (D\&C) is conceptually the simplest approach: the system is divided into smaller clusters and each is evaluated independently, at the cost of interactions beyond the cluster edge becoming zero by construction~\cite{yang_direct_1991}. Fermi Operator Expansion (FOE) expresses the Fermi function in terms of polynomials (typically Chebyshev polynomials)~\cite{goedecker_efficient_1994}. The cost and resolution are controlled by the polynomial degree, but typically a large number of sparse multiplications is needed to resolve the full spectral width. Purification-based approaches~\cite{mcweeny_recent_1960, palser_canonical_1998} like zero-temperature second-order spectral projection~\cite{niklasson_expansion_2002} (SP2) and its finite-temperature analogue~\cite{niklasson_implicit_2003} (SP2T) exhibit a logarithmically scaling iteration count by pushing the density matrix to idempotency through repeated multiplication with itself and truncation of residual matrix elements. 

It is also possible to expand the Fermi function into a small collection of poles~\cite{ozaki_continued_2007}, turning $\DM$ into a sum of resolvents $(\Ham - z_p\mathbf{1})^{-1}$. These never need to be inverted, instead they are applied to a series of $K\ll N$ probe vectors, which are constructed by coloring the interaction graph such that atoms with a shared color are further apart than the coloring distance $d$, chosen larger than the decay length~\cite{coleman_estimation_1983}. This disentangles their contributions, and the required elements of the density matrix are read out column by column. Since the number of colors saturates once the coloring distance exceeds the decay of $\DM$, the cost is linear in system size while every matrix element retains its coupling to the entire system without truncation. The same resolvents evaluated on a real-energy grid with a Lorentzian broadening give the frontier LDOS $\rho_i(E)$. 

\texttt{tbjax} implements a resolvent-based linear-scaling algorithm (benchmark settings in Supplementary Sec.~\ref{sec:methods:comp:performance}). This choice is explained by a comparison of how the available algorithms capture the change in forces upon a distant perturbation in different systems (\textbf{Fig.~\ref{fig:performance}a}). In a strongly localized system like bulk liquid water (large gap), all methods capture the signal well at short range, beyond which it loses significance. However, in the cumulene model system with essentially no band gap only the resolvent with a high number of probe vectors captures the extremely long-ranged decay of the density matrix, while purification-type algorithms underestimate it and D\&C yields no signal beyond the cluster edge. Consequently, the coloring distance required for a converged force differs strongly between the two systems: $d=2$ in water against $d=32$ in the chain (\textbf{Fig.~\ref{fig:performance}b}).

The resolvent-based implementation scales linearly with system size for both systems from small to large simulation cells (\textbf{Fig.~\ref{fig:performance}c}) (see Supplementary Sec.~\ref{sec:methods:comp:performance} for the measurement protocol). On a single H100 GPU (fp64 accuracy), the largest completed bulk-water cell contains 192\,000 atoms and the largest cumulene chain 320\,004 atoms. For 9\,216 water atoms, one canonical step with the frontier LDOS descriptor costs 4.9~s on one GPU, three times a full 4G-HDNNP prediction step on a 96-core CPU node (1.7~s). The probe vectors can additionally be distributed across multiple GPUs: eight H100 GPUs on a single node (\textbf{Fig.~\ref{fig:performance}c, insets}) accelerate the server-side TB evaluation by a factor of 5.4 (95~$\mu$s/atom/step), which brings the full step down to 1.1~s, about two thirds of the 4G-HDNNP step. The remainder is the share of the \textsc{RuNNer} client, 0.27~s at this system size, which runs on the CPU and does not shrink with the number of GPUs.

Distributing the atoms instead of the probe vectors across eight H100 GPUs, the largest system evaluated to date contains 314\,432 water molecules (943\,296 atoms) at a canonical cost of 179~$\mu$s/atom/step. It is noted that atom sharding deteriorates the parallel efficiency. Adding more descriptors does not decrease the accessible reach of the method or its linear scaling, since they all reuse the same resolvent solve. For the density-matrix based descriptor families, which require determination of the Fermi level, the grand-canonical simulations have a modest performance advantage over the canonical ones. This difference is most pronounced for descriptors that are pinned relative to the determined Fermi level because the additional required root find dominates the canonical timings.

\subsection{Relation to Message Passing}

We note that our approach is related to message-passing architectures since each iteration propagates information one hop further from atom to atom along the graph. The difference lies in what a hop does and how many are taken. In a message-passing architecture the number of layers, i.e., passing steps, is a hyperparameter, and each step compresses the aggregated neighborhood into a fixed-width learned vector. In the resolvent path the number of hops follows from the convergence of the conjugate-gradient solve, set by the relation of spectral width and electronic temperature. It becomes independent of system size as the system becomes larger, dictated by the physics, and is exact for the full graph once converged. The coloring distance of the probe vectors introduces nearsightedness which can be removed at the cost of higher computational effort. Global resolution thereby becomes controllable based on the physical response of the system.

\subsection{Grand-Canonical Mode and Grand-Potential Labels}
\label{sec:methods:gc}

At fixed chemical potential $\mu$ the density matrix is
\begin{equation}
    \DM = 2f(\Ham + \mathbf{V}_\mathrm{ext} - \mu)
\end{equation}
with varying electron number. Here, $\mathbf{V}_\mathrm{ext}$ is a per-atom external on-site potential (uniform over the four orbitals of an atom) through which the applied bias enters, e.g.\ $\pm\Delta V_{\mathrm{ext}}/2$ on the two electrodes of a symmetric cell.
Since  $f\bigl((\Ham+c\mathbf{1})-(\mu+c)\bigr)=f(\Ham-\mu)$, we note that a region-wise uniform shift $v_R$ is equivalent to a local
chemical potential $\mu_R=\mu-v_R$. There
is deliberately no self-consistency and no charge equilibration inside the
TB layer: the descriptors encode the response of the fixed electronic
model to the bias and the neural network maps this response onto the
numerical values of the training data.

The physically matching label is the grand potential. For the
cDFT reference (Supplementary Sec.~\ref{sec:cdft}, validated in Supplementary Figs.~\ref{fig:cdft_periodic}--\ref{fig:cdft_perf}) with constrained electron excesses $\Delta N_R$,
\begin{equation}
  \Omega = E - \sum_R \mu_R\,\Delta N_R.
\end{equation}
Grand-canonical models are therefore trained on $\Omega$ in place of the total energy. The atomic forces are unaffected by this shift of the label: at self-consistent constrained populations the reference forces are the gradients of $\Omega$ at fixed $\{\mu_R\}$, which coincide with the constrained DFT forces (Supplementary Sec.~\ref{sec:cdft}), so force training proceeds exactly as in the canonical case.

\subsection{Data availability}
All reference datasets, trained potentials, extracted result tables, and
scripts reproducing every figure will be made available at \url{https://doi.org/10.17877/RESOLV-2026-MUAX8EGZ}.

\subsection{Code availability}
The tight-binding descriptor library (\textsc{tbjax}) will be made available as a standalone Python/JAX package under the open-source GPL-v3 license at \url{https://gitlab.com/runner-suite/tbjax}. \texttt{RuNNer}, including the coupling code to \textsc{tbjax}, is available at \url{https://gitlab.com/runner-suite/runner-2.0} under the same license.

\subsection{AI Usage Disclosure Statement}
The agentic AI models Opus 5 and Fable 5 by Anthropic, accessed via Claude, were prompted for source code generation of tbjax and the generation of scripts for data analysis and visualization.~\cite{anthropic_claude_2024}

\section*{Acknowledgements}
The authors thank Gunnar Schmitz, Michelle Rajkovic, Axel Groß, Holger Euchner and Jafar Azizi Shoushbolaghi for comments and discussion. GPU benchmarks were performed on the HPC cluster Elysium of Ruhr University Bochum, subsidized by the DFG (INST 213/1055-1). A. L. M. K. gratefully acknowledges funding by the Studienstiftung des deutschen Volkes. This project has been funded by the Deutsche Forschungsgemeinschaft (DFG, German Research Foundation) under Germany's Excellence Strategy EXC 2033 RESOLV (project-ID 390677874).

\section*{Author contributions}

\textbf{Alexander Louis Martin Knoll}: Conceptualization (equal), Methodology (lead), Software (lead), Validation (lead), Formal analysis (lead), Investigation, Writing — original draft (lead), Writing — review \& editing (equal), Visualization (lead).
\textbf{Maite Böhm}: Conceptualization (equal), Methodology (supporting), Software (supporting), Validation (supporting), Writing — review \& editing (supporting). 
\textbf{Jörg Behler}: Conceptualization (equal), Validation (supporting), Investigation, Writing — original draft (supporting), Resources (lead), Writing — review \& editing (equal), Supervision (lead), Project administration (lead), Funding acquisition (lead).

\section*{Competing interests}
The authors declare no competing interests.


\onecolumngrid 
\clearpage

\setcounter{equation}{0}
\setcounter{figure}{0}
\setcounter{table}{0}
\setcounter{page}{1}
\setcounter{section}{0}

\renewcommand{\theequation}{\arabic{equation}}
\renewcommand{\thefigure}{\arabic{figure}}
\renewcommand{\thetable}{\arabic{table}}
\renewcommand{\thesection}{\arabic{section}}

\begin{center}
    {\large \bfseries Supplementary Information: Quantum-Aware Fifth-Generation High-Dimensional Neural Network Potentials} \\[2.5ex]
    
    \begin{minipage}{0.75\textwidth}
    \begin{center}
    {Alexander L. M. Knoll,$^{1,2}$ Maite B\"ohm,$^{1,2}$ and J\"{o}rg Behler$^{1,2,*}$}\\[2ex]

    \small
    $^{1}$\textit{Lehrstuhl f\"ur Theoretische Chemie II, Ruhr-Universit\"at Bochum, 44780 Bochum, Germany} \\
    $^{2}$\textit{Research Center Chemical Sciences and Sustainability, Research Alliance Ruhr, 44780 Bochum, Germany} \\[1ex]
    \end{center}
    \end{minipage}
    
    \vspace{1.5cm} 
\end{center}

\section{Mathematical Details of the Tight-Binding Method}

\subsection{Prefactor Activation Functions}
\label{sec:activations}

We implement four types of non-linear activation functions $\sigma$ for any descriptor that is included as a prefactor in the atom-centered symmetry functions (ACSFs), namely
\begin{align}
    \text{shifted logistic:}\quad\sigma^{\lg}(x) 
        &= 1 + \frac{h}{1+e^{-kx}}\;,\\
    \text{tilted sigmoid (increasing):}\quad\sigma^{\uparrow}(x)
        &= 1 + h\,\frac{(x/R)^p}{(x/R)^p + a\,(1-x/R)^p}\;,\\
    \text{decaying sigmoid (decreasing):}\quad\sigma^{\downarrow}(x)
        &= 1 + h\,\frac{a\,(R-x)^p}{x^p + a\,(R-x)^p}\;,\\
    \text{shifted logarithm:}\quad\sigma^{\ln}(x) 
        &= s\ln\bigl(\max(x,0)+\epsilon+1\bigr)+1\;,
\end{align}
with the hyperparameters height $h$, range $R$, scaling factors $a$ and $s$, degree $p$, and a small epsilon for numerical stability $\epsilon$.

\subsection{Safe Determination of the Fermi Level in Systems with Band Gaps}

In systems with a band gap, the position of the Fermi level $\varepsilon_{\mathrm{F}}$ is not straightforward to determine by simple bisection because the electron count is the same for every energy in the gap and different solvers will therefore stop at different points. For descriptors that use the Fermi level as their reference level this would cause inconsistencies in the forces.
We therefore adopt the convention to pin the reference Fermi level exactly to the center of the gap,
\begin{equation}
    \varepsilon_\mathrm{F, ref}=\tfrac12(\mu_++\mu_-)\;,
\end{equation}
where $\mu_\pm$ are the Fermi levels obtained for a slightly reduced and a slightly increased electron count, $N(\mu_\pm)=N_\mathrm{el}\pm\Delta$. At the band edges, the electron count rises steeply, so these two values lie just below the valence band and above the conduction band, respectively, and their mean is the gap center. In a metal, this reduces to the exact Fermi level.

\subsection{Degeneracy-Safe Differentiation of the Fermi Matrix Function}
\label{sec:degeneracies}

The derivative of the density matrix $\DM = 2 f(\Ham-\mu)$ with respect to the Hamiltonian $\Ham$ is required for forces and training gradients. Default automatic differentiation would run through the eigenvalue problem
$\Ham\psi_k=\varepsilon_k\psi_k$ and meet the factor $1/(E_l-E_k)$, which diverges at degeneracies where $E_l = E_k$. The density matrix itself, however, is a smooth function of $\Ham$, because a shift among degenerate eigenstates leaves the density matrix unchanged.

We can express a small change in the Hamiltonian $\delta\Ham$ in the eigenbasis as
\begin{equation}
    A_{km}=\psi_k^\top\delta\Ham\,\psi_m\;.
\end{equation}
Propagating the perturbation to the density matrix, which is diagonal in this basis, we find
\begin{equation}
    \delta P_{km}=2M_{km}A_{km}\,,\quad M_{km} = \frac{f_k-f_m}{\varepsilon_k-\varepsilon_m}\,,
\end{equation}
which is the average slope of the Fermi function between the two
energies. As the two eigenvalues approach each other, by l'H\^opital's rule it tends to the local slope
$f'(\varepsilon_k)$. We can therefore write
\begin{equation}
  M_{km} =
  \begin{cases}
    \dfrac{f_k - f_m}{\varepsilon_k - \varepsilon_m} & |\varepsilon_k-\varepsilon_m| \ge \tau, \\[8pt]
    \tfrac12\bigl(f'_k + f'_m\bigr) & \text{otherwise},
  \end{cases}
  \label{eq:daleckii}
\end{equation}
with $\tau=10^{-8}$~Ha here. Similar terms arise for all descriptors, which are a sum over eigenstates weighted by a function.

\subsection{Implicit Adjoints and Checkpointing}
\label{sec:adjoints}
Iterative components in \textsc{tbjax} are differentiated implicitly rather than through their iterations. This limits the memory and cost requirements of the autodifferentiation graph. Furthermore, we enable checkpointing for all production calculations. The typical overhead lies between 10 and 19\%, but greatly increases the accessible system sizes.

\newpage

\section{Periodic constrained DFT with analytic forces in FHI-aims}
\label{sec:cdft}

\subsection{Theory}

Following the notation of Behler \textit{et al.}~\cite{behler_nonadiabatic_2007} for a non-periodic system the Kohn-Sham orbitals are expanded in localized, atom-centered basis functions $\chi_a$,
\begin{equation}
    \phi_i^\sigma = \sum_{a=1}^nc_{ia}^\sigma\chi_a\,,
\end{equation}
with expansion coefficients $c_{ia}^\sigma$ and spin states $\sigma$. Each basis function $a$ is then uniquely assigned to the region $R(a)$ to which the atom it is centered on belongs. This allows us to define a projection operation for the single-particle wave function $\phi_i^\sigma$ onto the Hilbert subspace of region $R$,
\begin{equation}
    p_{R, i}^{\sigma} = \braket{\phi_i^\sigma|\phi_{i, R}^\sigma} = \sum_{a=1}^n\sum_{b\in R} c_{ia}^\sigma S_{ab} c_{ib}^\sigma\,,
\end{equation}
where we have taken the overlap $S_{ab}=\braket{\chi_a|\chi_b}$ of the basis functions inside $R$ with all basis functions into account.

Summing over the occupied states with occupation numbers $f_i^\sigma$ gives the number of electrons in the region,
\begin{equation}
    N_R^\sigma = \sum_i f_i^\sigma p_{R, i}^\sigma\,.
\end{equation}
We can now constrain the number of electrons in the region to a target value $N_R^{\sigma,\mathrm{target}}$ by minimizing the Kohn-Sham energy subject to a Lagrange multiplier $\Gamma_R^{\sigma}$, i.e.\,
\begin{equation}
    W\left[\upphi, \Upgamma\right] = E_{\mathrm{KS}}\left[\upphi\right] + \sum_{R, \sigma}\Gamma_R^\sigma\left(N_R^{\sigma}\left[\upphi\right] - N_R^{\sigma,\mathrm{target}}\right)\,.
\end{equation}

This is achieved by adding auxiliary potentials of the form $\Gamma_R^\sigma\hat{\mathcal{P}}_R$ to the Kohn-Sham Hamiltonian, where the projector $\hat{\mathcal{P}}_R$ has the matrix elements
\begin{equation}
    \left(\mathcal{P}_R\right)_{ab} = \frac{1}{2}\left(\delta_{R(a), R}+\delta_{R(b), R}\right)S_{ab}\,,
    \label{eq:auxiliary_projector}
\end{equation}
i.e., $S_{ab}$ if both basis functions belong to region $R$, $\tfrac12S_{ab}$ if only one of them does, and zero otherwise, such that $p_{R,i}^\sigma = \braket{\phi_i^\sigma|\hat{\mathcal{P}}_R|\phi_i^\sigma}$.
Because the resulting auxiliary potentials modify the Hamiltonian, the initial single-particle states are no longer solutions of the eigenproblem, and the multipliers must be determined in an additional self-consistency loop, nested inside the regular self-consistency cycle.

\emph{Periodicity.} In a periodic cell the basis functions are replaced by Bloch sums,
\begin{equation}
    \chi_a^\mathbf{k} = \sum_\mathbf{L}e^{i\mathbf{k}\cdot\mathbf{L}}\chi_a(\mathbf{r} - \mathbf{L})\;,\quad\phi_i^{\mathbf{k}\sigma} = \sum_a c_{ia}^{\mathbf{k}\sigma}\chi_a^\mathbf{k}\,,
\end{equation}
with the lattice vectors $\mathbf{L}$ and, equally, the populations acquire a sum over $k$-points with weights $w_\mathbf{k}$ and complex coefficients,
\begin{equation}
  N_R^\sigma = \sum_{\mathbf{k}} w_{\mathbf{k}} \sum_i f_i^{\mathbf{k}\sigma}
  \sum_{a\in R}\sum_b \mathrm{Re}\!\left[
    c_{ia}^{\mathbf{k}\sigma *} S_{ab}(\mathbf{k})\,
    c_{ib}^{\mathbf{k}\sigma}\right].
\end{equation}
Since the prefactor in Eq.~\ref{eq:auxiliary_projector} does not depend on the cell $\mathbf{L}$, adding the constraint to the real-space Hamiltonian before the Bloch transforms yields the correct auxiliary potentials without further modifications.

\emph{Analytic forces.} At self-consistency $W=E$ and the force contributions of the constraint $\mathbf{F}^\mathrm{c}$ only arise through the position dependence of the projector,
\begin{equation}
  \mathbf{F}^\mathrm{c}
  = -\sum_\sigma\sum_{ab} P^{\prime\sigma}_{ab}\,\frac{\partial S_{ab}}{\partial\R},
  \qquad
  P^{\prime\sigma}_{ab} = \tfrac12\bigl(\Gamma_{R(a)}^\sigma+\Gamma_{R(b)}^\sigma\bigr) P^\sigma_{ab},
  \label{eq:cdft_force}
\end{equation}
where $P^{\prime}$ is the constraint-weighted density matrix $P^\sigma_{ab} = \sum_i f_i^\sigma c_{ia}^\sigma c_{ib}^\sigma$, contracted with the existing overlap-derivative machinery. This is consistent with the force expression of constrained DFT in the formulation of Wu and Van Voorhis~\cite{wu_direct_2005}. Because $P^{\prime}$ is built in real space, the same expression serves molecular and periodic cases.

\subsection{Validation}
\begin{figure}[!tb]
  \centering
  \includegraphics{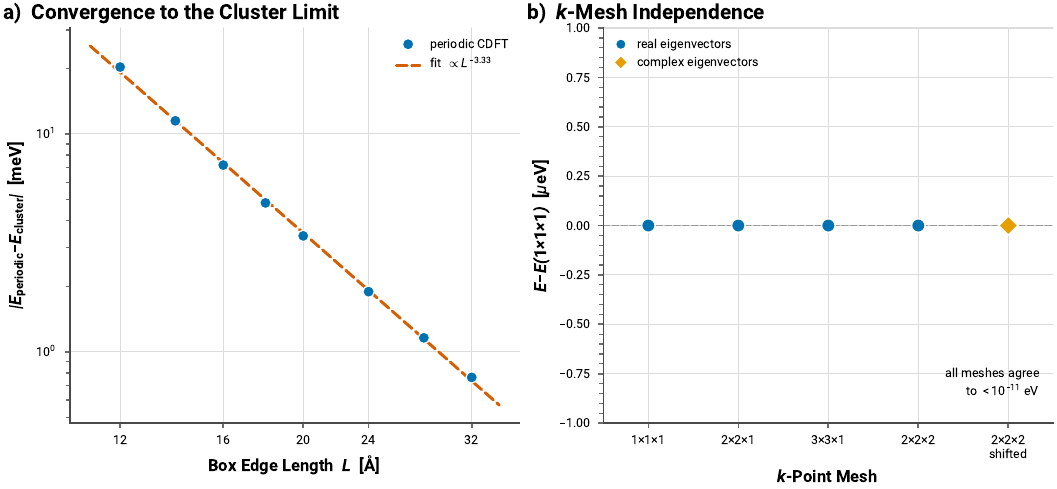}
  \caption{\textbf{Periodic validation of the cDFT implementation.}
  \textbf{a)}~Absolute difference between the periodic constrained energy of the Al--Li charge-transfer system in a cubic box and the cluster limit as a function of the box edge length $L$ (blue circles) with a power-law fit (orange, dashed).
  \textbf{b)}~Total energy of the isolated fragment relative to the $1\times1\times1$ result for $k$-meshes with real eigenvectors (blue circles) and a shifted $2\times2\times2$ mesh with complex eigenvectors (yellow diamond).}
  \label{fig:cdft_periodic}
\end{figure}

\begin{figure}[!tb]
  \centering
  \includegraphics{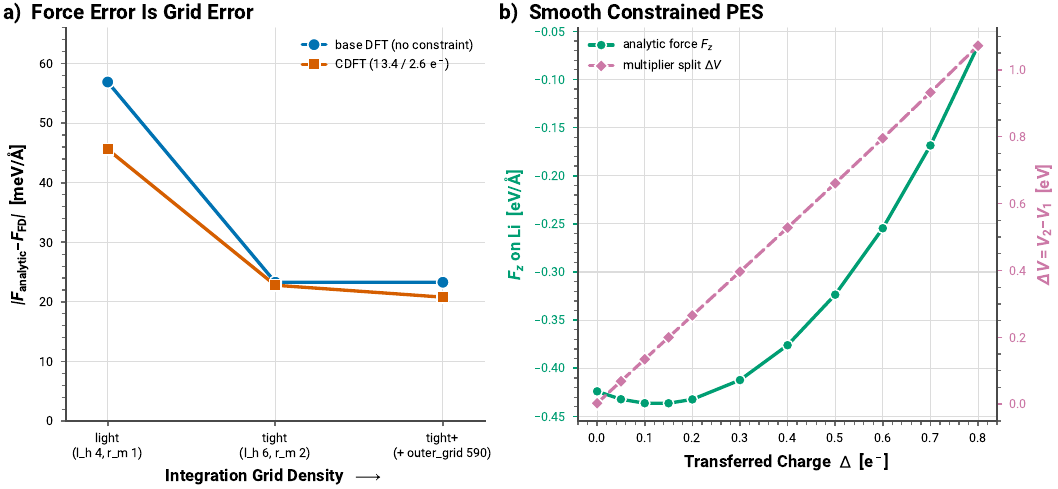}
  \caption{\textbf{Validation of the analytic cDFT forces.} \textbf{a)}~Absolute difference between the analytic force on the Li atom of the Al--Li dimer and a central finite difference of the total energy as a function of the integration-grid density, without (blue circles) and with (orange squares) the electron-number constraint. \textbf{b)}~Analytic force on the Li atom (green circles, left axis) and difference between the two region multipliers (pink diamonds, right axis) along a charge-transfer coordinate moving $\Delta$ electrons from one region to the other.}
  \label{fig:cdft_forces}
\end{figure}

\begin{figure}[!tb]
  \centering
  \includegraphics{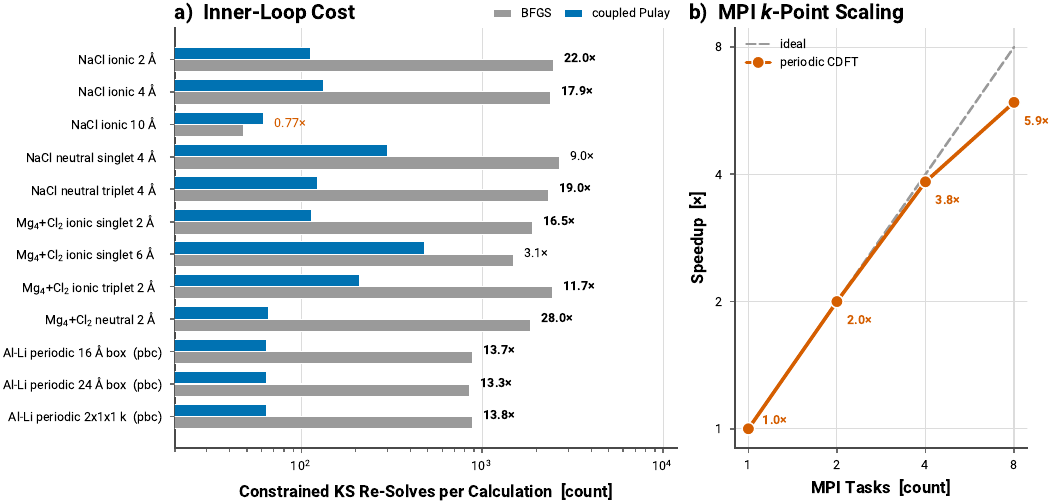}
  \caption{\textbf{Performance of the constrained solver.} \textbf{a)}~Constrained Kohn--Sham re-solves per calculation with the BFGS optimiser (gray) and the coupled Pulay mixer (blue) for twelve test systems; labels give the reduction factor. \textbf{b)}~Speed-up of the periodic cDFT calculation with the number of MPI tasks parallelizing over $k$-points (orange) against ideal scaling (gray, dashed).}
  \label{fig:cdft_perf}
\end{figure}

The implementation is validated in three steps: convergence of the periodic constrained energy to the cluster limit and $k$-mesh independence (\textbf{Fig.~\ref{fig:cdft_periodic}}), analytic forces against finite differences (\textbf{Fig.~\ref{fig:cdft_forces}}), and the efficiency of the coupled Pulay mixer and the distributed linear algebra (\textbf{Fig.~\ref{fig:cdft_perf}}).\\

The periodic energy of the Al--Li charge-transfer system converges to the independently computed cluster limit with growing box size (\textbf{Fig.~\ref{fig:cdft_periodic}a}). The residual decays as $L^{-3.33}$, the dipole-image scaling expected for a charge-transfer state in a periodic array, and amounts to 0.76~meV at $L=32$~\AA. For an isolated fragment, all $k$-meshes up to a shifted $2\times2\times2$ mesh with complex eigenvectors agree to $<10^{-11}$~eV (\textbf{Fig.~\ref{fig:cdft_periodic}b}).\\

The remaining difference between the analytic and finite-difference forces matches the ordinary integration-grid error of the underlying NAO scheme (\textbf{Fig.~\ref{fig:cdft_forces}a}): it persists without the constraint and shrinks identically with grid density (light$\to$tight$^{+}$: 56.9$\to$23.3~meV/\AA{} unconstrained, 45.6$\to$20.8~meV/\AA{} constrained). Along a charge-transfer coordinate the populations are enforced to $10^{-8}~e$, the multiplier difference reaches 1.07~eV, and the analytic force varies smoothly (\textbf{Fig.~\ref{fig:cdft_forces}b}). Forces sum to zero in the periodic 65-atom cell.\\

Across twelve molecular and periodic test systems, the coupled Pulay mixer reduces the number of constrained Kohn--Sham re-solves per calculation by up to a factor of 28 compared to BFGS (\textbf{Fig.~\ref{fig:cdft_perf}a}), the only exception being an almost non-interacting NaCl pair at 10~\AA{} separation. The $k$-point parallelization reaches a speed-up of 5.9 on 8 MPI tasks (74\% efficiency), with energies agreeing to $4\times10^{-11}$~eV across task counts (\textbf{Fig.~\ref{fig:cdft_perf}b}). ScaLAPACK and LAPACK paths agree to $\lesssim10^{-10}$~eV.

\FloatBarrier
\newpage

\section{Computational Details}
\label{sec:methods:comp}

\subsection{Common Settings}
\label{sec:methods:comp:common}

HDNNPs were trained and evaluated with \textsc{RuNNer}~\cite{knoll_runner_2026}, coupled to \textsc{tbjax} via a Unix socket. For ACSF generation, workflow control, data evaluation, and figure generation \textsc{runnerase}~\cite{knoll_runner_2026} was used throughout. The Atomic Simulation Environment (ASE)~\cite{larsen_atomic_2017} was used for driving model evaluations and molecular dynamics simulations through \textsc{runnerase}'s \textsc{\textsc{RuNNer}lib} calculator.

All training runs use the Kalman filter optimizer with hyperparameters $\lambda=0.98$, $\nu=0.9987$, and MAE loss on the energy of structure $s$, $\mathcal{L}_{E^s} = (E^s_{\mathrm{ref}} - E^s_{\mathrm{HDNNP}}) / N_{\mathrm{at}}$, and, if activated, the atomic force component for atom $i$, $\mathcal{L}_{F^i} = (F^i_{\mathrm{ref}} - F^i_{\mathrm{HDNNP}})$ with a batchsize of 1. Committees, if reported, consist of three members, each with a distinct seed. All models trained for a given system always share the same set of ACSFs and the same architecture, which are given in the system-specific sections below. All hidden layers use a hyperbolic tangent activation function while the output layer uses a linear activation function. Model parameters were initialized following the Eckhoff-modified~\cite{eckhoff_closing_2020} Xavier scheme~\cite{glorot_understanding_2010} implemented in \textsc{RuNNer} and preconditioning was applied. All features, including ACSFs and TB features, were centered on their mean and scaled by their range on a per-element basis across the training dataset. We used a fixed and randomly selected 10\% test split shared by all fits. The complete symmetry function and TB parameter sets are part of the shared data repository.

3G, 4G, 5G+q, and 5G+QEq models are trained in a two-step procedure. First, charges are optimized to reproduce the reference values using an MSE loss, then the short-range network is trained to the remaining energy and force contributions not covered by electrostatics.

All DFT calculations were performed using FHI-aims~\cite{blum_ab_2009} (version \textsc{200112}, \textsc{221103} or \textsc{231212}, specified below) with the Perdew-Burke-Ernzerhof functional~\cite{perdew_generalized_1996}. Relativistic effects are treated in the atomic ZORA approximation~\cite{blum_ab_2009}. The self-consistency was accepted as converged once changes in the total energy $E_{\mathrm{tot}}\leq10^{-6}$~eV, the sum of eigenvalues $\leq10^{-3}$~eV, the charge density $\rho\leq10^{-5}~e a_0^{-3}$, and the forces $F\leq 10^{-4}$~eV/\AA.

\subsection{Au Adsorption on the Al-Doped MgO(001) Surface}
\label{sec:methods:comp:aumgo}

\textit{Reference data.} The AuMgO dataset was used as presented in Ref.~\citep{knoll_runner_2026}. We deliberately up-weighted (by repetition) the bare slabs and free Au atoms by a factor of 18 to pin the adsorption-energy references (total of 1\,654 structures).

\textit{Fits.} All four models are committees of three members sharing the same three seeds and the same 143 ACSFs (cutoff 10~$a_0$) with two hidden layers of 15 nodes. Training used the energy loss only. For 4G and 5G+QEq, the preceding charge stage was trained to Hirshfeld reference charges. The 5G models add the MBO modifier $B_{ij}$ with a shifted logistic activation function to all ACSFs and the direct features $\mathcal{E}_i$ ($k_\mathrm{B}T=0.1$~Ha) and $\rho_i$ (21 energy channels spanning $\pm0.3$~Ha around the grid center at $-0.054$~Ha, Lorentzian broadening $\eta=0.04$~Ha) with a TB cutoff of 6~$a_0$. In 5G+QEq the TB features additionally enter the electronegativity networks of the charge stage.

\textit{Production.} The reported adsorption curves were evaluated with the full committees on a 0.02~\AA{} height grid between 2.0 and 3.5~\AA{} above the central O and Mg sites of all six slabs. Each adsorption energy is referenced to the predicted bare slab and free-atom energy before committee averaging.

\subsection{Charged Metal Clusters}
\label{sec:methods:comp:cu4}

\emph{Reference data.} For each total charge state ($Q_{\mathrm{tot}}=-1,0,+1$), a hand-built \ce{Cu4} rhombus was relaxed and propagated for 5~ps of Nos\'e--Hoover $NVT$ dynamics at 300~K with a 1~fs time step (FHI-aims version 200112, PBE, light species defaults, collinear spin, default Gaussian smearing of 0.01~eV). Reference charges were extracted through Hirshfeld partitioning~\cite{hirshfeld_xvii_1977} and renormalized to the exact total charge. The full dataset consists of 15\,040 cluster structures (5\,016/5\,016/5\,008 for $Q_{\mathrm{tot}}=-1/0/+1$). A charge-balanced pool of 1\,500 structures (500 per charge state) was drawn and split into 1\,350 training and 150 test structures; the remaining 13\,540 structures form the held-out validation set. The DFT minimum geometries of the three charge states were obtained with FHI-aims version 231212 (light species defaults, Gaussian smearing 0.01~eV, relaxation to $5\times10^{-3}$~eV/\AA), starting all three relaxations from the same neutral geometry so that any structural difference is purely the result of the change in total charge.

\emph{Fits.} All five models are committees of three with two hidden layers of 15 nodes and share 13 symmetry functions (cutoff 10~$a_0$; TB cutoff 6~$a_0$). Atomic-energy network training used energies and forces (force fraction 0.025). Each committee member is based on an independently trained charge (3G, 5G+q) or electronegativity/hardness (4G, 5G+QEq) stage. The 5G models employ the local band energy $\mathcal{E}_i$ and the LDOS band center $\Lambda_i$ ($k_\mathrm{B}T=0.1$~Ha) as standardized direct per-atom features, entering both the charge-stage and the short-range networks. The descriptors were selected by an analysis of variance (ANOVA) separability study against the total charge states (\textbf{Fig.~\ref{fig:cu4_sep}}).

\emph{Production.} Every validation set structure was relaxed toward each of the three target charge states with all five models (203\,100 optimizations), using the implementation of the Broyden-Fletcher-Goldfarb-Shanno (BFGS) optimizer in ASE on the committee-mean potential energy surface with a force convergence of 0.01~eV/\AA{} and at most 300 steps. The reported RMSD is computed over the six Cu--Cu distances relative to the DFT minimum of the target charge state.

\subsection{Cumulene--Polyyne Carbon Chains}
\label{sec:methods:comp:cumulene}

\emph{Reference data.} Structures were sampled from \textit{ab initio} molecular dynamics for cumulenes C$_n$H$_4$ ($n=4$--$15$) and polyynes C$_n$H$_2$ ($n=4$--$14$, even $n$ only, since odd polyynes are not stable): after a BFGS pre-relaxation, each molecule was propagated for 1~ps of Nos\'e--Hoover $NVT$ dynamics at 300~K with a 1~fs time step (FHI-aims version 221103, PBE, light species defaults, collinear spin). Every 20$^{\mathrm{th}}$ step was kept. Each selected molecule was additionally replicated five times with one terminal CH$_2$ group rotated by a random dihedral angle in $[0^\circ,90^\circ)$ to sample the torsion angle. All retained structures were then recomputed as spin-unpolarized single points with tight species defaults (PBE, scalar atomic ZORA, no dispersion correction), yielding 3\,836 reference structures with Hirshfeld charges, split into 3\,453 training and 383 test structures. A spin-unpolarized description was chosen to be directly comparable with other benchmarks for the cumulene system.\cite{unke_machine_2021, batatia_equivariant_2024, rumiantsev_learning_2026}
The DFT torsion-barrier validation curves were computed separately on rigid ideal-cumulene geometries for $n=4$--$30$ ($0$--$90^\circ$ in $3^\circ$ steps). For $n\geq16$ a Gaussian smearing of 0.1~eV was required as the HOMO--LUMO gap closes near $90^\circ$.

\emph{Fits.} All models are committees of three with three hidden layers of 30, 25, and 20 nodes and share the same 101 ACSFs (cutoff 12~$a_0$). Atomic-energy training used energies and atomic forces (force fraction 0.1). The 4G electronegativity networks have two hidden layers of 20 nodes and were trained to the Hirshfeld charges. 5G models apply the MBO modifier with a shifted logistic activation to all symmetry functions and append as direct features a frontier-LDOS grid (15 energies spanning $\pm2.0$~Ha around a center offset of $-0.12$~Ha, $\eta=0.15$~Ha) and an occupation-window grid (9 energies, half-width 0.8~Ha, $k_\mathrm{B}T=0.1$~Ha), both referenced to the chemical potential of each structure, together with the $\mu$-referenced band energy and LDOS band center and the chemical potential itself.

\emph{Production.} Torsion barriers were evaluated as $E(90^\circ)-E(0^\circ)$ on the same rigid geometries as the DFT scans with committee-mean energies. Interconversion relaxations start from ideal cumulene backbones with the terminal H atoms removed (cumulene~$\rightarrow$~polyyne) or ideal alternating polyyne backbones with CH$_2$ terminations added (polyyne~$\rightarrow$~cumulene), rattled by 0.01~\AA{} with identical noise for DFT and all models. Model relaxations used  ASE's BFGS optimizer on the committee-mean potential (maximum step 0.08~\AA) to a force convergence of 0.002~eV/\AA{} within at most 300 steps. The DFT counterparts used the trust-radius optimizer of FHI-aims converged to 0.01~eV/\AA. The relaxed model structures were re-scored by single-point DFT at the reference level. The descriptor separability in \textbf{Fig.~\ref{fig:chains_1}d} of the main text is the one-way ANOVA effect size $\eta^2$ of each TB descriptor family with respect to differentiating cumulenes and polyynes by the count of hydrogen atoms, evaluated on a random subset of up to 360 training structures per class. For the frontier-LDOS family the best-separating energy channel is reported.

\subsection{Nitrogen on Armchair Graphene Nanoribbons}
\label{sec:methods:comp:nanoribbons}

\emph{Reference data.} H-terminated armchair ribbons of widths $N_\mathrm{a}=6$--$26$ dimer lines were built with five graphene repetitions per cell and 20~\AA{} of vacuum, each in a clean and an N-adsorbed variant with the nitrogen atom placed 1.6~\AA{} above a carbon atom of the central C--C bond. DFT calculations were performed with FHI-aims version 221103 using PBE with Tkatchenko-Scheffler dispersion corrections~\cite{tkatchenko_accurate_2009}, light species defaults, Gaussian smearing of 0.1~eV, and a $1\times1\times4$ $k$-grid (periodic along the ribbon axis). The adsorbed structures and the free N atom were treated with collinear spin, while the semiconducting clean ribbons were computed spin-unpolarized. Adsorption energies are referenced against the clean ribbon and the free spin-$3/2$ nitrogen atom. The $N_\mathrm{a}\rightarrow\infty$ asymptote shown in the adsorption profiles is the same quantity for N on a pristine graphene sheet in an orthorhombic periodic supercell of the ribbon with 21.3~\AA{} between nitrogen images.

The production training set consists of 219 structures, including the 22 base geometries (one clean and one N-adsorbed per width), 88 ideal N-scan single points in which the adatom is displaced along the ribbon axis in steps of $a_z/16$, and 109 near-minimum rattles, in which the clean and the adsorbed base of every width is displaced by Gaussian noise of $\sigma=0.005$, 0.010, 0.015, 0.020 and 0.025~\AA{} on all atoms. Every structure of the two widths $N_\mathrm{a}=14$ and $24$ is held out, giving a fixed split of 179 training and 40 test structures that is identical for all fits based on this set, so that the adsorption energies of these two widths are genuine predictions. The energy-only 5G-HDNNP was fitted to a separate, more strongly rattled set consisting of the same 22 base structures plus ten rattled copies of each at $\sigma=0.05$~\AA{} for a total of 242 structures, all part of the training set.

\emph{Fits.} All models are committees of three with 143 ACSFs across the three elements (cutoff 12~$a_0$) and three hidden layers (30-25-20) per atomic network, trained for 200 epochs. The 2G-, 4G- and the production 5G-HDNNP are trained on total energies and atomic forces (fraction 0.025) whereas the energy-only 5G-HDNNP and the large-cutoff 2G-HDNNP capacity study of \textbf{Fig.~\ref{fig:ribbons_2g_capacity}} are trained on energies alone. 5G-HDNNPs use further 143 ACSF modified with the MBO prefactor using a shifted logistic activation (TB cutoff 6~$a_0$). Additionally, direct TB features on an absolute energy scale were included: the LDOS band center and the band energy ($k_\mathrm{B}T=0.1$~eV), and a frontier-LDOS grid (21 energies, centered at $-0.28$~eV, the median Fermi level of the adsorbed base structures, half-width 0.5~eV, $\eta=0.02$~eV). This choice of grid was guided by the signal-to-noise analysis displayed in \textbf{Fig.~\ref{fig:ribbons_snr}}. The long-cutoff 2G-HDNNP keeps the 12~$a_0$ ACSFs and adds 48 radial symmetry functions on a second cutoff of 36~$a_0$, one set for every element pair, which reaches both ribbon edges from the adatom at every trained width.

\emph{Production.} Adsorption-energy profiles were evaluated with the full committees on ideal ribbons up to $N_\mathrm{a}=32$, i.e., beyond the widest trained ribbon ($N_\mathrm{a}=26$). Because the adsorption energy is a total-energy difference between $\sim$300-atom structures, the committee members were evaluated at the final training epoch rather than the minimum-test-RMSE epoch.

\subsection{Lithium between Biased Bilayer Graphene Electrodes}
\label{sec:methods:comp:gc}

\emph{Reference data.} The simulation cell consists of two AB-stacked $4\times4$ bilayer-graphene electrodes (128 C atoms) facing each other across a 20~\AA{} gap, with a single Li shuttle atom between them (129 atoms in total) and 20~\AA{} of vacuum on either side. Constrained-DFT calculations were performed with FHI-aims version 231212, extended by the periodic cDFT scheme with analytic forces developed for this work (Sec.~\ref{sec:cdft}), using PBE, light species defaults, a $3\times3\times1$ $k$-mesh, collinear spin, and Gaussian smearing of 0.2~eV. Two constrained regions comprise the lower electrode plus the Li atom and the upper electrode, respectively. For each geometry, an unconstrained calculation defines the natural region populations, from which a charge transfer of $\pm0.0125$ to $\pm0.11~e$ between the regions is enforced; the corresponding electrode potential differences are read from the cDFT constraint multipliers at a reference geometry and span a window of $\pm2.9$~V at $\pm0.11~e$. The labels are the grand potential $\Omega$ and its position gradients (main text Sec.~\ref{sec:methods:gc}). Geometries sample the Li transfer axis (ten heights per bias), three lateral adsorption sites at five heights, all-atom Gaussian rattles, a targeted scan through the contact well, and an off-axis enrichment set displacing the Li out of the perpendicular axis of its contact basin. Every structure is augmented by its exact mirror image through the cell midplane (regions and chemical potentials swapped, bias negated). After discarding rattles with forces above 12~eV/\AA{}, the dataset contains 643 structures, of which a random 10\% form the test set.

\emph{Fits.} All models are committees of three with two hidden layers of 30 and 25 nodes, trained on all energies and on forces with a fraction of 0.25 (5G) or 0.5 (2G, 4G) for 30 epochs. The 5G-HDNNP employs the population $n_i$, the excess population $\Delta n_i$, and the band energy $\mathcal{E}_i$, complemented by two $\mu$-referenced frontier-LDOS grids (11 energies, half-width 1.0~Ha, $\eta=0.2$~Ha; 13 energies, half-width 0.3~Ha, $\eta=0.05$~Ha) and nine occupation windows (half-width 0.12~Ha, $k_\mathrm{B}T=0.02$~Ha), selected through an analysis of variance (ANOVA) against the bias labels. The TB layer runs at fixed chemical potential ($k_\mathrm{B}T=0.01$~Ha, cutoff 8~$a_0$), with the recorded per-atom cDFT constraint potentials entering as the external on-site bias $\mathbf{V}_\mathrm{ext}$. The Li on-site energies were first vacuum-aligned and then rigidly shifted such that the unbiased TB Li population matches the DFT Mulliken reference of the mid-gap configuration.

\emph{Production.} Grand-potential profiles were evaluated along the transfer axis (Li heights of 1.5--10~\AA{} in 0.125~\AA{} steps) for both diabatic branches at all 13 biases, with the bias fields interpolated from the training campaign.

\subsection{Performance and Globality Benchmarks}
\label{sec:methods:comp:performance}

\emph{Model potentials.} The timing measurements use model potentials trained on the cumulene dataset (Sec.~\ref{sec:methods:comp:cumulene}) and on a 140-structure subset of the bulk-water reference set of Ref.~\citep{knoll_runner_2026} (64 \ce{H2O} per cell, RPBE-D3). The 5G potentials share the 2G symmetry functions and add different TB feature sets to examine their effect on the performance. They are trained on energies only. Two of the trained 5G potentials were timed in the performance benchmark studies because the represent the cheapest and most expensive limit. The first uses the frontier LDOS on absolute energy grids alone, and the second combines all descriptors (frontier LDOS, bond-order prefactors, LDOS centers, band energies, and a nine-energy occupation window, on grids referenced to the Fermi level), each in the canonical and the grand-canonical ensemble. For both systems, the same electronic temperature $k_\mathrm{B}T=0.1$~Ha and the same frontier-LDOS broadening $\eta=0.12$~Ha was used. 

\emph{Globality.} The force-response study (\textbf{Fig.~\ref{fig:performance}a} of the main text) compares the change in the computed tight-binding force acting on an atom caused by a distant perturbation. In bulk water (768 atoms), the perturbation is a displacement of a single oxygen atom by 0.02~$a_0$. In the carbon chain (250 backbone atoms), it is the exchange of one CH$_2$ end cap by a CH termination on a frozen backbone. All calculations are run at the same settings as the benchmark calculations, including the shared $k_\mathrm{B}T$ and $\eta$ and the verified CG and pole tolerances of the 5G-HDNNP using all descriptors.

\emph{Resolvent convergence studies.} In order to determine the necessary coloring distance and CG tolerance for the benchmark simulations, convergence studies were performed. These compare the maximum deviation of the total energy, atomic force components, and stress components against the dense solver. First, the coloring distance is lowered to the loosest value that stays within the accuracy limits of 0.1~meV/atom, 10~meV/\AA{}, 0.01~GPa, and 10~meV/\AA{}, with all solver tolerances held tight. Second, the conjugate-gradient (CG) tolerance, the tolerance of the pole expansion, and the tolerance of the electron count are loosened. Here, larger boxes than in the globality study were used containing 768 water atoms and a capped chain of 512 carbon atoms. This ensures that the desired accuracy is not only reached because each atom is assigned a separate color and will also be met for larger boxes. For the 5G-HDNNP using only the frontier-LDOS descriptor this procedures results in $d=2$ and a CG tolerance of $10^{-4}$ in water, and $d=32$ and $10^{-5}$ in the chain. The potential with complete descriptor coverage runs at $d=2$ and $10^{-5}$ (water) and $d=24$ and $10^{-6}$ (chain). The pole tolerance is $10^{-4}$ throughout.

\emph{Timings.} All GPU timings are full molecular-dynamics steps at fp64 accuracy, taken through \textsc{RuNNerlib} and ASE in a Langevin $NVT$ window at 300~K with a time step of 0.5~fs, so they include the \textsc{RuNNer} client's own share of the step and not only the TB descriptors. A single committee member is timed. The first two steps are discarded, because they absorb the just-in-time compilation of the GPU kernels, and the median of the following ten steps is reported. The cumulene cells are equilibrated with the 5G-HDNNP using all descriptors prior to the final benchmark, and start from Maxwell--Boltzmann velocities at 300~K. Every GPU job reserves a whole node, so that the \textsc{RuNNer} client runs on the same 96 cores as the 2G- and 4G-HDNNP baselines, which run on the same cells with the same procedure. For the recorded 4G-HDNNP baselines of water, the plane-wave solver was used at a converged precision of $10^{-4}$ and iterative charge equilibration at a tolerance of $10^{-3}$.\cite{knoll_runner_2026} For cumulene the PPPM solver was found to be most efficient in combination with iterative CG charge equilibration. However, the CG iteration count of this system rises with system size, leading to non-linear scaling.
The strong-scaling runs (insets of \textbf{Fig.~\ref{fig:performance}c} and \textbf{Fig.~\ref{fig:benchmark_strong}}) use 9\,216 water and 10\,004 chain atoms and distribute the probe columns over the GPUs. The system-size ladders instead distribute the atoms, which divides the Hamiltonian, the pole state, and every per-atom array over the GPUs.
The 2G- and 4G-HDNNP reference timings were taken on a single CPU node of the elysium cluster in Bochum ($2\times$ AMD EPYC 9454 with 48 cores each), the 5G-HDNNP timings on GPU nodes of the same cluster carrying 8 H100 GPUs connected through NVLink.

\FloatBarrier
\newpage

\section{Extended results}
\label{si:extended}

In the following, we present additional training results, ablation studies, and analysis for the different benchmark systems investigated in this work.

\subsection{Au Adsorption on the Al-Doped MgO(001) Surface}

We studied the adsorption of a gold atom on top of magnesium oxide (001) slabs of three different thicknesses and the effect of aluminum doping in deep layers on the adsorption curves. Computational details for this system are given in Sec.~\ref{sec:methods:comp:aumgo}.\\

\begin{figure}[!tb]
  \centering
  \includegraphics{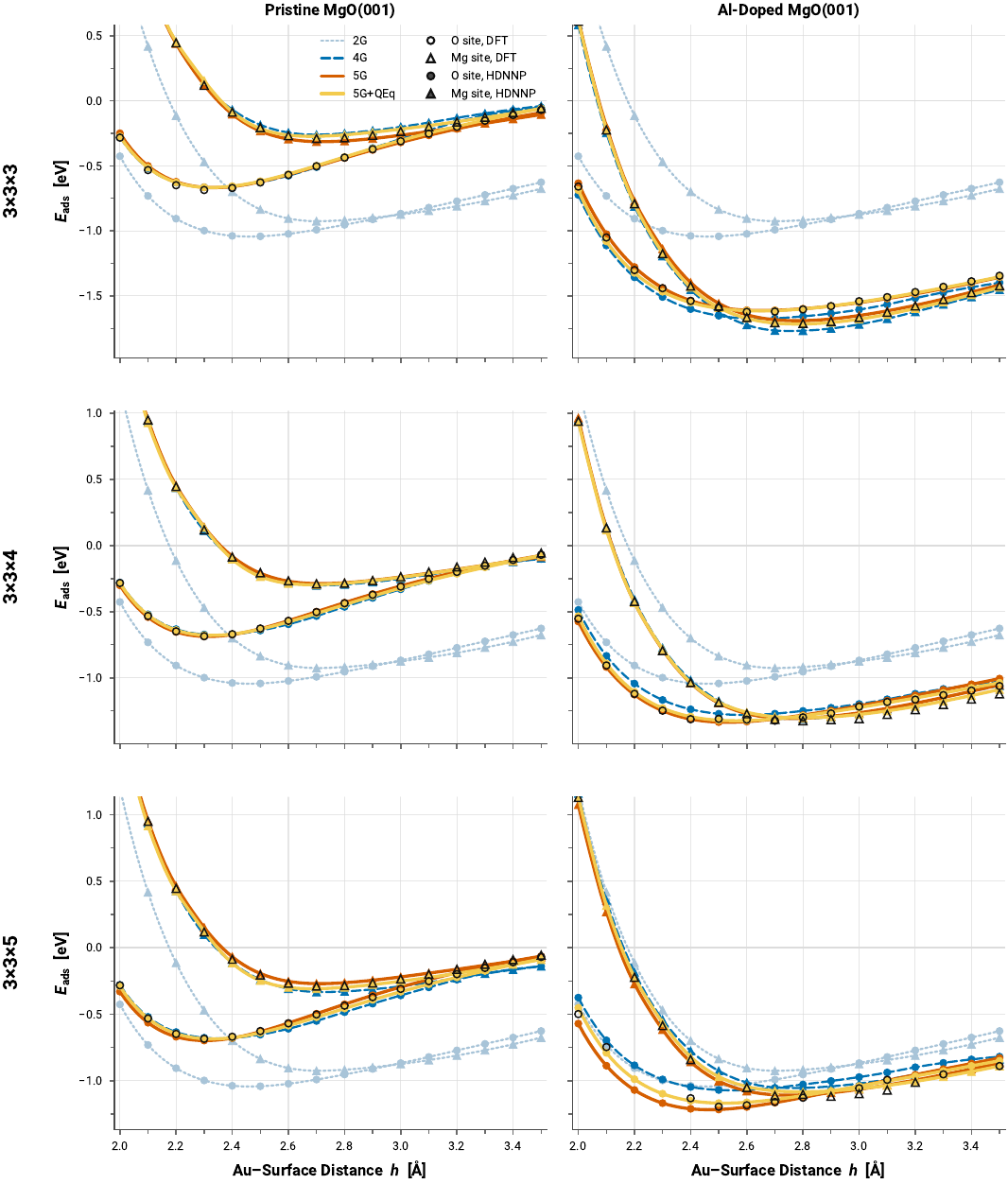}
  \caption{\textbf{Au atom adsorption on pristine and Al-doped MgO(001) for all three slab thicknesses.} Adsorption curves are shown for the pristine surface (left column) and the doped surface (right column), and at a top site above oxygen (circles) or magnesium (triangles). DFT references are given in black with open
  markers, while filled markers are used for the predictions of 2G-HDNNP (light blue), 4G-HDNNP (dark blue), 5G (orange), and 5G+QEq (yellow).}
  \label{fig:aumgo_curves}
\end{figure}

While the main text only presents and discusses the adsorption curve for the smallest slab that exhibits the largest effect (\textbf{Fig.~\ref{fig:aumgo_1}a}), we here also present a side-by-side comparison of the adsorption curves for all three slab thicknesses contained in the training dataset (\textbf{Fig.~\ref{fig:aumgo_curves}}). Note that the error metrics presented in main \textbf{Fig.~\ref{fig:aumgo_1}b} correctly average the results of all twelve adsorption curves. While 2G-HDNNP collapses the thickness- and doping-dependence of the adsorption energy onto one averaged curve, 4G-, 5G-, and 5G+QEq-HDNNP resolve these effects with high accuracy. For all global models, the quality of the description declines slightly for the largest slab, which correlates with the smaller overall effect of doping on the adsorption profile. Apart from a reduction in signal due to the increased distance between dopand and slab surface, this effect can partly be attributed to the lower availability of reference data for the largest slab, since several reference calculations did not converge.\\

\begin{figure}[!tb]
  \centering
  \includegraphics{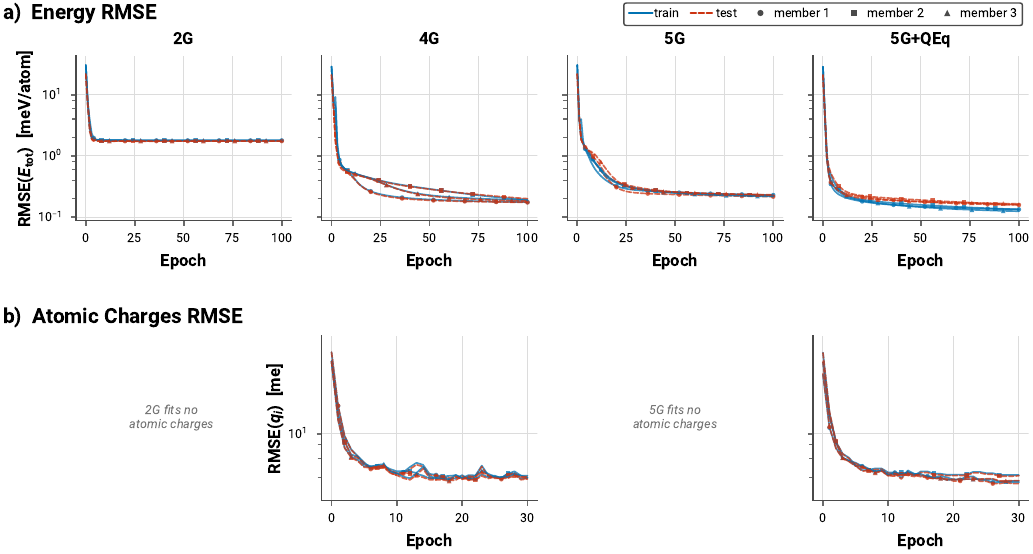}
  \caption{\textbf{Cost metric convergence during AuMgO model training.} \textbf{a)} Progression of the RMSE cost metric on the total binding energies in the train set (blue) and test set (red) for the three trained committee members.
  \textbf{b)} The same metric evaluated on the atomic charges. 2G and 5G do not use atomic charges as a target property.}
  \label{fig:aumgo_rmse}
\end{figure}

\begin{figure}[!tb]
  \centering
  \includegraphics{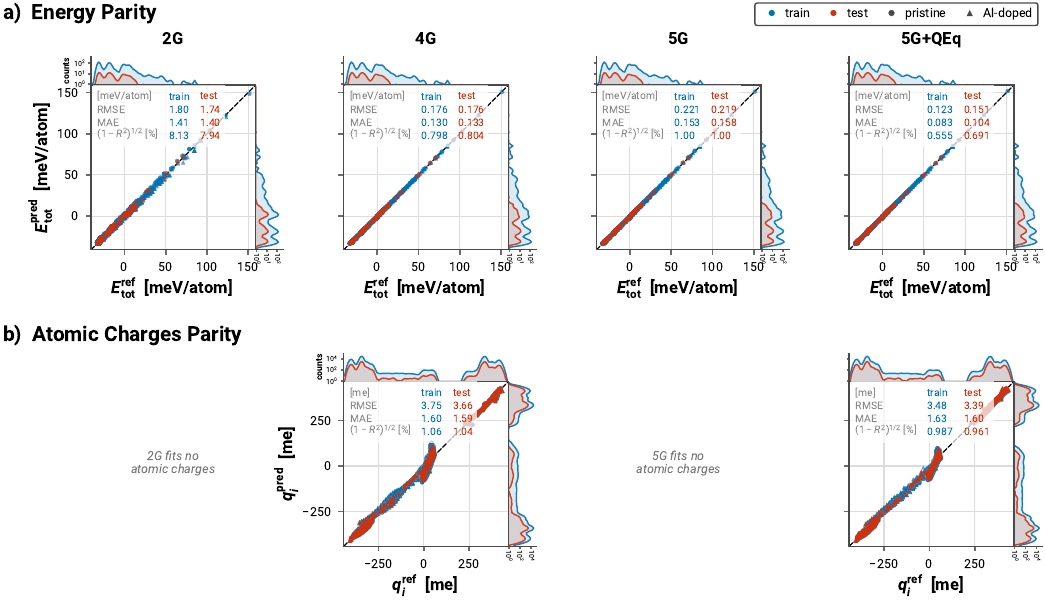}
  \caption{\textbf{Predicted vs. actual total energy and atomic charges for the production AuMgO HDNNPs.} \textbf{a)} Scatter plots of the parity between the committee-mean predictions and actual total binding energies for the four HDNNPs trained on the AuMgO dataset (2G, 4G, 5G, 5G+QEq) on the train set (blue) and test set (red). Pristine (circle) and aluminum-doped (triangle) structures are separated by their markers. 
  The associated histograms show the smoothed density profile along their respective axis in a logarithmic scale, normalized to the total number of samples. The inset table lists the RMSE, MAE, and standard error ratio in the epoch selected for production. \textbf{b)} The same metric evaluated on the atomic charges. 2G and 5G do not use atomic charges as a target property.}
  \label{fig:aumgo_parity}
\end{figure}

For completeness, we show the convergence of the root mean square error (RMSE) during training of every HDNNP in \textbf{Fig.~\ref{fig:aumgo_rmse}} and correlation plots of all trained properties for the final production fits of every model in \textbf{Fig.~\ref{fig:aumgo_parity}}, including the final achieved RMSE, mean absolute error (MAE), and standard error ratio ($\sqrt{1-R^2}$) without further discussion.

\FloatBarrier
\subsection{Charged Metal Clusters}

We investigated the representational capabilities of different HDNNP generations on a dataset of small \ce{Cu4} clusters in the gas phase at different total charges. Computational details for this system are given in Sec.~\ref{sec:methods:comp:cu4}.\\

\begin{figure}[!b]
  \centering
  \includegraphics{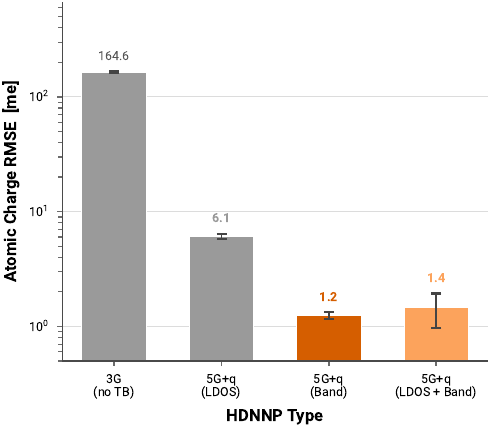}
  \caption{\textbf{Ablation of the TB descriptors for the \ce{Cu4} charge fit.} Test set RMSE of the atomic charges obtained with the 3G charge stage without TB features (gray) and for 5G+q with the LDOS band center $\Lambda_i$ (gray), the local band energy $\mathcal{E}_i$ (orange), or both descriptors (light orange). Bars show the committee mean, whiskers the standard deviation, and the numbers above the bars the RMSE averaged over committee members.}
  \label{fig:cu4_ablation}
\end{figure}

In order to identify which electronic structure descriptor carries the total charge state information, we retrained the charge stage of the 5G+q-HDNNP with different subsets of the direct TB features while keeping the dataset, the split, and the architecture fixed (\textbf{Fig.~\ref{fig:cu4_ablation}}). The bare 3G-HDNNP without TB descriptors yields a test set RMSE of 165~me. The LDOS band center $\Lambda_i$ alone already reduces this error by more than an order of magnitude, but the local band energy $\mathcal{E}_i$ lowers it to 1.2~me, i.e., by more than two orders of magnitude. Combining both descriptors yields no further improvement within the committee spread, showing that the band energy is the load-bearing descriptor for this system.\\

\begin{figure}[!tb]
  \centering
  \includegraphics{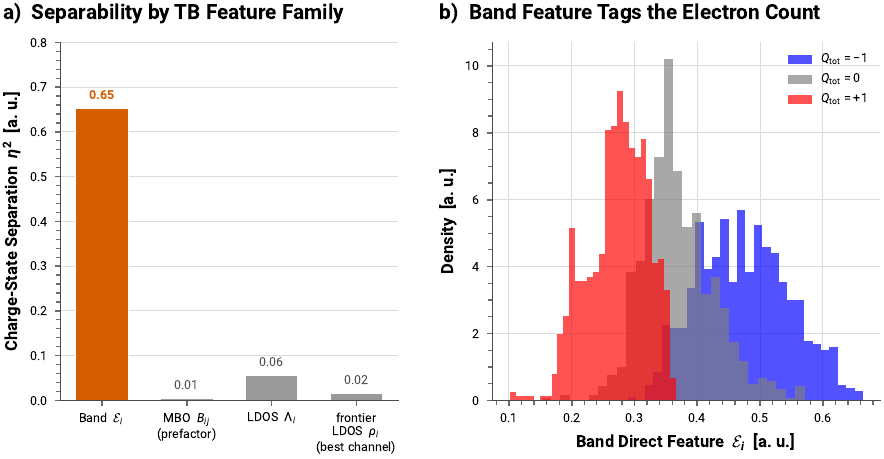}
  \caption{\textbf{Charge-state separability of the TB descriptor families for \ce{Cu4}.} \textbf{a)}~One-way ANOVA effect size $\eta^2$ of each descriptor family with respect to the three total charge states, evaluated on the training set. For the frontier LDOS, the best-separating energy channel is shown. \textbf{b)}~Distribution of the local band energy $\mathcal{E}_i$ over all atoms of the training set for the anionic (blue), neutral (gray), and cationic (red) clusters.}
  \label{fig:cu4_sep}
\end{figure}

This outcome is anticipated by an analysis of variance (ANOVA) study. This can be carried out before any training (\textbf{Fig.~\ref{fig:cu4_sep}a}), and we used it to select the descriptors for the production fits. The proportion of the descriptor variance that is explained by the total charge state, expressed as the one-way ANOVA effect size $\eta^2$, is 0.65 for the band energy, while the MBO, LDOS band center, and frontier LDOS families all remain below 0.06. The explanation for this is given by the distribution of the band energy resolved by charge state (\textbf{Fig.~\ref{fig:cu4_sep}b}). Adding an electron to the cluster
fills the next level of the TB spectrum, which shifts the local band energy of every atom. The three charge states therefore form three well-separated populations in this single descriptor.\\

\begin{figure}[!tb]
  \centering
  \includegraphics{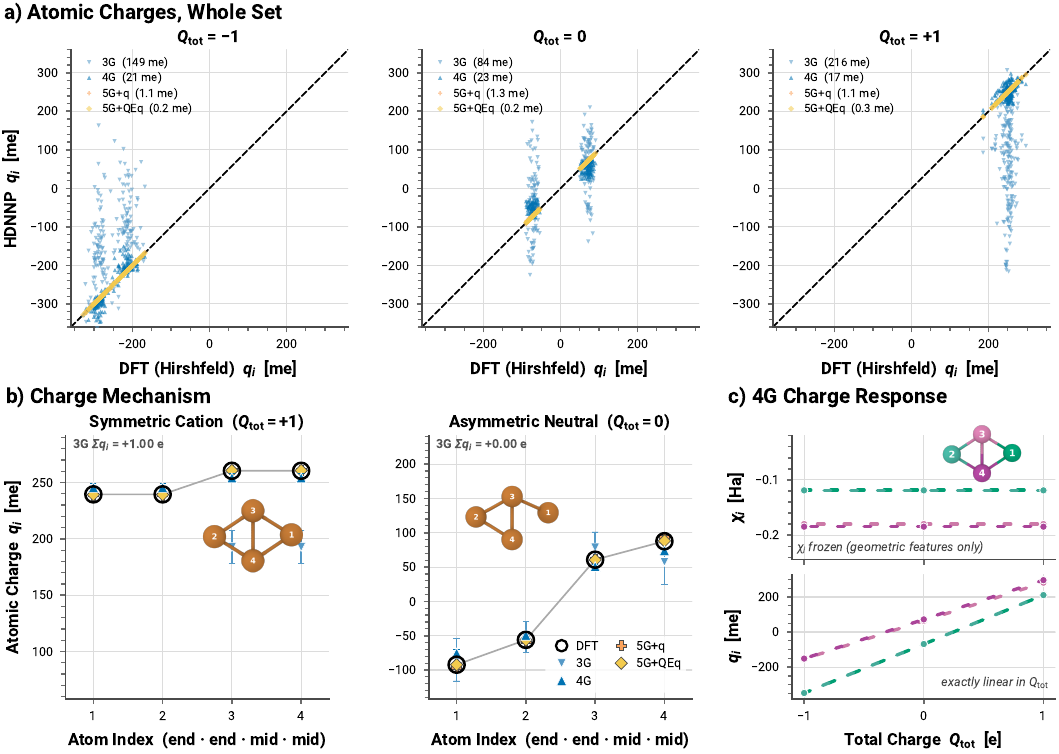}
  \caption{\textbf{Atomic charges of \ce{Cu4} and the mechanism behind 4G's limitation.}
  \textbf{a)} Comparison of the predicted atomic charges against DFT (Hirshfeld) across the whole test set, one panel per total charge state, for the 3G (light blue), 4G (dark blue), 5G+q (orange), and 5G+QEq (yellow) HDNNPs. The per-charge-state RMSEs are listed in the legends. \textbf{b)}~Atomic charges of a symmetric cation (left) and an asymmetric neutral cluster (right) from DFT (black circles) and from every charge-carrying model. Whiskers mark the committee spread and the insets show the atom numbering. \textbf{c)}~Electronegativities $\chi_i$ (top) and charges $q_i$ (bottom) of the two symmetry-distinct atoms of the same cluster predicted by the 4G-HDNNP as a function of the total charge.}
  \label{fig:cu4_charges}
\end{figure}

This difference in information content is reflected in the quality of the atomic charge description (\textbf{Fig.~\ref{fig:cu4_charges}a}). The 3G charges, which are not subject to a total charge constraint, scatter far from the reference for every charge state. 4G-HDNNP recovers the correct total charge but distributes it incorrectly among the atoms, whereas the two 5G variants reproduce the Hirshfeld charges with accuracy $\lessapprox 1 me$. The mechanism behind 4G-HDNNP's limitation is a lack of flexibility (\textbf{Fig.~\ref{fig:cu4_charges}b}): because the electronegativities $\upchi$ only depend on the local geometry, which is nearly identical for all three charge states, they are effectively frozen, and the QEq charges are then an exactly linear function of $Q_{\mathrm{tot}}$, in contrast to the non-linear reference charges (\textbf{Fig.~\ref{fig:cu4_charges}c}).\\

\begin{figure}[!tb]
  \centering
  \includegraphics{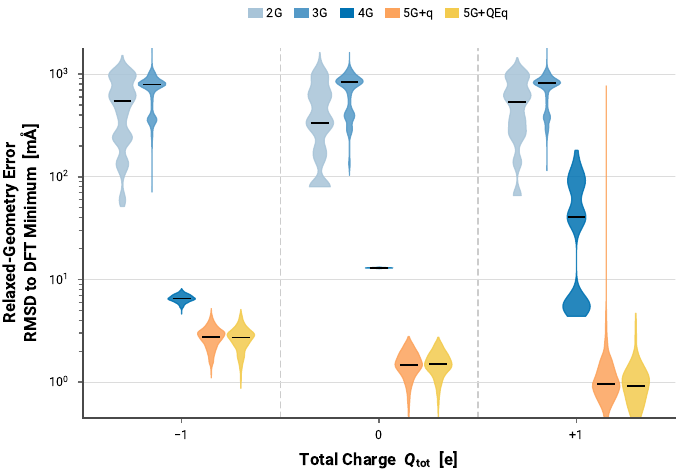}
  \caption{\textbf{Distributions of the geometry optimization errors of \ce{Cu4} at the sampled charge state.} Final RMSD of the six Cu--Cu distances relative to the DFT minimum of the respective charge state for all validation structures relaxed at the charge state they were sampled in, shown as one violin per model and charge state on a logarithmic scale. Horizontal bars mark the median.}
  \label{fig:cu4_geoopt}
\end{figure}

\begin{figure}[!tb]
  \centering
  \includegraphics{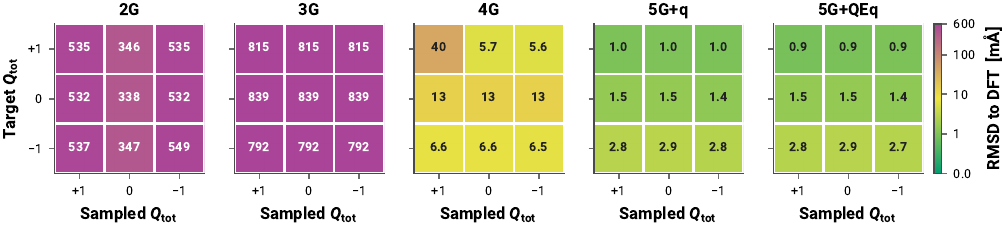}
  \caption{\textbf{Geometry optimizations of \ce{Cu4} across charge states.} Median RMSD of the six Cu--Cu distances relative to the DFT minimum of the target charge state for validation structures sampled at one charge state (columns) and relaxed toward every target charge state (rows) with all five models. The diagonal is the optimization error at fixed charge, the off-diagonal entries probe the structural response to a switched total charge.}
  \label{fig:cu4_crossrelax}
\end{figure}

The geometry optimizations of the main text (\textbf{Fig.~\ref{fig:cu4_2}}) are resolved in more detail in \textbf{Figs.~\ref{fig:cu4_geoopt}} and~\textbf{\ref{fig:cu4_crossrelax}}. The final root mean square deviations (RMSDs) for the relaxations in each structure's own total charge state show that 2G and 3G end up as much as 1~\AA{} away from the DFT minimum for every charge state, while 4G-HDNNP reaches 6 and 13~m\AA{} for the anion and the neutral cluster but spreads over more than an order of magnitude for the cation. Both 5G variants relax to within 3~m\AA{} with narrow distributions, except for a single misrepresented outlier for 5G+q. 

The full matrix of sampled and target charge states exposes the mechanism (\textbf{Fig.~\ref{fig:cu4_crossrelax}}): 2G and 3G do not respond to a change of total charge at all and exhibit large errors across the board. For the 4G-HDNNP, the relaxation of the cation in its original charge state performs weakest, whereas for 5G+q and 5G+QEq the final error is set by the target state alone and is the same whether the structure was sampled in that state or in another.\\


\begin{figure}[!tb]
  \centering
  \includegraphics{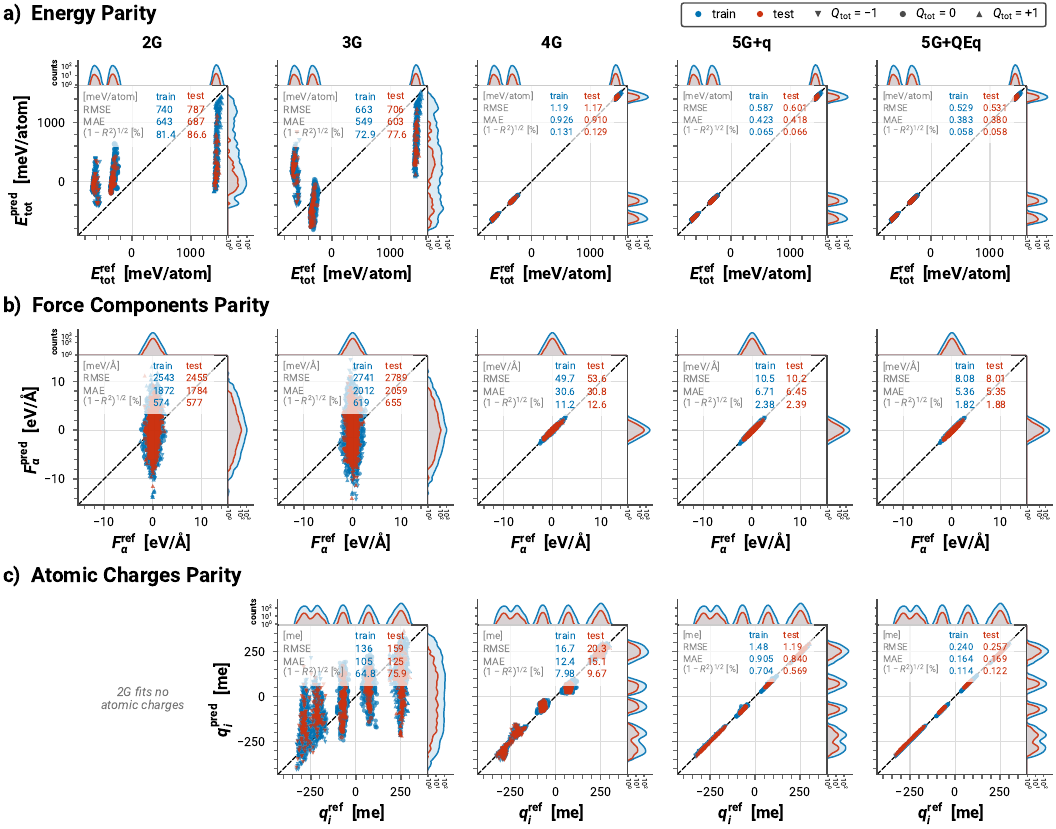}
  \caption{\textbf{Predicted vs. actual total energies, force components, and atomic charges for the production \ce{Cu4} HDNNPs.} \textbf{a)} Scatter plots of the parity between the committee-mean predictions and actual total binding energies for the five HDNNPs trained on the \ce{Cu4} dataset (2G, 3G, 4G, 5G+q, 5G+QEq) for the train set (blue) and test set (red). Structures of the three total charge states are separated by their markers (triangle down: $Q_{\mathrm{tot}}=-1$, circle: $0$, triangle up: $+1$). The associated histograms show the smoothed density profile along their respective axis in a logarithmic scale, normalized to the total number of samples. The inset table lists the RMSE, MAE, and standard error ratio in the epoch selected for production. \textbf{b)} The same metric evaluated on the atomic force components. \textbf{c)} The same metric evaluated on the atomic charges. 2G does not use atomic charges as a target property.}
  \label{fig:cu4_parity}
\end{figure}

\begin{figure}[!tb]
  \centering
  \includegraphics{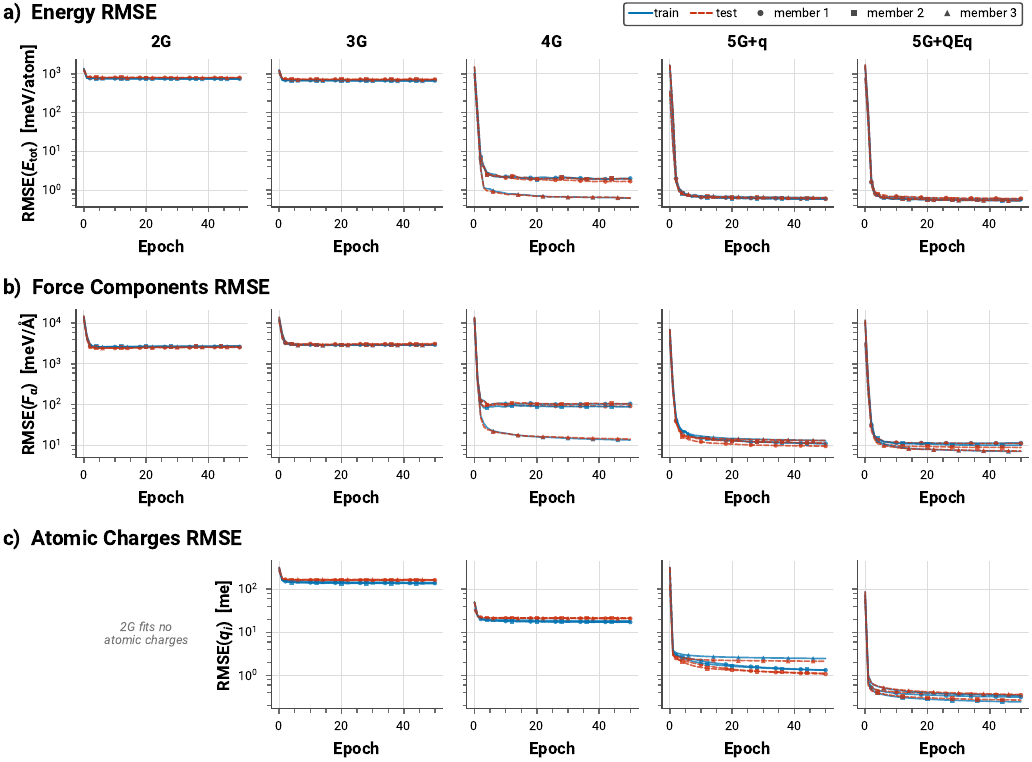}
  \caption{\textbf{Cost metric convergence during \ce{Cu4} model training.} \textbf{a)} Progression of the RMSE cost metric on the total energies in the train set (blue) and test set (red) for the three trained committee members of the 2G, 3G, 4G, 5G+q, and 5G+QEq HDNNPs. \textbf{b)} The same metric evaluated on the atomic force components. \textbf{c)} The same metric evaluated on the atomic charges. 2G does not use atomic charges as a target property.}
  \label{fig:cu4_training}
\end{figure}

For completeness, we show correlation plots of all trained properties for the final production fits of every model in \textbf{Fig.~\ref{fig:cu4_parity}} and the convergence of the RMSE during training of every HDNNP in \textbf{Fig.~\ref{fig:cu4_training}}, including the final achieved RMSE, MAE, and standard error ratio, without further discussion.


\FloatBarrier
\subsection{Cumulene--Polyyne Carbon Chains}

We investigated the torsional barrier of the terminal \ce{CH2} groups in cumulenes and the change of the bonding pattern along the carbon backbone upon interconversion between cumulenes and polyynes as examples of non-local $\pi$-conjugation. Computational details for this system are given in Sec.~\ref{sec:methods:comp:cumulene}.\\

\begin{figure}[!tb]
  \centering
  \includegraphics[width=.9\textwidth]{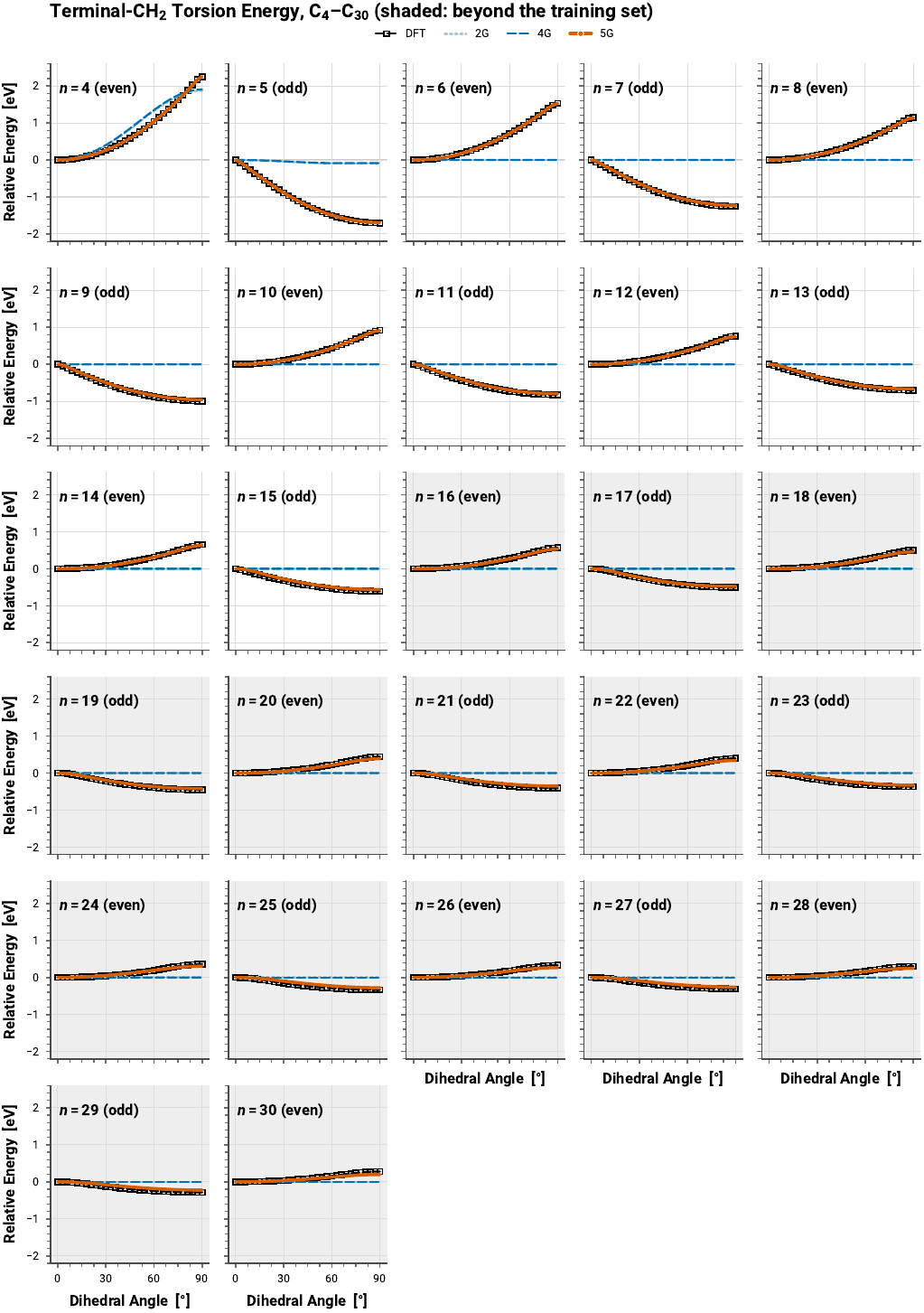}
  \caption{\textbf{Torsion profiles of all cumulenes C$_n$H$_4$ with $n=4-30$.} Energy relative to the planar conformation as a function of the dihedral angle between the two terminal \ce{CH2} groups on rigid ideal geometries. The DFT reference is given in black with open markers, HDNNP predictions are shown for 2G (light blue, dotted), 4G (dark blue, dashed), and 5G (orange, solid). Shaded panels mark chain lengths beyond the training set ($n\geq16$).}
  \label{fig:chains_torsion}
\end{figure}

While the main text shows the torsion profiles of C$_{11}$H$_4$ and C$_{12}$H$_4$ as representative examples (\textbf{Fig.~\ref{fig:chains_1}b}), we here present the full profiles for all chain lengths from $n=4$ to 30 (\textbf{Fig.~\ref{fig:chains_torsion}}). The DFT reference alternates between a maximum at $90^\circ$ for even $n$ and a minimum for odd $n$, with a barrier that decays slowly with chain length. The 5G-HDNNP follows this alternation for every molecule, including the extrapolation regime $n>15$, where the barrier is slightly underestimated for the longest chains. 2G- and 4G-HDNNP only capture the barrier of the shortest molecule, C$_4$H$_4$, in which both termini lie within the cutoff sphere of every atom. They yield a flat profile for all other chain lengths.\\

\begin{figure}[!tb]
  \centering
  \includegraphics{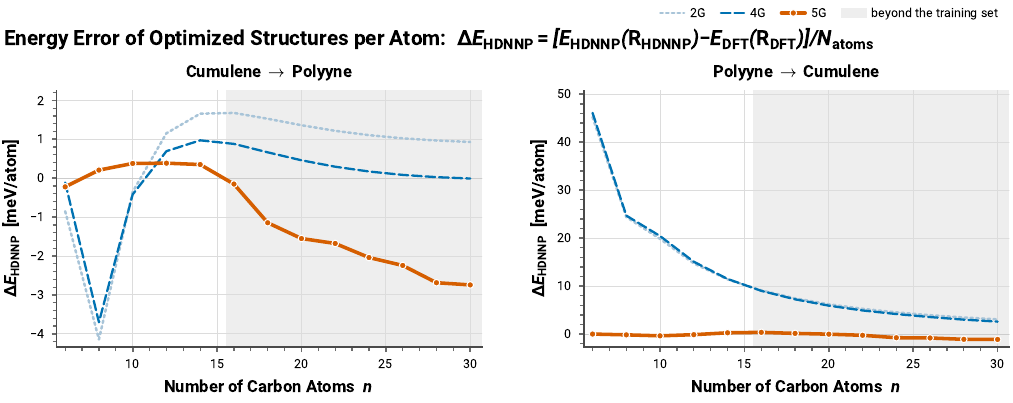}
  \caption{\textbf{Energy error of the HDNNP-optimized interconversion structures.} Per-atom energy difference $\Delta E_{\mathrm{HDNNP}} = [E_{\mathrm{HDNNP}}(R_{\mathrm{HDNNP}}) - E_{\mathrm{DFT}}(R_{\mathrm{DFT}})]/N_{\mathrm{atoms}}$ between the HDNNP energy of the HDNNP-relaxed structure and the DFT energy of the DFT-relaxed structure as a function of chain length for the cumulene~$\rightarrow$~polyyne (left) and polyyne~$\rightarrow$~cumulene (right) directions for the 2G (light blue, dotted), 4G (dark blue, dashed), and 5G (orange, solid) committees. The shaded region marks chain lengths beyond the training set ($n>15$).}
  \label{fig:chains_interconv}
\end{figure}

The interconversion analysis of the main text scores the HDNNP-relaxed structures by DFT single-point energies (\textbf{Fig.~\ref{fig:chains_2}b}) in order to isolate the geometric contribution to the correctness of the prediction. Complementarily, \textbf{Fig.~\ref{fig:chains_interconv}} compares the energy that each model assigns to its own relaxed structure with the DFT energy of the DFT minimum. For the 5G-HDNNP this error stays within about 1~meV/atom over the entire training range in both directions and grows slowly to about $-3$~meV/atom for the longest polyynes, reflecting the moderate residual bond alternation discussed in the main text. 2G- and 4G-HDNNPs behave nearly identically. In the cumulene~$\rightarrow$~polyyne direction they show a pronounced error for C$_8$ and remain at 0--2~meV/atom beyond the training set. This underlines that the energy loss itself is not a good measure for the chemical correctness of the resulting structure. In the polyyne~$\rightarrow$~cumulene direction their error decays slowly from 46~meV/atom for the smallest molecule to 3~meV/atom for the largest one.

\begin{figure}[!tb]
  \centering
  \includegraphics{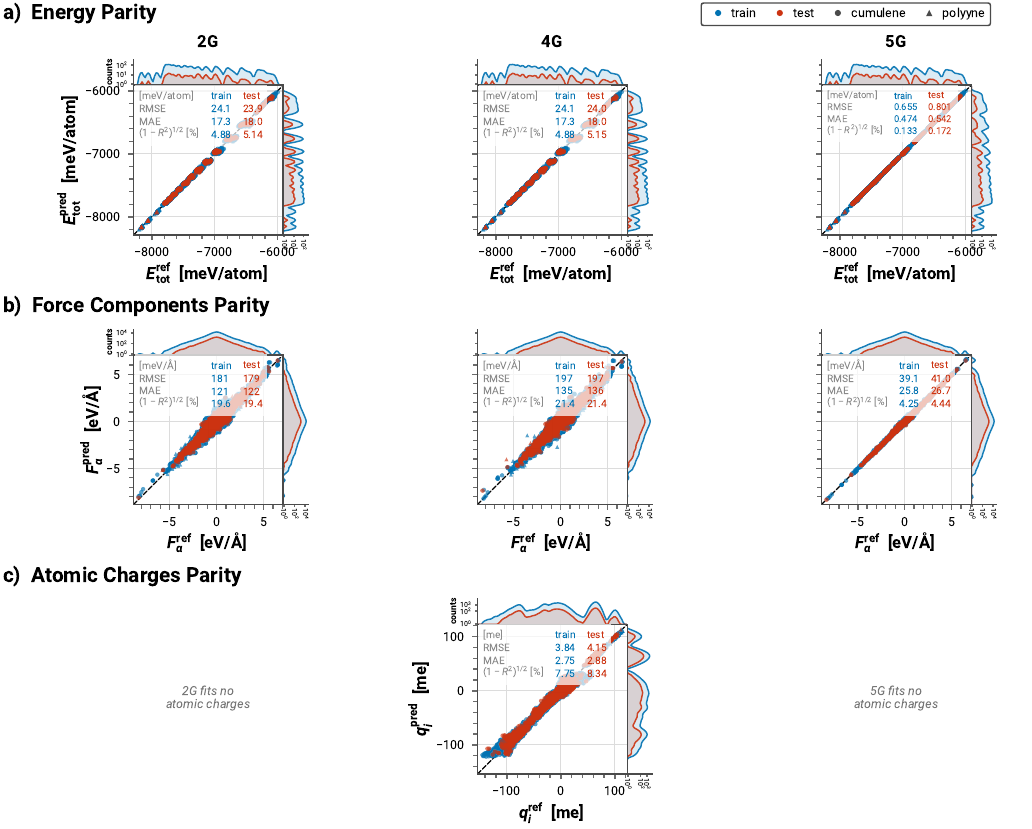}
  \caption{\textbf{Predicted vs. actual total energies, force components, and atomic charges for the production carbon-chain HDNNPs.} \textbf{a)} Scatter plots of the parity between the committee-mean predictions and actual total energies for the three HDNNPs trained on the cumulene--polyyne dataset (2G, 4G, 5G) on the train set (blue) and test set (red). Cumulenes (circle) and polyynes (triangle) are separated by their markers. The associated histograms show the smoothed density profile along their respective axis in a logarithmic scale, normalized to the total number of samples. The inset table lists the RMSE, MAE, and standard error ratio in the epoch selected for production. \textbf{b)} The same metric evaluated on the atomic force components. \textbf{c)} The same metric evaluated on the atomic charges. Only 4G uses atomic charges as a target property.}
  \label{fig:chains_parity}
\end{figure}

\begin{figure}[!tb]
  \centering
  \includegraphics{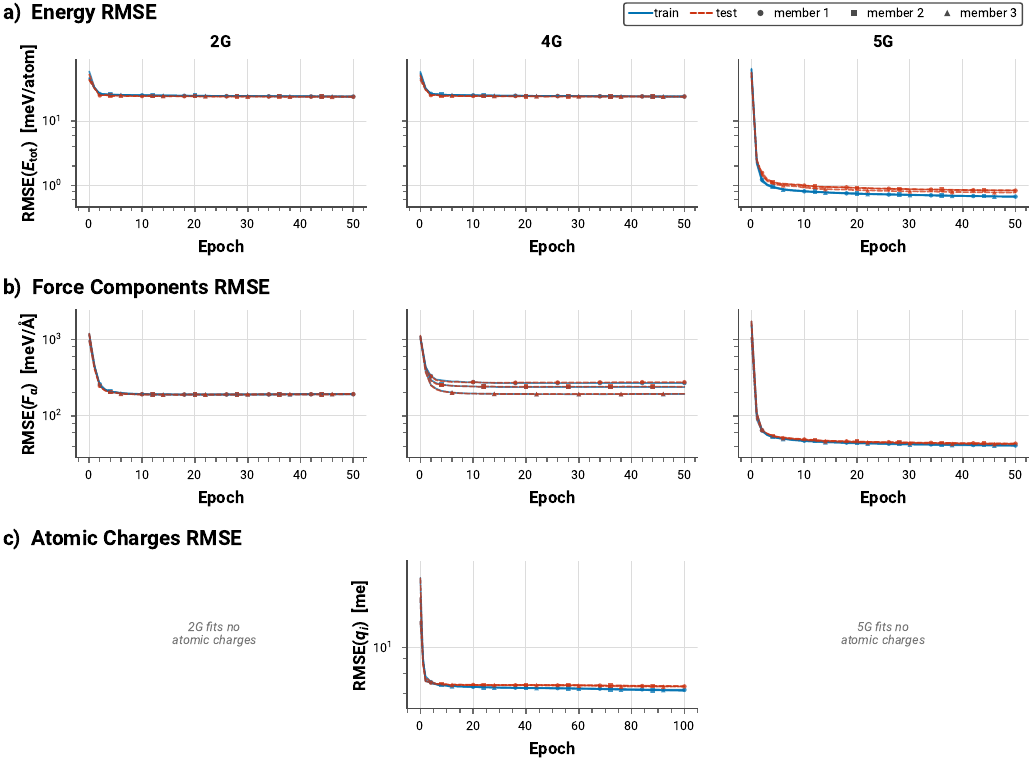}
  \caption{\textbf{Cost metric convergence during carbon-chain model training.} \textbf{a)} Progression of the RMSE cost metric on the total energies in the train set (blue) and test set (red) for the three trained committee members of the 2G, 4G, and 5G HDNNPs. \textbf{b)} The same metric evaluated on the atomic force components. \textbf{c)} The same metric evaluated on the atomic charges. Only 4G uses atomic charges as a target property.}
  \label{fig:chains_training}
\end{figure}

For completeness, we show correlation plots of all trained properties for the final production fits of every model in \textbf{Fig.~\ref{fig:chains_parity}} and the convergence of the RMSE during training of every HDNNP in \textbf{Fig.~\ref{fig:chains_training}}, including the final achieved RMSE, MAE, and standard error ratio, without further discussion.


\FloatBarrier
\subsection{Nitrogen on Armchair Graphene Nanoribbons}

We investigated the adsorption of a nitrogen atom on armchair graphene nanoribbons of increasing width, whose adsorption energy is modulated by confinement-induced changes in the band gap of the ribbon. Computational details for this system are given in Sec.~\ref{sec:methods:comp:nanoribbons}.\\

\begin{figure}[!b]
  \centering
  \includegraphics{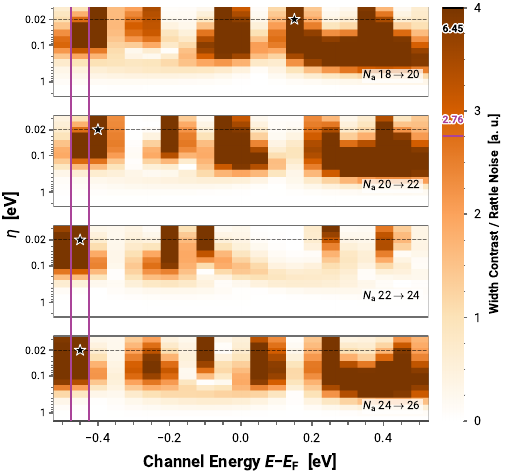}
  \caption{\textbf{Channel selection rationale for the frontier LDOS grid $\rho_i$.} The effectiveness of each channel in a 21-gridpoint window around the Fermi level is shown for distinguishing the four transitions between the widest ribbons. It is measured as the ratio of the channel contrast between two adjacent widths and the channel's sensitivity to noise from thermal rattles of the atomic positions (signal-to-noise ratio (SNR), color map). Within each transition, the half-width of the applied Lorentzian broadening functions $\eta$ is varied individually for each channel. For $\eta\rightarrow 1$ (broad channels), channels are equally applicable to any ribbon width but carry little signal. At sharp $\eta$, no single channel carries all width pairs, but their combination resolves the entire range. The final value for $\eta=0.02$ is selected based on the best SNR per width pair across all channels (black stars) and the worst SNR across width pairs in a single channel (purple box).}
  \label{fig:ribbons_snr}
\end{figure}

The non-local electronic structure signal is transmitted most prominently by the frontier LDOS descriptor $\rho_i$. An advantage of physically motivated electronic structure readouts like $\rho_i$ is that their hyperparameters are interpretable: as the Lorentzian half-width $\eta$ sharpens ($\eta\rightarrow 0.01$), energy channels tune into individual ribbon width transitions, so the grid as a whole resolves every transition better. At the same time, channels become more susceptible to thermal fluctuations and less transferable to other transitions. A successful choice of sampling grid must therefore compromise between width contrast, rattle noise, and transferability. Moreover, a denser grid is more computationally expensive. Among the grids we tested the best compromise is a window of $\pm 0.5$~eV around the median Fermi level of the adsorbed structures sampled by 21 energy channels and a Lorentzian broadening factor $\eta=0.02$~eV (\textbf{Fig.~\ref{fig:ribbons_snr}}).\\

\begin{figure}[!b]
  \centering
  \includegraphics{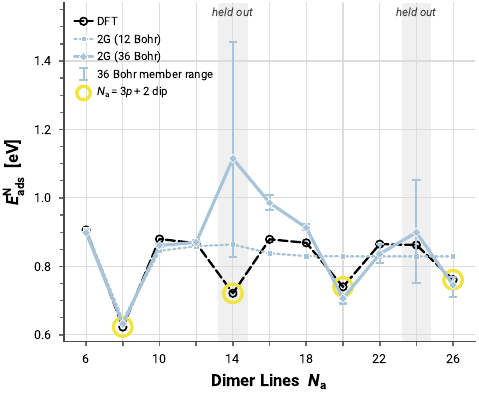}
  \caption{\textbf{Nitrogen atom adsorption energy 2G-HDNNP capacity study.} The nitrogen top-site adsorption energy is plotted as a function of the ribbon width specified by the number of dimer lines $N_\mathrm{a}$ for the DFT reference (black, dotted, open circles), a 2G-HDNNP trained with a regular 12~$a_0$ cutoff radius (light blue, dotted, square), and a 2G-HDNNP trained with a tripled cutoff radius of 36~$a_0$ (light blue, solid, diamond) to examine the capacity of a local model with full geometrical information. While the model is able to regress the adsorption energy correctly for widths within the training data, it strongly overestimates it on the held-out $N_\mathrm{a}=14$ ribbon, predicting a global maximum instead of a local minimum with large committee spread.}
  \label{fig:ribbons_2g_capacity}
\end{figure}

As a capacity test for purely geometrical descriptors, we trained a 2G-HDNNP with a cutoff radius large enough to fully enclose all ribbons in the training data $r_{\mathrm{c}}=36~a_0$, turning it effectively into a global geometric model (\textbf{Fig.~\ref{fig:ribbons_2g_capacity}}). This model produces a much richer profile for the adsorption energy than its local counterpart and reproduces the minima at ribbon widths contained in the training data relative to the reference method with reasonable precision. However, for the two held-out ribbons the committee spread is larger than the overall energy scale of the adsorption energy differences and this model predicts a global maximum instead of a local minimum for the ribbon with $N_\mathrm{a}=14$. This demonstrates that pure knowledge of all geometrical information in a entire system is not always sufficient to learn the underlying physical effects.\\

\begin{figure}[!tb]
  \centering
  \includegraphics{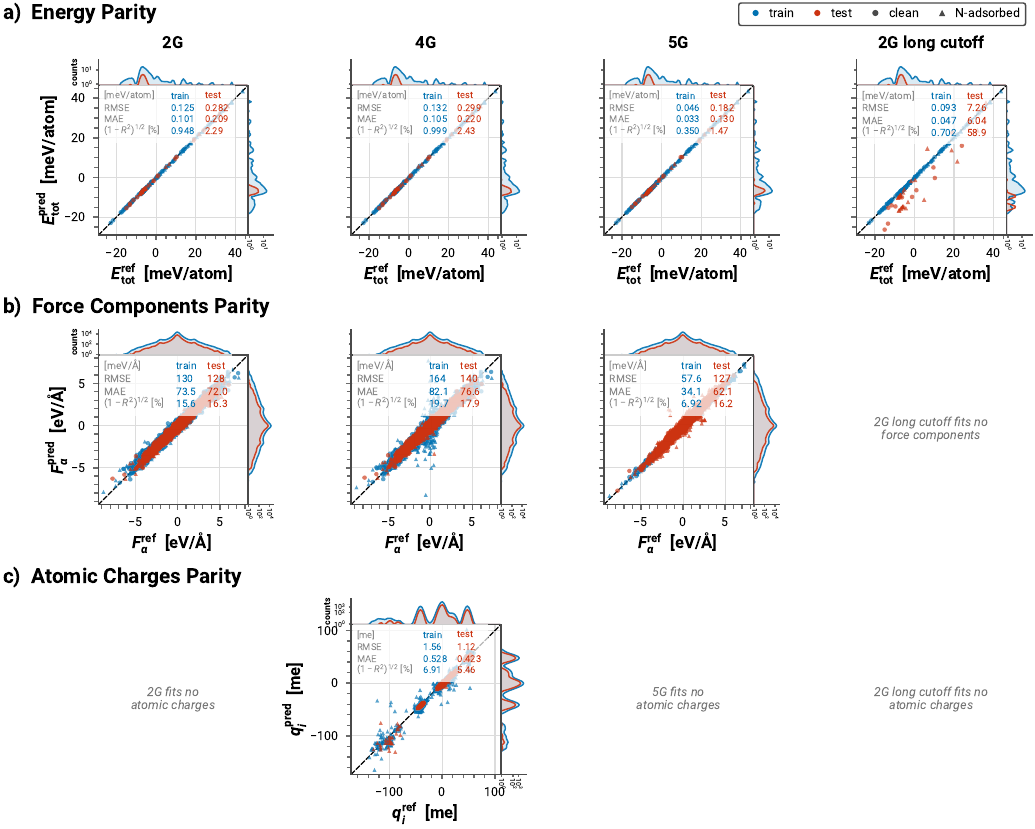}
  \caption{\textbf{Predicted vs. actual total energies, force components, and atomic charges for the production nanoribbon HDNNPs.} \textbf{a)} Scatter plots of the parity between the committee-mean predictions and actual total energies for the four HDNNPs trained on the nanoribbon dataset (2G, 4G, 5G, 2G large cutoff capacity test) on the train set (blue) and test set (red). Clean (circle) and N-adsorbed (triangle) ribbons are separated by their markers. The associated histograms show the smoothed density profile along their respective axis in a logarithmic scale, normalized to the total number of samples. The inset table lists the RMSE, MAE, and standard error ratio in the epoch selected for production. \textbf{b)} The same metric evaluated on the atomic force components. \textbf{c)} The same metric evaluated on the atomic charges. Only 4G uses atomic charges as a target property.}
  \label{fig:ribbons_parity}
\end{figure}

\begin{figure}[!tb]
  \centering
  \includegraphics{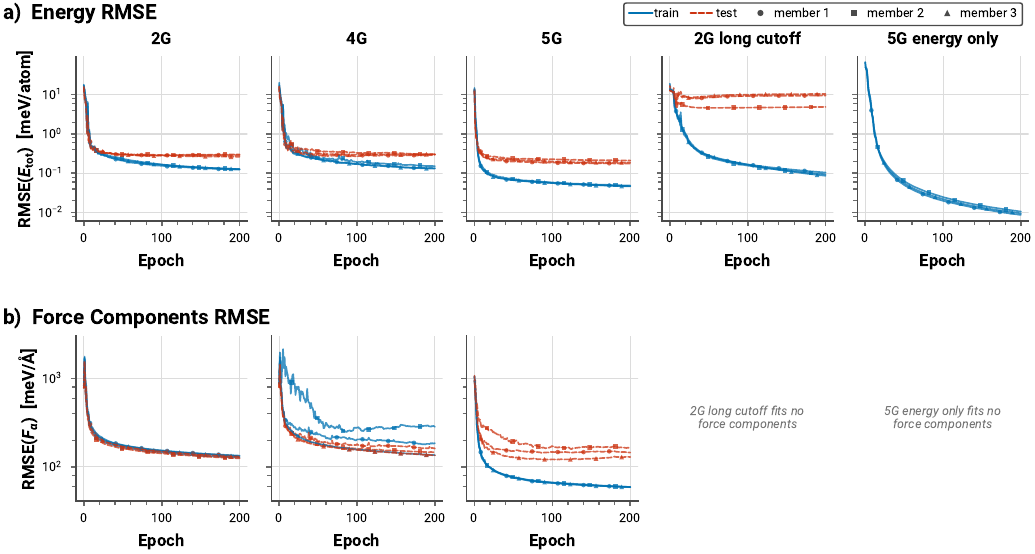}
  \caption{\textbf{Cost metric convergence during nanoribbon model training.} \textbf{a)} Progression of the RMSE cost metric on the total energies in the train set (blue) and test set (red) for the three trained committee members of the 2G, 4G, 5G HDNNPs, the 5G variant trained on energies only, and the 2G large cutoff capacity test. \textbf{b)} The same metric evaluated on the atomic force components. The energy-only 5G variant does not use forces as a target property.}
  \label{fig:ribbons_training}
\end{figure}

For completeness, we show correlation plots of all trained properties for the final production fits of every model in \textbf{Fig.~\ref{fig:ribbons_parity}} and the convergence of the RMSE during training of every HDNNP in \textbf{Fig.~\ref{fig:ribbons_training}}, including the final achieved RMSE, MAE, and standard error ratio, without further discussion.


\FloatBarrier
\subsection{Lithium between Biased Bilayer Graphene Electrodes}

We investigated a lithium atom between two bilayer graphene electrodes held at a potential difference as a minimal model of an electrochemical cell in the grand-canonical ensemble. Computational details for this system are given in Sec.~\ref{sec:methods:comp:gc}.\\

\begin{figure}[!b]
  \centering
  \includegraphics{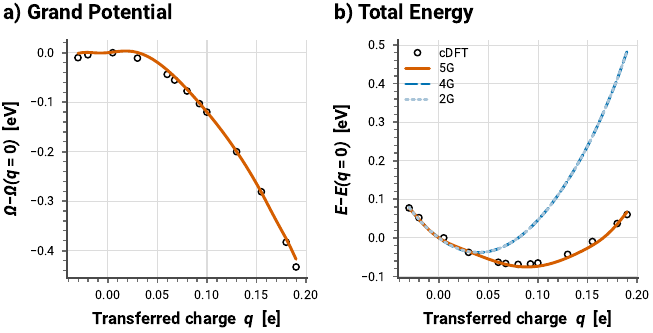}
  \caption{\textbf{Capacitive response of the biased graphene cell.} \textbf{a)}~Grand potential $\Omega$ relative to the unbiased cell as a function of the charge $q$ transferred between the two electrodes at a fixed Li position from cDFT (black, open circles) and the 5G-HDNNP (orange, solid). \textbf{b)}~Corresponding total energy $E=\Omega+\Delta\mu\,q$ from cDFT and the 5G, 4G (dark blue, dashed), and 2G (light blue, dotted) HDNNPs.}
  \label{fig:li_gc}
\end{figure}

The main text characterizes the bias response through the tilt of the double well at fixed transferred charge (\textbf{Fig.~\ref{fig:ligraphene_1}b}). \textbf{Fig.~\ref{fig:li_gc}} probes the complementary response of the grand potential to the amount of charge transferred between the electrodes at a fixed Li position, which is the capacitive behavior of the cell. The 5G-HDNNP reproduces the cDFT grand potential over the entire loading range, including its non-parabolic shape. Transforming back to the total energy via $E=\Omega+\Delta\mu\,q$ recovers the shallow minimum of the cDFT total energy near $q\approx0.08~e$. Since the bias-blind 2G- and 4G-HDNNPs predict the same grand potential for every bias, their total energy consists of the charging work alone and recovers only about half of the stabilization by the transferred charge.\\

\begin{figure}[!b]
  \centering
  \includegraphics{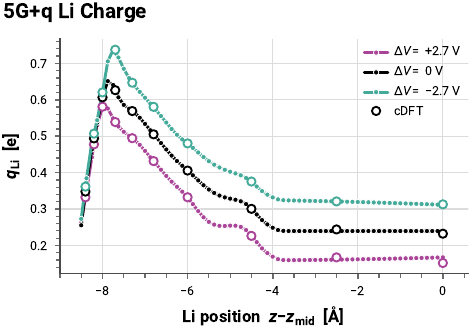}
  \caption{\textbf{Li charge along the transfer coordinate under bias.} Atomic charge of the Li atom predicted by the 5G+q charge stage as a function of the Li position relative to the cell midplane at biases of $+2.7$~V (purple), $0$~V (black), and $-2.7$~V (green). Open circles are the cDFT reference charges at each bias. Only half of the simulation cell is shown, the other half follows from the mirror symmetry of the cell.}
  \label{fig:li_charge}
\end{figure}

An additional 5G+q model was trained to produce an atomic charge prediction matching the cDFT reference values along the full transfer coordinate between the two bilayer graphene sheets (\textbf{Fig.~\ref{fig:li_charge}}). Its Lithium charge is compared to the cDFT reference in \textbf{Fig.~\ref{fig:li_charge}}. Close to the electrode the lithium is strongly cationic with a charge of 0.6--0.7~$e$, which decays to a bias-dependent plateau of 0.2--0.3~$e$ in the vacuum gap. A negative bias increases the Li charge and a positive bias decreases it at every position. The 5G+q model follows the cDFT charges for all three biases along the entire path, demonstrating that the potential-aware TB descriptors transmit the bias to the charge networks.\\

\begin{figure}[!tb]
  \centering
  \includegraphics{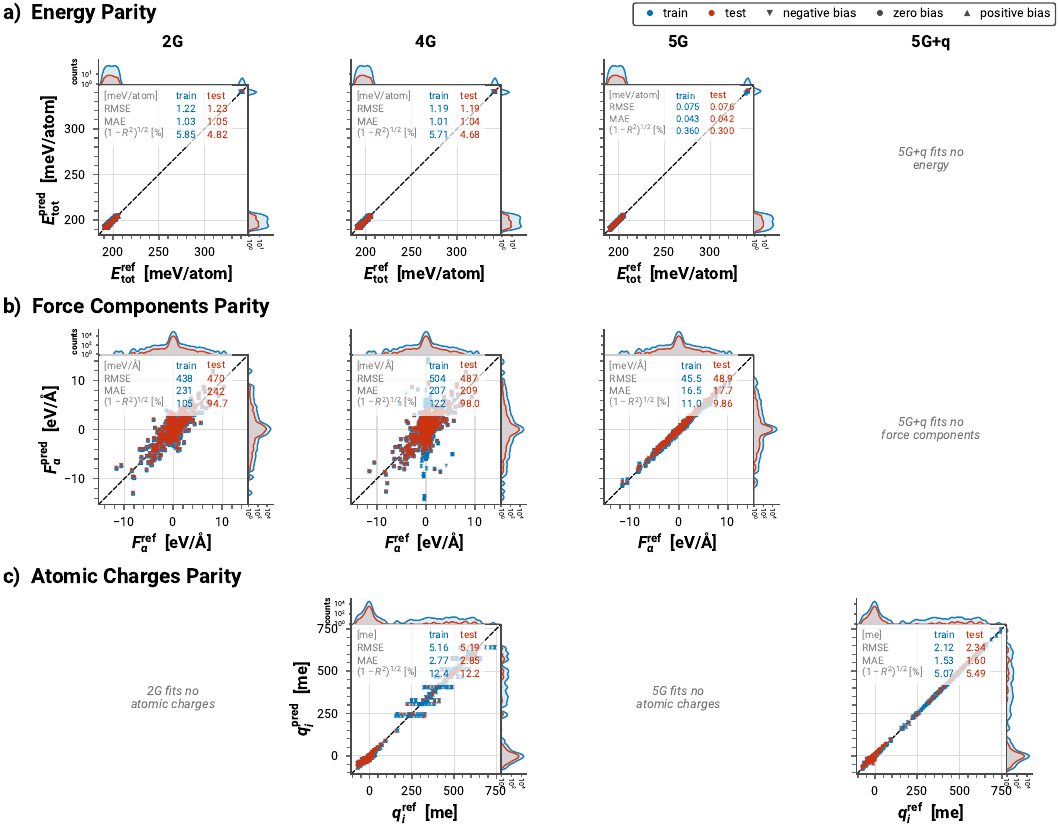}
  \caption{\textbf{Predicted vs. actual grand potentials, force components, and atomic charges for the production Li--graphene HDNNPs.} \textbf{a)} Scatter plots of the parity between the committee-mean predictions and actual grand potentials $\Omega$ for the HDNNPs trained on the Li--graphene dataset (2G, 4G, 5G) on the train set (blue) and test set (red). Structures at negative (triangle down), zero (circle), and positive bias (triangle up) are separated by their markers. Energies are shown relative to the cDFT test set mean. The associated histograms show the smoothed density profile along their respective axis in a logarithmic scale, normalized to the total number of samples. The inset table lists the RMSE, MAE, and standard error ratio in the epoch selected for production. \textbf{b)} The same metric evaluated on the atomic force components. \textbf{c)} The same metric evaluated on the atomic charges for the 4G-HDNNP and the separate 5G+q charge stage, which uses only atomic charges as a target property.}
  \label{fig:li_parity}
\end{figure}

\begin{figure}[!tb]
  \centering
  \includegraphics{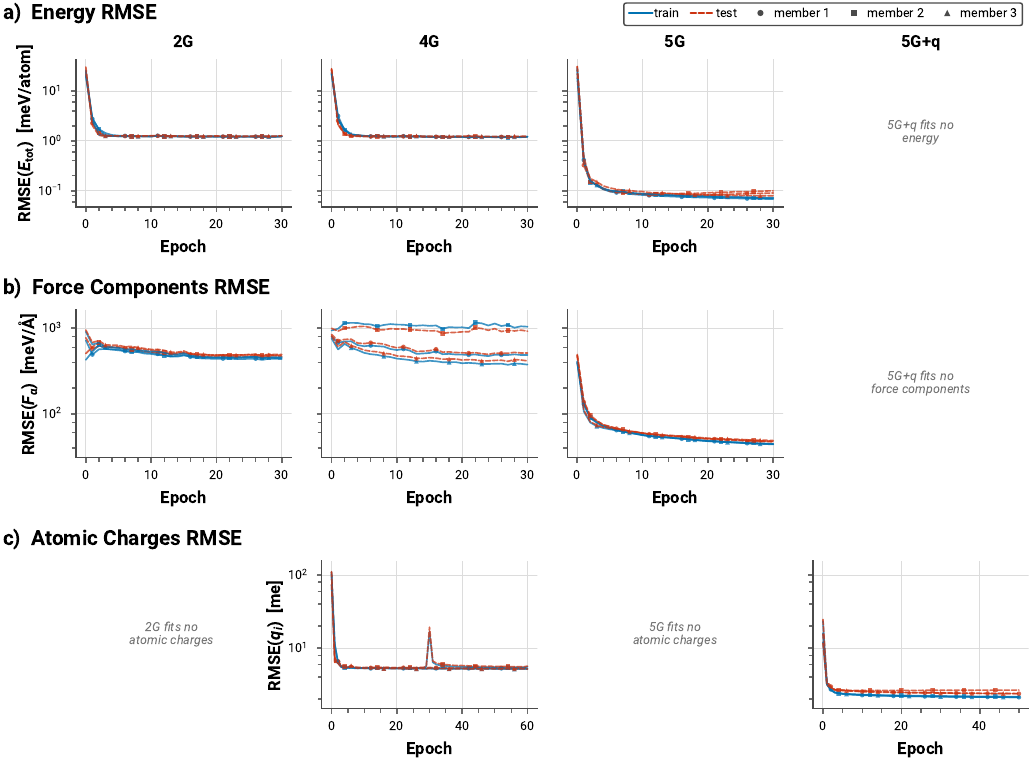}
  \caption{\textbf{Cost metric convergence during Li--graphene model training.} \textbf{a)} Progression of the RMSE cost metric on the grand potentials in the train set (blue) and test set (red) for the three trained committee members of the 2G, 4G, and 5G HDNNPs. \textbf{b)} The same metric evaluated on the atomic force components. \textbf{c)} The same metric evaluated on the atomic charges for the 4G-HDNNP and the separate 5G+q charge stage, which uses only atomic charges as a target property.}
  \label{fig:li_training}
\end{figure}

For completeness, we show correlation plots of all trained properties for the final production fits of every model in \textbf{Fig.~\ref{fig:li_parity}} and the convergence of the RMSE during training of every HDNNP in \textbf{Fig.~\ref{fig:li_training}}, including the final achieved RMSE, MAE, and standard error ratio, without further discussion.


\FloatBarrier
\subsection{Globality and Scaling Benchmarks}

We investigated the performance of the implemented linear-scaling resolvent solver in terms of its computational scaling and its ability to reproduce a global signal accurately.\\

\begin{figure}[!b]
  \centering
  \includegraphics{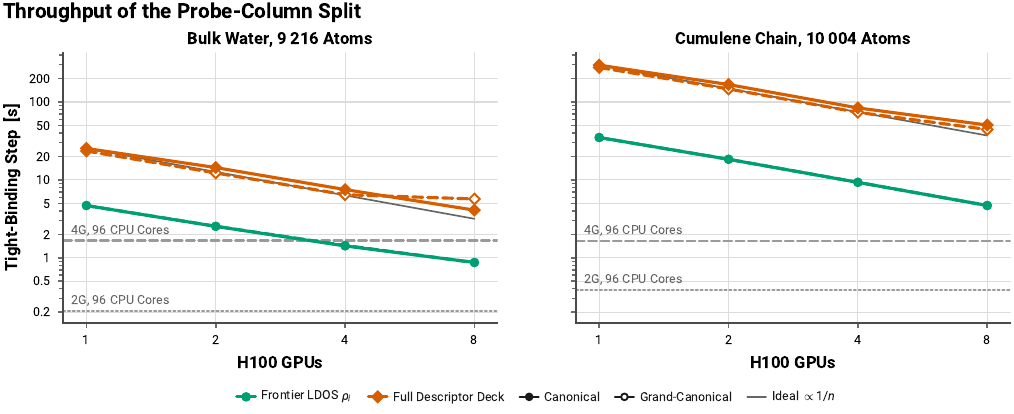}
  \caption{\textbf{Strong scaling of the resolvent solver across multiple GPUs.} Tight-binding step of the server alone, i.e.\ without the \textsc{RuNNer} client's fixed CPU share, for 9\,216 water and 10\,004 chain atoms over 1, 2, 4, and 8 H100 devices, with the probe columns distributed over the devices instead of the atoms. The frontier-LDOS deck (green) is shown against the full descriptor deck (orange), each in the canonical (solid, filled markers) and grand-canonical (dashed, open markers) ensemble, together with ideal $\propto 1/n$ scaling (solid gray). For comparison, 2G- and 4G-HDNNP steps on a 96-core CPU node are shown as horizontal lines; these are whole prediction steps and therefore not directly comparable with the tight-binding time plotted here. For the frontier-LDOS deck on an absolute grid, the canonical and grand-canonical ensembles coincide, because no Fermi level has to be determined.}
  \label{fig:benchmark_strong}
\end{figure}

The production simulations were run on 1, 2, 4, and 8 GPUs. The strong scaling of the tight-binding solver itself across multiple devices is compared for two descriptor decks in \textbf{Fig.~\ref{fig:benchmark_strong}}. This is the full data of the insets of \textbf{Fig.~\ref{fig:performance}c}.

\begin{figure}[!tb]
  \centering
  \includegraphics{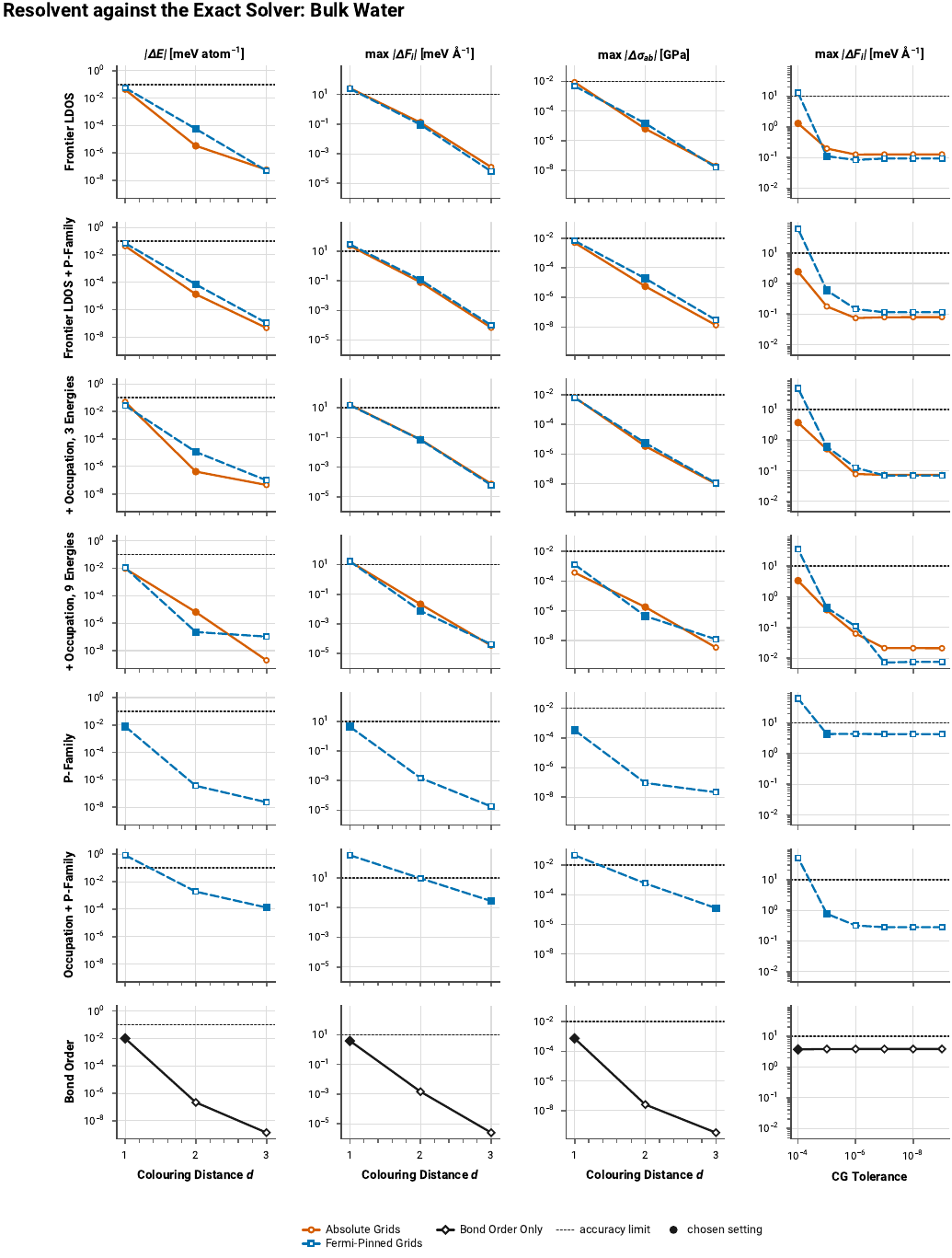}
  \caption{\textbf{Resolvent against the exact solver, bulk water.} Largest deviation of the resolvent from the dense solver in the energy per atom, the atomic forces, and the stress, as a function of the coloring distance $d$ with all solver tolerances held tight (first three columns), and of the forces as a function of the conjugate-gradient tolerance at the chosen $d$ (right column), for every descriptor deck (rows), on 768 atoms. Absolute (orange) and Fermi-referenced (blue) energy grids are compared; the bond-order-only deck (black) has no grid. Dotted lines mark the accuracy limits, filled markers the chosen settings.}
  \label{fig:benchmark_accuracy_water}
\end{figure}

\begin{figure}[!tb]
  \centering
  \includegraphics{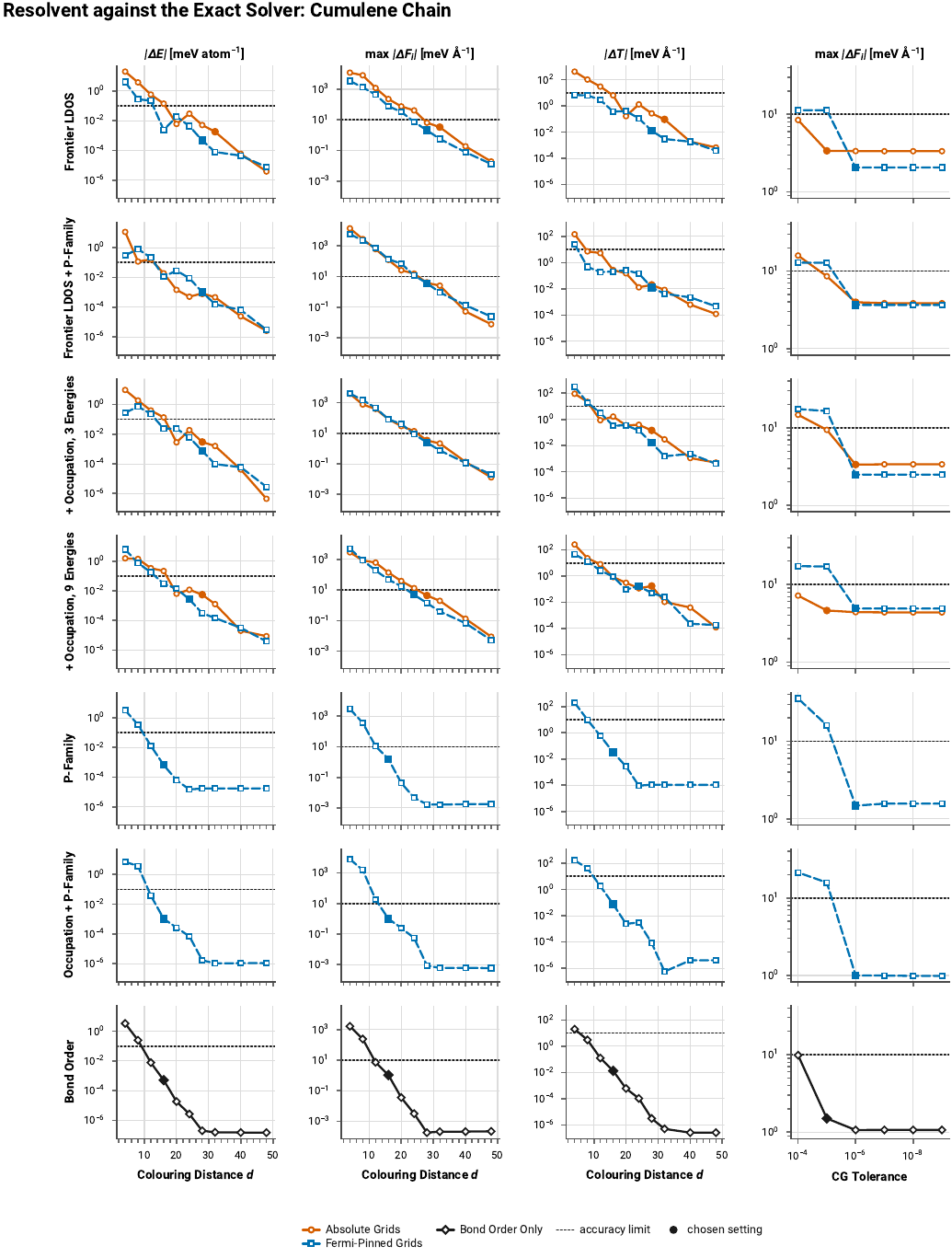}
  \caption{\textbf{Resolvent against the exact solver, cumulene chain.} As \textbf{Fig.~\ref{fig:benchmark_accuracy_water}}, for a capped chain of 512 carbon atoms, with the axial tension in place of the stress, since the chain's cell is mostly vacuum.}
  \label{fig:benchmark_accuracy_chain}
\end{figure}

The resolvent settings of every 5G descriptor combination were chosen by comparison with the exact dense solver (Sec.~\ref{sec:methods:comp:performance}). \textbf{Figs.~\ref{fig:benchmark_accuracy_water}} and \textbf{\ref{fig:benchmark_accuracy_chain}} show this comparison for all descriptor combinations of the two systems, the main text only shows the frontier-LDOS deck (\textbf{Fig.~\ref{fig:performance}b}). The gapless chain needs far larger coloring distances than water to resolve its long density-matrix decay.\\

\clearpage

\section*{References}

\renewcommand{\bibfont}{\normalfont\footnotesize}
\footnotesize

\bibliographystyle{naturemag}
\bibliography{main}

\end{document}